\pdfoutput=1
\documentclass[11pt]{article}

\newif\ifshowcomments \showcommentsfalse
\usepackage[utf8]{inputenc}
\usepackage[T1]{fontenc}
\usepackage{lmodern}
\usepackage{mathpazo}            %
\usepackage{helvet}              %
\usepackage[a4paper,margin=1.0in]{geometry}
\usepackage{float}
\usepackage{abstract}
\usepackage{caption}
\usepackage[dvipsnames,svgnames,table]{xcolor}
\usepackage{graphicx}
\usepackage{amsmath,amssymb}
\usepackage{booktabs}
\usepackage{array}
\usepackage{longtable}
\usepackage{rotating}            %
\usepackage{enumitem}
\usepackage{url}
\usepackage{xurl}             %
\usepackage{titling}
\usepackage{titlesec}
\usepackage{xspace}
\usepackage[super,sort&compress,comma]{natbib}  %
\usepackage{hyperref}
\usepackage{auth_detailed}

\counterwithout{figure}{section}
\counterwithout{table}{section}

\definecolor{logocolor}{HTML}{253d63}
\hypersetup{colorlinks=true, urlcolor=blue, citecolor=ForestGreen, linkcolor=blue}

\definecolor{nswA}{HTML}{0D47A1}\definecolor{nswB}{HTML}{0F4EA8}\definecolor{nswC}{HTML}{1054AF}
\definecolor{nswD}{HTML}{125AB5}\definecolor{nswE}{HTML}{1461BC}\definecolor{nswF}{HTML}{1668C3}
\definecolor{nswG}{HTML}{176ECA}\definecolor{nswH}{HTML}{1974D1}\definecolor{nswI}{HTML}{1B7BD7}
\definecolor{nswJ}{HTML}{1C82DE}\definecolor{nswK}{HTML}{1E88E5}
\providecommand{\naturesw}{\mbox{\textbf{\textcolor{nswA}{N}\textcolor{nswB}{a}\textcolor{nswC}{t}\textcolor{nswD}{u}\textcolor{nswE}{r}\textcolor{nswF}{e}\textcolor{nswG}{S}\textcolor{nswH}{w}\textcolor{nswI}{a}\textcolor{nswJ}{r}\textcolor{nswK}{m}}}}

\newcommand{\arialtitle}[1]{{\fontfamily{phv}\selectfont #1}}
\pretitle{\begin{flushleft}}\posttitle{\par\end{flushleft}}
\preauthor{\begin{flushleft}}\postauthor{\end{flushleft}}
\predate{\begin{flushleft}}\postdate{\end{flushleft}}

\titleformat*{\section}{\fontfamily{phv}\selectfont\Large\bfseries}
\titleformat*{\subsection}{\fontfamily{phv}\selectfont\large\bfseries}
\titleformat*{\subsubsection}{\fontfamily{phv}\selectfont\normalsize\bfseries}
\titlespacing*{\section}{0pt}{2.2ex plus 0.6ex minus 0.3ex}{0.8ex plus 0.2ex}
\titlespacing*{\subsection}{0pt}{1.8ex plus 0.5ex minus 0.3ex}{0.5ex plus 0.2ex}
\titlespacing*{\paragraph}{0pt}{1ex plus 0.5ex minus 0.2ex}{1em}

\providecommand{\bibcommenthead}{}
\renewcommand{\topfraction}{0.92}
\renewcommand{\bottomfraction}{0.6}
\renewcommand{\textfraction}{0.06}
\renewcommand{\floatpagefraction}{0.75}
\newlength{\sitextwidth}
\usepackage{fontawesome5}
\definecolor{npgGreen}{HTML}{00A087}
\definecolor{npgRed}{HTML}{E64B35}
\definecolor{npgNavy}{HTML}{3C5488}
\newcommand{\linkitem}[4]{\href{#1}{\textcolor{#4}{{\fontsize{10.5pt}{12pt}\selectfont #2}\hspace{5pt}{\fontsize{9.5pt}{11pt}\selectfont\sffamily #3}}}}
\newcommand{\linksep}{\hspace{22pt}}

\ifdefined\showcommentstrue\else\expandafter\newif\csname ifshowcomments\endcsname\showcommentstrue\fi
\ProvideDocumentCommand{\authorcomment}{ m m m }{\ifshowcomments\textcolor{#1}{\textsuperscript{\textit{#2}}\textsf{\textbf{\small[#3]}}}\fi}
\ProvideDocumentCommand{\kunlun}{ mO{} }{\authorcomment{Blue}{Kunlun}{#1}}
\ProvideDocumentCommand{\hongyi}{ mO{} }{\authorcomment{BurntOrange}{Hongyi}{#1}}
\ProvideDocumentCommand{\junyu}{ mO{} }{\authorcomment{Magenta}{Junyu}{#1}}
\ProvideDocumentCommand{\zhongzhu}{ mO{} }{\authorcomment{TealBlue}{Zhongzhu}{#1}}
\ProvideDocumentCommand{\malavika}{ mO{} }{\authorcomment{Brown}{Malavika}{#1}}
\ProvideDocumentCommand{\xiangru}{ mO{} }{\authorcomment{OliveGreen}{Xiangru}{#1}}
\ProvideDocumentCommand{\xiaomin}{ mO{} }{\authorcomment{VioletRed}{Xiaomin}{#1}}
\ProvideDocumentCommand{\pan}{ mO{} }{\authorcomment{NavyBlue}{Pan}{#1}}
\ProvideDocumentCommand{\shang}{ mO{} }{\authorcomment{Maroon}{Shang}{#1}}
\ProvideDocumentCommand{\jiaxuan}{ mO{} }{\authorcomment{Cerulean}{Jiaxuan}{#1}}
\ProvideDocumentCommand{\james}{ mO{} }{\authorcomment{Purple}{James}{#1}}
\ProvideDocumentCommand{\heng}{ mO{} }{\authorcomment{red}{Heng}{#1}}
\ProvideDocumentCommand{\gene}{ mO{} }{\authorcomment{ForestGreen}{Gene}{#1}}

\newif\ifreadability \readabilitytrue

\newcommand{\keyfinding}[1]{\ifreadability\textbf{#1}\else#1\fi}

\usepackage[most]{tcolorbox}
\usepackage{fancyhdr}
\definecolor{frontbg}{HTML}{EAF1FB}      %
\definecolor{frontink}{HTML}{0D47A1}     %
\definecolor{keybg}{HTML}{F5F8FC}
\definecolor{keyrule}{HTML}{BFD2EC}
\newcommand{\frontsans}{\fontfamily{phv}\selectfont}
\renewcommand{\maketitle}{}
\RenewDocumentEnvironment{abstract}{+b}{%
  \thispagestyle{fancy}%
  \begin{tcolorbox}[enhanced, breakable, colback=frontbg, colframe=frontbg, boxrule=0pt, arc=9pt, left=20pt, right=20pt,
                    top=12pt, bottom=10pt, before skip=0pt, after skip=14pt]
  \ifdefined\logorow\ifshowlogos{\noindent\logorow\par}\vspace{9pt}\fi\fi   %
  {\raggedright\bfseries\textcolor{frontink}{\thetitle}\par}
  \vspace{7pt}
  {\raggedright\theauthor\par}
  \vspace{6pt}
  {\raggedright\linkrow\par}
  \vspace{8pt}
  \noindent{\frontsans\footnotesize\bfseries\textcolor{frontink}{ABSTRACT}}\par
  \vspace{3pt}
  \setlength{\parindent}{0pt}#1\par
  \end{tcolorbox}}{}
\newcommand{\keyboxbegin}[1]{\begin{tcolorbox}[enhanced, breakable, colback=keybg, colframe=keyrule, boxrule=0.7pt, arc=6pt,
    left=12pt, right=12pt, top=11pt, bottom=8pt, before skip=10pt, after skip=10pt,
    title={#1}, fonttitle=\frontsans\footnotesize\bfseries, coltitle=frontink,
    attach boxed title to top left={xshift=10pt, yshift=-8.5pt},
    boxed title style={colback=white, colframe=keyrule, boxrule=0.7pt, arc=3.5pt, left=4pt, right=4pt, top=1.5pt, bottom=1.5pt}]%
  \setlength{\parindent}{0pt}\ignorespaces}
\newcommand{\keyboxend}{\end{tcolorbox}}
\readabilityfalse  %
\newcommand{\ci}[1]{}
\newcommand{\projecturl}{https://natureswarm.com}
\newcommand{\demourl}{https://natureswarm.com/\#video}
\newcommand{\codeurl}{https://github.com/NatureSwarm/NatureSwarm}
\newif\ifshowlogos \showlogostrue
\newcommand{\logoitem}[1]{\raisebox{-0.5\height}{#1}}
\newcommand{\logorow}{%
  \logoitem{\includegraphics[height=13.5pt]{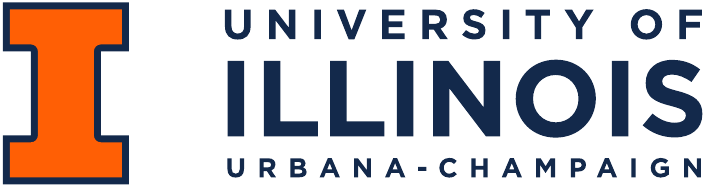}}\hspace{9pt}%
  \logoitem{\includegraphics[height=10.5pt]{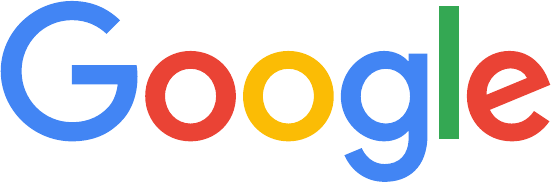}}\hspace{9pt}%
  \logoitem{\fontfamily{phv}\selectfont\bfseries\footnotesize MatrAIx}\hspace{9pt}%
  \logoitem{\includegraphics[height=13pt]{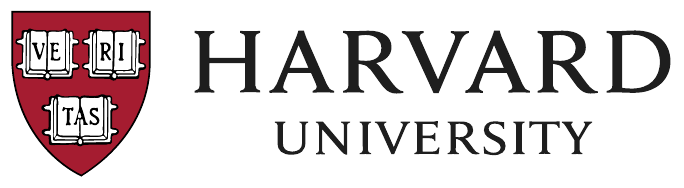}}\hspace{9pt}%
  \logoitem{\includegraphics[height=9pt]{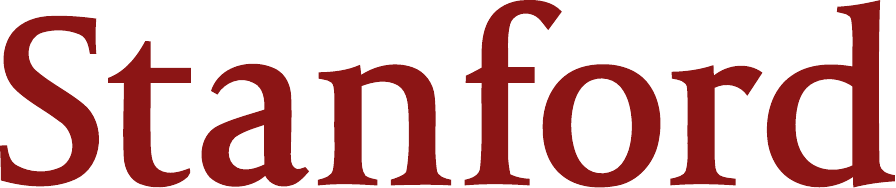}}%
  \hfill
  \logoitem{\includegraphics[height=17pt]{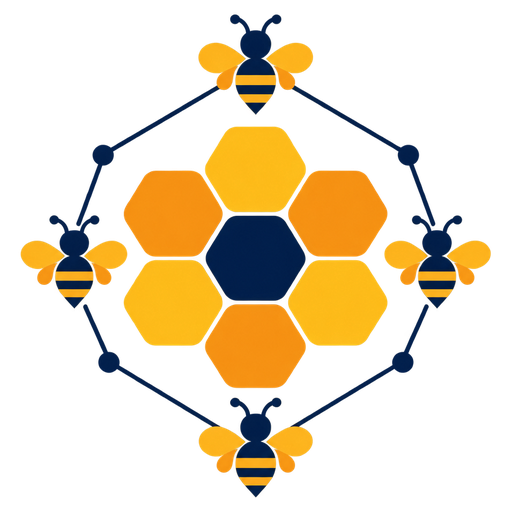}}\hspace{3.5pt}%
  \logoitem{\fontfamily{phv}\selectfont\bfseries\normalsize\textcolor{black!85}{NatureSwarm}}}
\newcommand{\linkrow}{\linkitem{\projecturl}{\faGlobe}{Project page}{npgGreen}\linksep\linkitem{\demourl}{\faPlayCircle}{Demo video}{npgRed}\linksep\linkitem{\codeurl}{\faGithub}{Code}{npgNavy}}

\title{{\fontsize{20pt}{25pt}\selectfont
\arialtitle{NatureSwarm: Nature-Inspired Coordination for Large-Scale LLM Multi-Agent Systems}}}
\author{\name Kunlun Zhu\textsuperscript{1,\dag,\ddag}, Hongyi Du\textsuperscript{1,\dag}, Junyu Lu\textsuperscript{1,\dag}, Zhenhailong Wang\textsuperscript{1}, Cheng Qian\textsuperscript{1}, Zhongzhu Zhou\textsuperscript{2}, Malavika Venu\textsuperscript{1}, Xiangru Tang\textsuperscript{3}, Xiaomin Li\textsuperscript{4,5}, Pan Lu\textsuperscript{6,\S}, Shang Zhu\textsuperscript{7,\S}, Jiaxuan You\textsuperscript{1,\S}, James Zou\textsuperscript{6,\S}, Heng Ji\textsuperscript{1,\S,*} and Gene Robinson\textsuperscript{1,\S,*}
\\[4pt]
{\fontsize{9.5pt}{12pt}\selectfont \textsuperscript{1}University of Illinois Urbana-Champaign, Urbana, IL, USA. \textsuperscript{2}The University of Sydney, Sydney, NSW, Australia. \textsuperscript{3}Google, Mountain View, CA, USA. \textsuperscript{4}MatrAIx. \textsuperscript{5}Harvard University, Cambridge, MA, USA. \textsuperscript{6}Stanford University, Stanford, CA, USA. \textsuperscript{7}Together AI, San Francisco, CA, USA.}
\\[2pt]
{\fontsize{9.5pt}{12pt}\selectfont \textsuperscript{\dag}Core contributors. \textsuperscript{\ddag}Team lead. \textsuperscript{\S}Advisory committee. \textsuperscript{*}Corresponding authors: \texttt{hengji@illinois.edu} (H.J.); \texttt{generobi@illinois.edu} (G.R.).}}

\usepackage{calc}
\usepackage{placeins}
\usepackage{multicol}
\usepackage{tabularx}
\usepackage{adjustbox} %
\newlength{\supnumw}
\newcolumntype{L}{>{\raggedright\arraybackslash}X}\newcolumntype{R}{>{\raggedleft\arraybackslash}p{\supnumw}}
\usepackage{fancyvrb}
\definecolor{anatframe}{HTML}{8A8A8A}
\definecolor{anatreply}{HTML}{1F5FAD}
\DefineVerbatimEnvironment{AnatBox}{Verbatim}{fontsize=\scriptsize, frame=single, framesep=1.6mm, samepage=true,
  rulecolor=\color{anatframe}, labelposition=topline}
\DefineVerbatimEnvironment{AnatReply}{Verbatim}{fontsize=\scriptsize, frame=single, framesep=1.6mm, framerule=0.7pt, samepage=true,
  rulecolor=\color{anatreply}, labelposition=topline}
\ExplSyntaxOn  %
\NewDocumentCommand{\sicite}{m}{\clist_set:Nn \l_tmpa_clist {#1}\clist_clear:N \l_tmpb_clist\clist_map_inline:Nn \l_tmpa_clist {\clist_put_right:Nn \l_tmpb_clist {si:##1}}\exp_args:NV \maincite \l_tmpb_clist}
\ExplSyntaxOff
\AtBeginDocument{\let\maincite\cite}
\begin{document}
\nocite{qian2025macnet,zhu2025multiagentbench,park2023generative,swanson2025virtual,gottweis2026coscientist,openai2026navierstokes,quanta2026navierstokes,hong2024metagpt,qian2024chatdev,fourney2024magentic,graicunas1937relationship,galbraith1974organization,kim2026outgrow,seeley2010honeybee,camazine2001selforganization,sumpter2006principles,couzin2005effective,couzin2025collective,seeley2001bestofn,bonabeau2000inspiration,rubenstein2014kilobot,burton2024collective,li2023camel,chen2024agentverse,chen2024scalable,ruan2025swarmbench,grotschla2025agentsnet,zhang2026silobench,kameda2022information,goss1989selforganized,berdahl2018navigation,hyun2025crewwildfire,li2020substantial,pei2020differential,robinson1992regulation,seeley1992tremble,dornhaus2012groupsize,hu2026evomas,cao2026evoteam,grasse1959stigmergie,ballerini2008topological,jeanson2003decay,cemri2025mast,mccomb2001matriarchs,brent2015ecological,conradt2003group,wu2024autogen,du2023debate,zhuge2024gptswarm,zhang2025aflow,guo2026organized,ji2026orch,demarzo2026majority,zhan2026agensh,deneubourg1990exploratory,volz2021assessing,bastani2021efficient,vonfrisch1967dance,seeley2004quorum,muro2011wolf,ward2008quorum,tero2010rules,buck1988fireflies,jones2004honey,weidenmuller2004control,bonabeau1996fixed,theraulaz1998threshold,gordon1996organization,choi2009cbba,ward1973information,marzluff1996raven,macnulty2014bison,darwin1859origin,hu2025adas,romera2024funsearch,novikov2025alphaevolve,agrawal2025gepa}

\maketitle
\begin{abstract}
\vspace{-3pt}
Multi-agent systems of large language models (LLMs) can now design nanobodies and propose research hypotheses that hold up in laboratory tests. As they grow to thousands of agents, many rely on a coordinator, one agent that reads every report and gives every order, so its load grows with the team and its failure halts it. Animal groups coordinate without one. Birds in a flock attend to a few neighbours, honeybee scouts recruit only to nest sites they have inspected, and ants mark finished work with trails that fade. Here we measure the limit of central coordination in LLM multi-agent systems and show when such mechanisms do better. In three test beds with up to 1,024 agents (collective decisions of animal groups, a drone rescue and an epidemic response), we compare a coordinator with designs that each use one such mechanism, and with \naturesw{}, an adaptive organization that adopts such mechanisms by task and follows a coordinator only while it serves the team promptly. As teams grew, coordinators run by smaller LLMs fell behind: with 128 drones in a wildfire rescue, they saved 41\% of victims, against 79\% for drones that took tasks by response thresholds, a model of how social insects divide labour. Control experiments traced this decline to assigning every drone among the whole team's tasks in one reply, and a span-of-control law fitted on small teams predicted its pace for six of seven models. With 1,024 drones, \naturesw{} run by a smaller model came close to a frontier model's coordinator at under a third of the price per episode, and once the world kept moving during model calls, \naturesw{} outperformed even that coordinator in teams of 32 and 64 drones. When radio range was cut or the base fell silent, \naturesw{} rescued 9.9 to 46.9 percentage points more victims than each of the strongest central designs we tested, and in the epidemic response its counties averted more of a new variant's infections and of all infections than state coordinators run by the same models. Finally, when we let organizations evolve, keeping in each generation those that rescued the most victims, smaller models' populations dropped the coordinator and the frontier model's, with 16 drones, kept it. Central control works while every agent can be reached in time; when it cannot, mechanisms that evolved in leaderless animal groups keep LLM multi-agent systems working.
\end{abstract}

Multi-agent systems of large language models (LLMs) are used to divide work among agents that run in parallel, to coordinate parties that each hold part of the information or act in different places, and to simulate populations and societies\cite{qian2025macnet,zhu2025multiagentbench,park2023generative}. Such systems have designed nanobodies against new SARS-CoV-2 variants (the Virtual Lab\cite{swanson2025virtual}) and proposed research hypotheses that laboratory tests later supported in several cases (Co-Scientist\cite{gottweis2026coscientist}). OpenAI also reported that about 10,000 agents had produced a proposed proof, still being checked, of finite-time blow-up in the Navier--Stokes equations\cite{openai2026navierstokes,quanta2026navierstokes}. Such systems now range from a few agents to thousands, and the more agents work on one problem, the more it matters how they are organized: whether one agent directs the others or each decides from what it learns from them. Many current systems borrow their organization from human firms, with a manager agent that assigns roles and tasks to the others\cite{hong2024metagpt,qian2024chatdev,fourney2024magentic}. We call such an agent a central coordinator: it reads every report and gives every order.

A central coordinator's work grows with its team. Consider one that directs drones searching a burning area for victims. With eight drones, it reads eight reports and writes eight orders. With 128 drones, it must read 128 reports and, in a single reply, assign every idle drone without overstaffing any site. That reply takes time, during which the fire spreads and drones that await orders stand idle, and because every report and order passes through the coordinator, no drone gets orders if it fails. A coordinator therefore meets three limits as its team grows: the load of deciding for every agent, the delay while agents wait for its replies and the risk that its failure stops the whole team. Management theory has long held that one manager can direct only so many people, a limit called the span of control\cite{graicunas1937relationship,galbraith1974organization}. Any coordinator agent meets a form of this limit, because the team's information and decisions all pass through one channel of fixed bandwidth. Each call reads only what fits in the model's context window and writes one reply, and the world moves on while the reply is written. As the team grows, the reports to read and the orders to write grow with it, while this bandwidth does not. Whether the limit binds a coordinator of LLM agents in practice, and at what team size, has hardly been tested. One study of three to nine agents found that the best organization depended on the task and that collaboration helped less once single agents were strong\cite{kim2026outgrow}, and how best to organize hundreds or thousands of agents remains open\cite{qian2025macnet,kim2026outgrow}.

Natural collectives suggest another way to organize a large team. Nature has long demonstrated that collective intelligence can emerge from simple individuals without centralized control. Bird flocks coordinate complex movements, honeybee swarms make collective decisions and ant colonies solve distributed optimization problems, with hundreds, tens of thousands or millions of members, respectively, and no one directing the whole\cite{seeley2010honeybee,camazine2001selforganization}. Each member acts on what it senses nearby, and through these local interactions the group keeps working when members are lost, chooses new nest sites and divides labour\cite{camazine2001selforganization,sumpter2006principles,couzin2005effective,couzin2025collective}. When a honeybee swarm that has split off from its parent colony needs a new nest, for example, scouts inspect candidate sites themselves and dance more strongly for better ones, and the swarm commits only once the number of scouts at one site reaches a threshold, a quorum\cite{seeley2010honeybee,seeley2001bestofn}. Mechanisms of this kind offer a team three advantages over a central coordinator, one against each of its limits. \keyfinding{The first is load: each member `reads' only what is near it. The second is timing: no member waits for an order. The third is robustness: no single member can stall the group.} These mechanisms evolved under the same three limits, in groups too large for any member to monitor, that often lose members and in which no member had the cognitive capacity to act as a coordinator.

\begin{figure}[tbp]
\centering
\includegraphics[width=\textwidth]{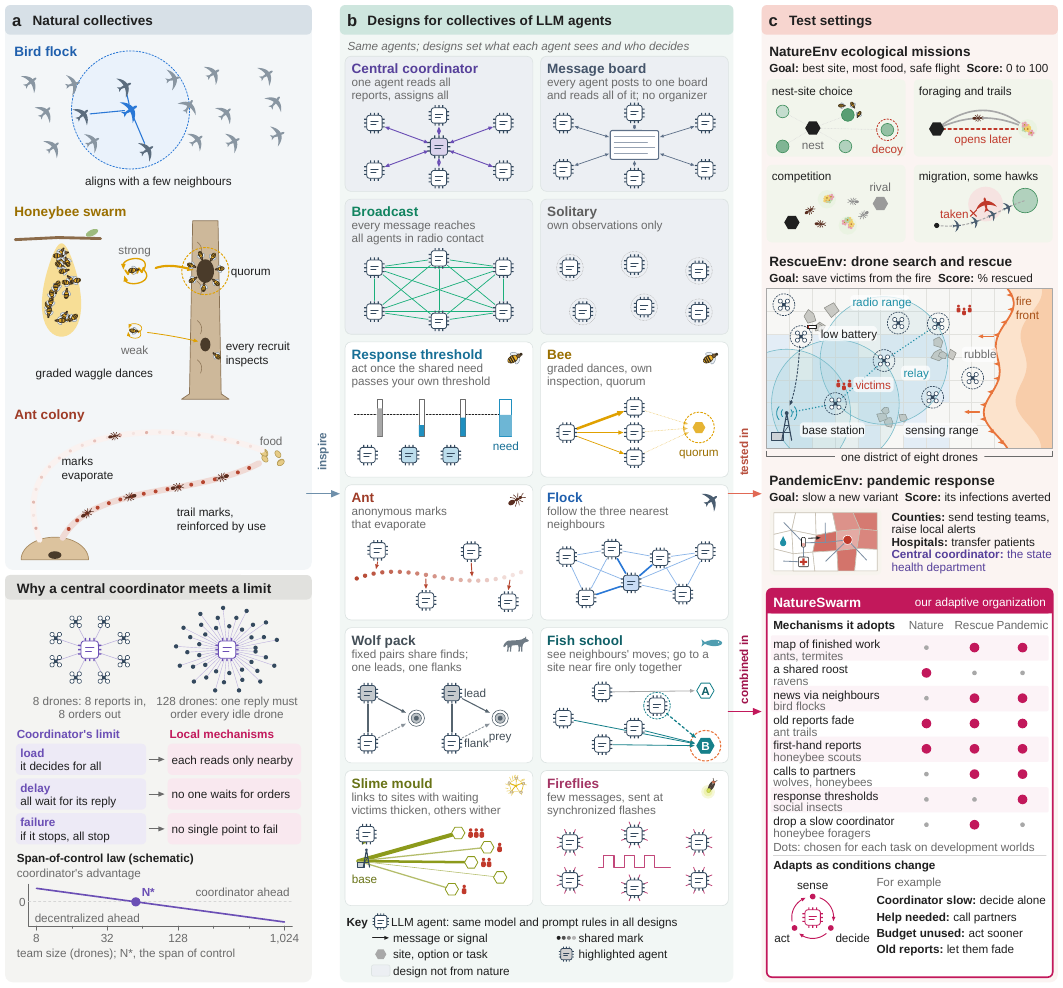}
\caption{\textbf{Test beds for organizing multi-agent systems of large language models (LLMs).} \textbf{a}, Three natural collectives and the mechanisms that inspired our designs. Bottom, why a central coordinator meets a limit as teams grow, and a schematic of the span-of-control law. \textbf{b}, The twelve designs. Four are not from nature (grey tiles): the coordinator, a message board that every agent posts to and reads with no organizer, agents that broadcast every message and agents that share nothing. Eight follow natural collectives, those the Results use most first. Each tile shows whom an agent hears from and who decides. \textbf{c}, The three test settings, each with its goal and score. NatureEnv holds 24 missions in four families, and RescueEnv teams grow by districts of eight drones. In PandemicEnv, counties joined by commuting face a new variant (red dot), with wastewater monitoring (drop) and hospitals (cross). Below, \naturesw{}, which combines mechanisms of the designs from nature: the mechanisms it adopts, with their natural sources (Supplementary Table~2) and the test beds that use each, chosen on development worlds and fixed before testing; in NatureEnv, newer reports replace older ones at the roost. While it runs, each agent keeps sensing, deciding and acting on what it currently knows, so the organization adapts as conditions change; four feedbacks built into its mechanisms are shown as examples. The Methods describe the settings and the designs.}
\label{fig:overview}
\end{figure}

Engineers have long borrowed such mechanisms for optimization algorithms and for robot swarms, whose robots have little computation and short-range radios\cite{bonabeau2000inspiration,rubenstein2014kilobot}. LLM agents differ: one agent can, in principle, read every report that fits in its context window, so a team of LLM agents can have the central coordinator that animal groups lack. Whether mechanisms that evolved without a coordinator still help when one is available is a new question for collective-intelligence research\cite{burton2024collective}. Existing benchmarks involve a few agents or workflows\cite{li2023camel,hong2024metagpt,chen2024agentverse,zhu2025multiagentbench}, vary the organization of at most a few tens of agents\cite{chen2024scalable,kim2026outgrow,ruan2025swarmbench} or, with a hundred agents or more, do not compare a coordinator with decentralized designs in a shared world\cite{grotschla2025agentsnet,zhang2026silobench,qian2025macnet}.

\begin{figure}[tbp]
\centering
\includegraphics[width=\textwidth]{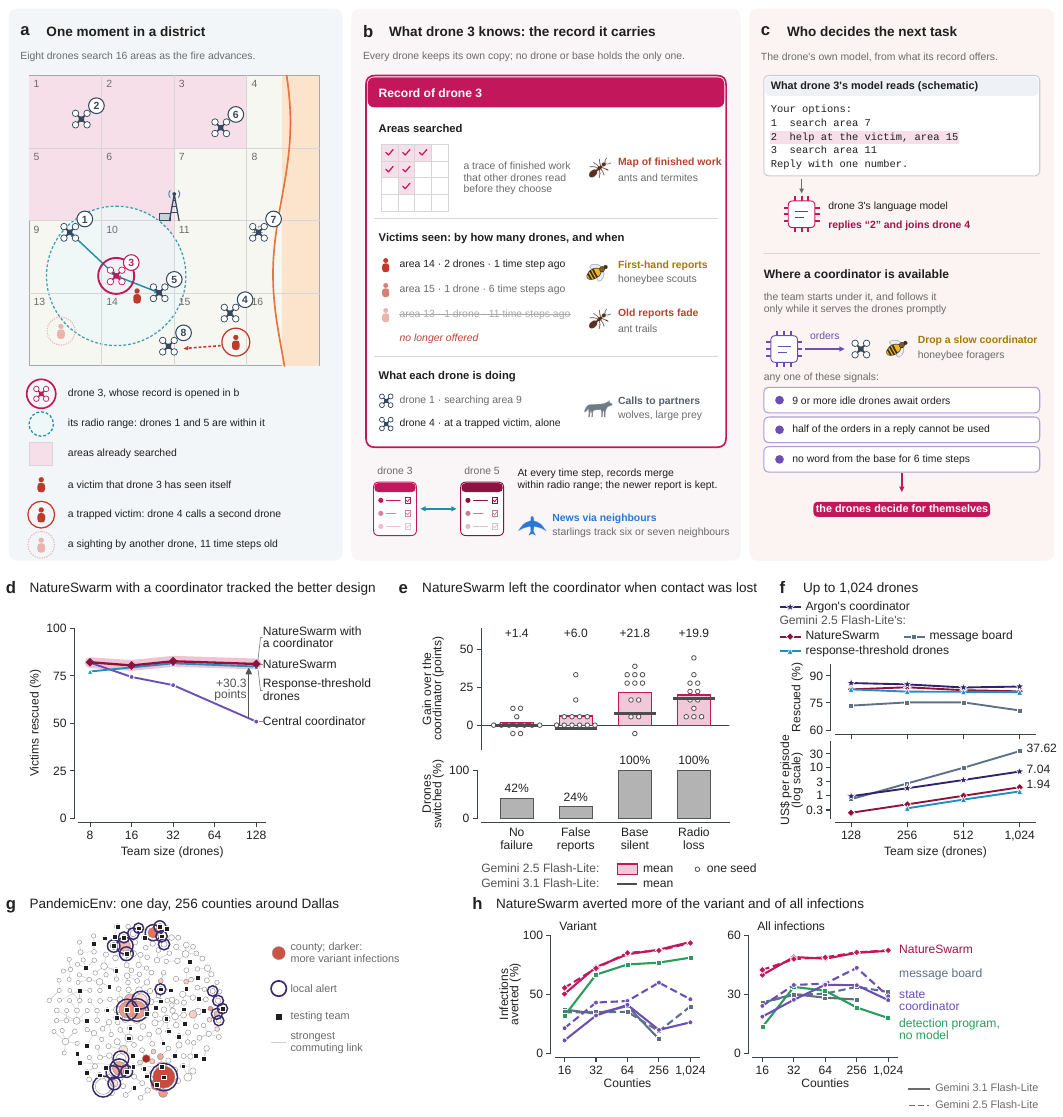}
\caption{\textbf{\naturesw{} design and performance in RescueEnv and PandemicEnv.} \textbf{a}, One moment in a district, drawn as a scene. \textbf{b}, The record that drone 3 carries, each part beside the natural mechanism it comes from. \textbf{c}, Who decides, as a schematic. Fig.~\ref{fig:readwrite}b shows a recorded call. \textbf{d}, Victims rescued by team size, means of Gemini 2.5 Flash-Lite and Gemini 3.1 Flash-Lite on ten new seeds in two worlds. The wide pale band is \naturesw{} with a coordinator; from 16 drones on, its drones decide for themselves from the first time step. The arrow gives its lead over the central coordinator with 128 drones. \textbf{e}, \naturesw{} with a coordinator minus the coordinator in four 8-drone missions, and the share of drones that switched (grey bars); without a failure or with false reports, drones switched mostly after searching out of the base's radio range for six time steps, as nine idle drones cannot queue in a team of eight. Pink bars and circles give the mean and the 12 seeds of Gemini 2.5 Flash-Lite, with the mean printed above each bar, and short lines the mean of Gemini 3.1 Flash-Lite. \textbf{f}, Argon's coordinator against Gemini 2.5 Flash-Lite's decentralized teams and message board from 128 to 1,024 drones: victims rescued and the API list price of an episode, means of two worlds (Supplementary Notes~8 and 14). \textbf{g}, One day of a recorded PandemicEnv episode in 256 counties around Dallas, with \naturesw{} run by Gemini 3.1 Flash-Lite. Circles are counties, sized by population. \textbf{h}, Infections with the variant (left) and all infections (right) averted against no action at a fixed budget of alert-days, for Gemini 3.1 Flash-Lite (solid) and Gemini 2.5 Flash-Lite (dashed); the message board ran with Gemini 3.1 Flash-Lite up to 256 counties (Supplementary Note~14). The task scores the variant. Means over three seeds used for nothing before (Supplementary Note~13).}
\label{fig:nsw}
\end{figure}

Here we make this comparison in three test beds (Fig.~\ref{fig:overview}), in which teams grow to 1,024 LLM agents, the central coordinator or its links fail and model calls take time. NatureEnv poses 24 missions of collective decisions that animal groups face\cite{kameda2022information,goss1989selforganized,berdahl2018navigation}; in RescueEnv, after the CREW-Wildfire benchmark\cite{hyun2025crewwildfire}, drones search a burning area for victims; and in PandemicEnv, built on public data from the United States and published county-level models\cite{li2020substantial,pei2020differential}, county health departments respond to a new variant and hospitals transfer patients during a surge. Against the coordinator we test eight designs, each built on one mechanism of social insects, bird flocks, fish schools, wolf packs, slime moulds or fireflies, chosen because each has been described in detail and together they span the main ways in which animal groups coordinate without a leader\cite{camazine2001selforganization,sumpter2006principles,robinson1992regulation}. From these mechanisms we build \naturesw{}, an adaptive organization (Figs~\ref{fig:overview}c and~\ref{fig:nsw}). Its mechanisms are set once for each task: on development worlds we chose those that serve the task and fixed them before testing. In drone rescue, for example, each drone keeps a record of the areas already searched, as traces of finished work guide ant and termite colonies, and passes it only to its neighbours, as birds in a flock attend to a few neighbours; in an epidemic, counties take up alerts by response thresholds, as workers of social insects take up tasks. The mechanisms are fixed, and the organization they produce is free to change. While it runs, \naturesw{} follows no plan made in advance: each agent keeps deciding from what it currently knows, so the organization adapts as conditions change, as animal groups do without central control\cite{camazine2001selforganization}. Its mechanisms feed back on these decisions: old reports fade, thresholds follow a shared budget and, where a coordinator is available, agents follow it only while it serves them promptly, much as honeybee foragers that wait too long to unload switch tasks\cite{seeley1992tremble,dornhaus2012groupsize}. We ask when such mechanisms outperform a coordinator, whether a law fitted on small teams locates the team size at which a coordinator falls behind, and whether organizations that evolve under selection for their performance keep the coordinator\cite{hu2026evomas,cao2026evoteam}.

\keyboxbegin{Main finding}
\keyfinding{We find that a central coordinator serves small teams with reliable links well, and that mechanisms from natural collectives do better once a team outgrows what one reply can assign, replies come late or the coordinator cannot be reached.}
\keyboxend
These results tell when a team of LLM agents should have a coordinator: it depends on the team's size and model, on how reliable its links are and on how long its model calls take.

\section*{Results}

All three test beds use the same comparison. Every agent in a team runs the same LLM and chooses among options that the simulator lists, so a design changes only what each agent reads and who decides (Fig.~\ref{fig:overview}b). NatureEnv scores each of its 24 missions, in four families (nest-site choice, foraging, competition between colonies and migration), from 0 to 100 by the group's outcome, such as the quality of the chosen cavity. RescueEnv scores the share of victims rescued in 60 time steps, and PandemicEnv the share of a new variant's infections averted with a fixed budget of alerts (Methods M1). We ran the experiments in which teams grew with three smaller models, Gemini 2.5 Flash-Lite, Gemini 3.1 Flash-Lite and gpt-oss 20B, and with a frontier model, Gemini 4 Argon (hereafter Argon); further models joined single studies, 19 in all (Methods M3). Designs that we compare ran on the same worlds and random seeds, and we give their differences in percentage points (points).

In \naturesw{}, each agent chooses only its own next action, from a record that its task's mechanisms build (Fig.~\ref{fig:overview}c and Methods M2). In RescueEnv, the record shows where drones have searched, a trace of finished work that others read (stigmergy\cite{grasse1959stigmergie}), and which victim sites the drone has seen itself; it passes only between neighbours\cite{ballerini2008topological} and fades after 10 time steps\cite{jeanson2003decay}. On development worlds, this setting won an evolution of organizations for large teams, described at the end of the Results. In NatureEnv, agents pool reports at a roost that all read, and in PandemicEnv, counties call their commuting partners and raise alerts by response thresholds. The missions with a disruption ran an earlier RescueEnv setting that passed records through the whole radio network; we call it, and the roost, network-wide sharing. Rerun with the default setting, these missions changed by less than one point on average (Methods M2).

\subsection*{Central coordinators lead small teams and fall behind as teams grow}

\begin{figure}[tbp]
\centering
\includegraphics[width=\textwidth]{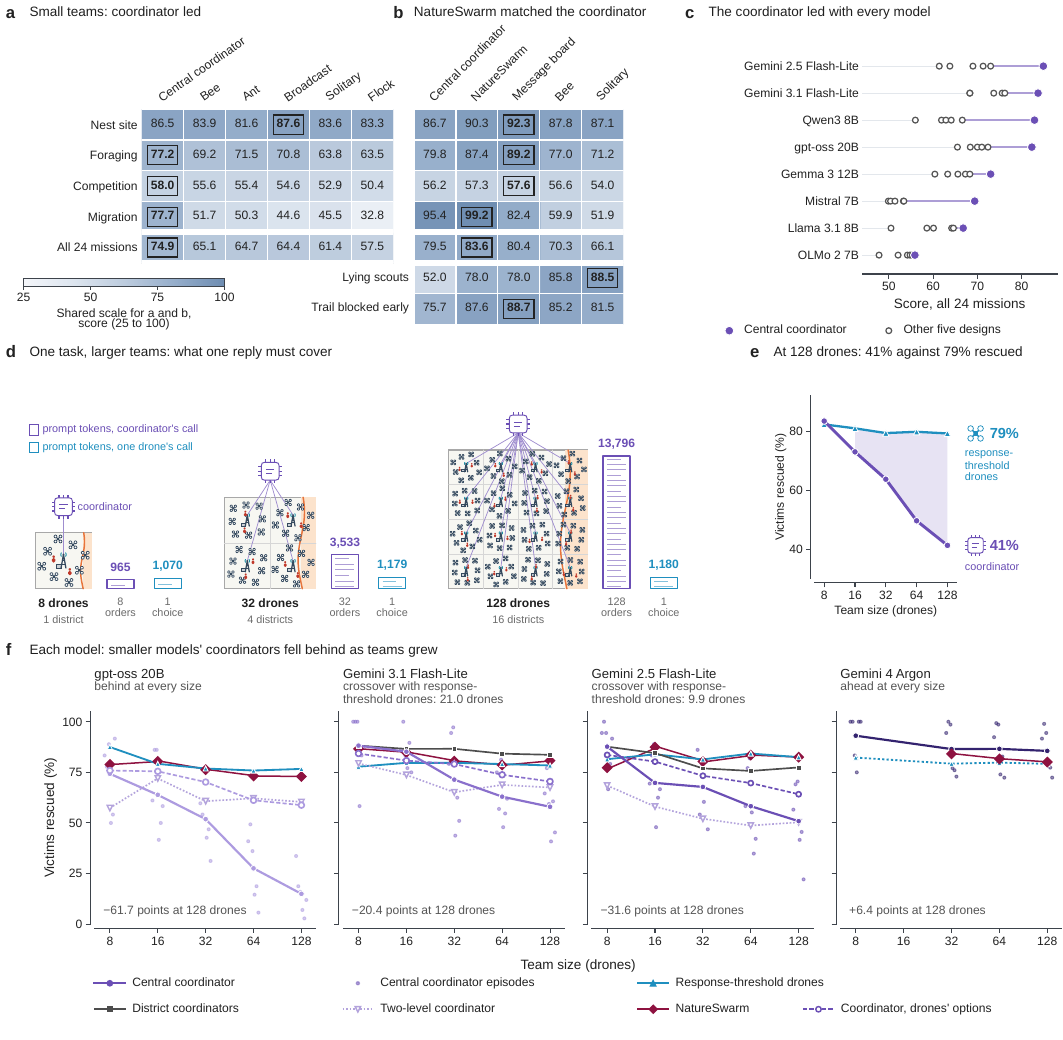}
\caption{\textbf{Smaller models' central coordinators fell behind as teams grew.} \textbf{a}, NatureEnv score (out of 100) of the six designs run in every mission (columns), by mission family (rows) and over all 24 missions. Boxes mark the highest score in each row. \textbf{b}, The same 24 missions for five designs, among them \naturesw{} with network-wide sharing and a message board that all agents read. \naturesw{} was built after the runs of \textbf{a}, so these designs ran on new seeds and with two new models. Bottom rows, two disrupted missions. \textbf{c}, Score over all missions by model, with the coordinator filled. \textbf{d}, One task with 8, 32 and 128 drones. Page heights show the prompt tokens of one coordinator call and of one response-threshold drone's call. \textbf{e}, Victims rescued by team size. \textbf{f}, Victims rescued by team size for each model, with the coordinator's episodes as dots. The dashed line is the matched control: the coordinator chooses for each drone among that drone's district options, at the drones' pace. Numbers at the bottom give the coordinator minus response-threshold drones with 128 drones. Grey squares, coordinators for each district (with eight drones, one district: the coordinator itself; not run with gpt-oss 20B); light violet triangles, the two-level coordinator; dark red diamonds, \naturesw{} in its default setting, run by the same model (by Argon with 32 to 128 drones). In Argon's panel, the dotted line shows the smaller models' decentralized teams; Argon's coordinator ran with 8, 32, 64 and 128 drones. Panels \textbf{d} and \textbf{e} show means of the three smaller models. Supplementary Figs~8 to 11 give more detail.}
\label{fig:natureenv}\label{fig:capacity}
\end{figure}

We first asked how a central coordinator fares where it should do best, in small teams with reliable links. There it scored highest in NatureEnv with each of eight models, 9.8 points ahead of the runner-up, the bee design, whose scouts rate only sites they have inspected and commit at a quorum (Fig.~\ref{fig:natureenv}a,c). \naturesw{}, which we built after these runs, did as well as the coordinator on new seeds and with two further models, as did a message board that every agent reads (Fig.~\ref{fig:natureenv}b), and in RescueEnv's teams of eight the coordinator and \naturesw{} were level (Supplementary Note~11).

We then grew RescueEnv teams from 8 to 128 drones by adding districts of eight, each with its own victims (Fig.~\ref{fig:capacity}d). Because each district's work stays within it, a larger team has more work of the same kind; the shared-area and coupled worlds below add work that crosses districts. The central coordinator hears every drone through the connected base stations and, every second time step, assigns all idle drones in one reply, choosing for each among the sites and areas of every district. Its prompt therefore grew from 965 tokens with eight drones to 13,796 with 128. A response-threshold drone takes a task once the need that the base posts for it passes the drone's own threshold, as workers do in social insects, and it read 1,070 to 1,180 tokens at every size.

As teams grew, response-threshold drones and \naturesw{} held their rescues nearly steady. \keyfinding{The gap between the smaller models' central coordinators and response-threshold drones, in contrast, widened by 10.0 points with each doubling of team size, in all 18 combinations of model, world and seed.} With 128 drones, coordinators rescued 41.3\% of victims and response-threshold drones 79.2\% (Fig.~\ref{fig:natureenv}e,f). \naturesw{} in its default setting rescued 81.6\% with the two Gemini models and 72.9\% with gpt-oss 20B, whose coordinator rescued 15.0\%, and the decentralized teams reached half of the victims sooner (Supplementary Notes~3 and 14). The decline held on 14 new worlds and ten further seeds (Supplementary Note~11).

A coordinator kept its lead longer where a misplaced order cost less, and with a stronger model. When teams of 8 to 64 drones shared one area, a drone sent to a distant site still found victims there, and central coordinators fell behind only at 64 drones. With Argon, in turn-based time where the world pauses for answers, the coordinator led \naturesw{} run by the same model by 4.3 points across 32 to 128 drones and stayed nearly level up to 1,024 drones. There, Gemini 2.5 Flash-Lite's decentralized teams came within 3.0 points of it at under a third of the price per episode (Fig.~\ref{fig:nsw}f): organized well, a much smaller model nearly matched the frontier model's coordinator.

\subsection*{The decline comes from deciding for the whole team}

\begin{figure}[tbp]
\centering
\includegraphics[width=\textwidth]{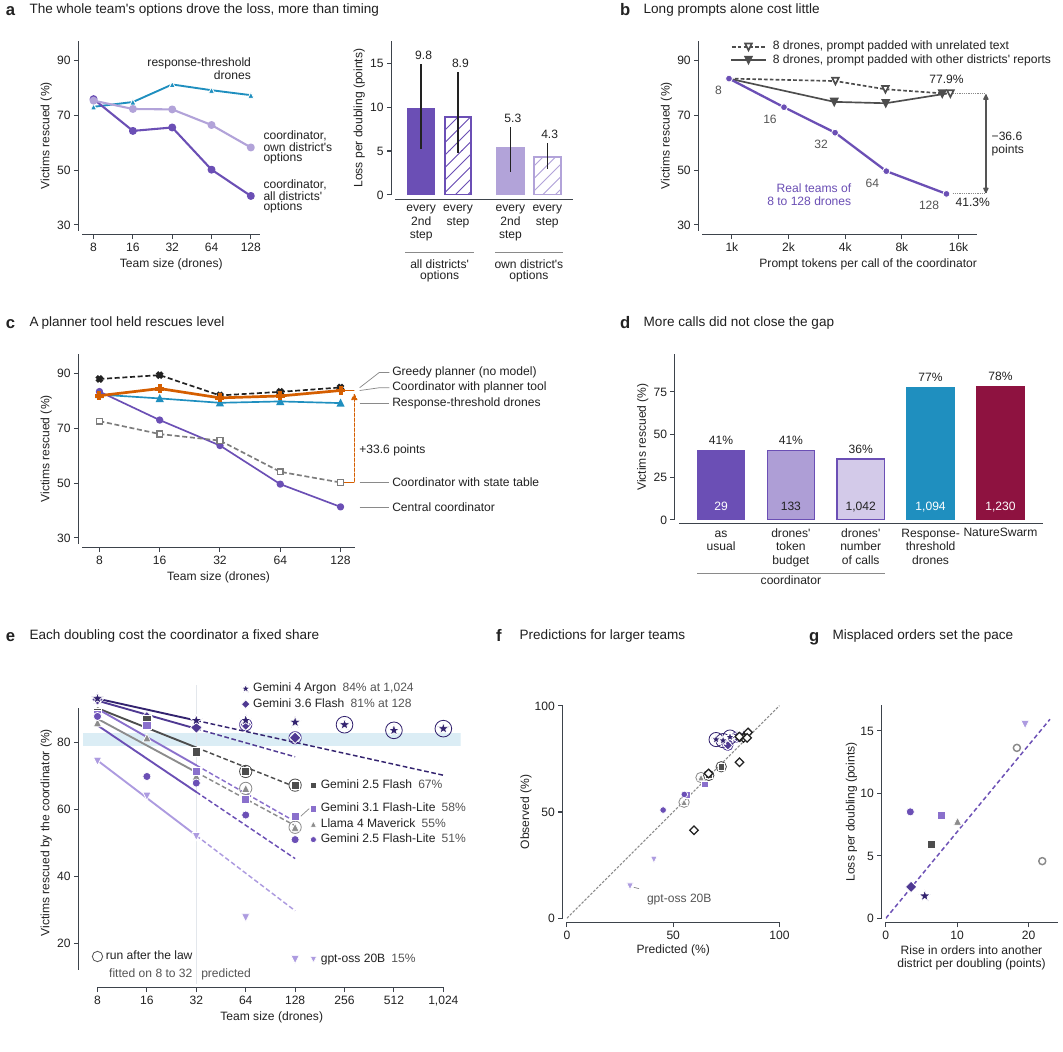}
\caption{\textbf{Deciding for the whole team drove the decline, and a law estimated its pace.} \textbf{a}--\textbf{d}, Means of the three smaller models. \textbf{a}, Left, central coordinators given all districts' options or only their own district's, deciding every second time step as usual, in new worlds. Right, loss per doubling of team size against response-threshold drones for both option sets, deciding every second or every time step. Error bars, 95\% confidence intervals. \textbf{b}, Victims rescued against the coordinator's prompt length, for real teams and for padded 8-drone teams. \textbf{c}, A coordinator reading a compact state table or using a greedy planner as a tool, and the planner alone. The arrow gives the planner tool minus the state table with 128 drones. \textbf{d}, 128 drones on new seeds, with the coordinator as usual or given the drones' token budget or number of calls. Numbers in bars are calls per episode. \textbf{e}, Each model's coordinator by team size. Lines show the law fitted on 8 to 32 drones, dashed where it predicts. The band shows response-threshold drones of the three smaller models, and rings mark runs made after the law was written. \textbf{f}, Predicted against observed rescues for the 17 larger teams, none of them fitted; the dashed line marks predicted equal to observed. Open diamonds are four new models, predicted from 8 to 32 drones before their larger teams ran, with the loss per doubling set by their misplaced orders. \textbf{g}, Each model's loss per doubling against the rise per doubling in its orders into another district, with the line fitted to the seven models (correlation 0.83). Open circles are two models run with 8 to 32 drones only; the one on the right, gpt-oss 120B, lost less than its rise in such orders implies.}
\label{fig:theory}\label{fig:centreplus}
\end{figure}

Why does the coordinator fall behind? As a team grows, the coordinator must read more reports and, in one reply, assign every idle drone among the options of all districts. We separated these two demands. Giving the coordinator only each drone's own district options removed 47\% of the decline, whereas letting it decide at every time step instead of every second one removed 9\% (Fig.~\ref{fig:theory}a). Padding eight-drone prompts to the lengths of larger teams caused only a sixth to a fifth of the loss per doubling (Fig.~\ref{fig:theory}b). We also matched the coordinator to the drones' prompt-token budget, calling it for batches of up to eight drones, or to their number of calls, with one call per idle drone. Neither stopped the decline, because every call still read every report and the orders already given in that time step (Fig.~\ref{fig:theory}d).

A message board separates reading every report from assigning every drone. As in the shared message pools of LLM multi-agent systems\cite{hong2024metagpt}, each drone posts a short message on what it is doing and what it sees, reads every post and decides only for itself. From 8 to 128 drones the board's rescues fell by 2.6 points per doubling, against 8.4 for the central coordinator and 0.6 for \naturesw{}, and with 128 drones it rescued 68.1\% of victims against 81.6\% for \naturesw{} (Supplementary Note~14). When we examined the runs afterwards, drones on the board had chased sites that others posted, 28\% of them in other districts, and by the end had searched 76\% of the area, against 92\% under \naturesw{}. With 1,024 drones each call read 47,618 tokens of posts, and the board rescued 70.8\% against 81.4\% at 19 times the price of an episode (Fig.~\ref{fig:nsw}f). Run by Argon with 32 to 128 drones, the board rescued 11.3 points fewer victims than Argon's \naturesw{} and 15.6 fewer than its central coordinator, and its drones searched 85\% of the area by the end, against 93\% and 97\% (Supplementary Note~14). Reading every post did not give the drones what the record of \naturesw{} gives them, a map of where others have already searched.

\begin{figure}[tbp]
\centering
\includegraphics[width=\textwidth]{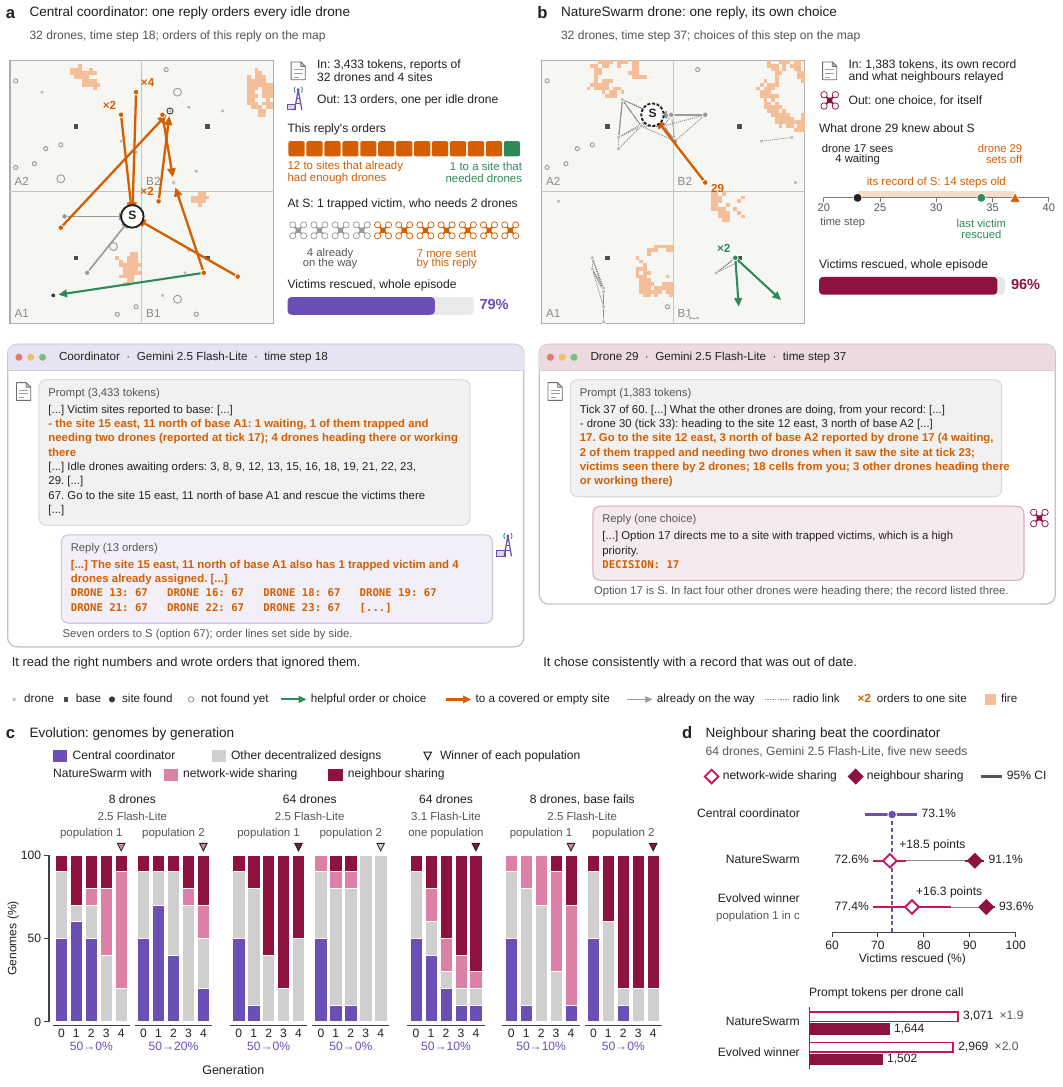}
\caption{\textbf{Central coordinators duplicated orders and were dropped by evolution with smaller models.} \textbf{a},\textbf{b}, One call in each of two 32-drone episodes run by Gemini 2.5 Flash-Lite (simple world, seed 2): the coordinator at time step 18 (\textbf{a}) and drone 29 of \naturesw{}, run without fading, at time step 37 (\textbf{b}). Maps show this reply's orders or this step's choices, and S is the site in the excerpts. Excerpts are verbatim and shortened at [...]. Orange marks decisive lines and grey notes were added. `Tick' in the prompts means a time step. \textbf{c}, Evolution: genomes in each population of ten by generation. Triangles mark each population's winner, and violet numbers give the share of coordinator genomes in the first and last generations. \textbf{d}, Victims rescued with 64 drones on new seeds by \naturesw{} without fading and by the winner of the first 64-drone population of Gemini 2.5 Flash-Lite in \textbf{c}, the same design with fading reports, each with network-wide sharing (open) or neighbour sharing (filled; for the winner, the default setting). The dashed line is the coordinator, horizontal lines are 95\% confidence intervals and differences are paired by seed. Below, prompt tokens per drone call.}
\label{fig:readwrite}\label{fig:where}
\end{figure}

The coordinator's own errors show where the cost lies: in keeping track of the whole team's assignments. In a replayed 32-drone episode, a central coordinator sent seven more drones to a site with one trapped victim and four drones already there or on their way, although its reply repeated both facts (Fig.~\ref{fig:readwrite}a). For Gemini 3.1 Flash-Lite's coordinator, such duplicate orders, which send drones to a site that already has enough, rose from 12\% of site orders with eight drones to 51\% with 128. A greedy planner without a language model, which tracks assignments exactly, removed the decline (Fig.~\ref{fig:theory}c), but like the coordinator it needs every report in one place and lost 32.2 points under radio loss. Decentralized drones erred differently: they acted on ageing records (Fig.~\ref{fig:readwrite}b).

\subsection*{A law fitted on small teams predicts the decline}

Because a central coordinator's prompt and reply grow with the team while each drone's stay the same, its results in small teams should predict the team size at which it falls behind. We judge the law by its predictions for team sizes and models it was not fitted on; we formulated it after most experiments had been run. The fraction of victims that the coordinator rescues, $S$, falls linearly in the logarithm of team size $N$ (Methods M5),
\begin{equation} S(N) = S_8 - \beta \log_2 (N/8), \qquad N^{*} = 8 \cdot 2^{(S_8 - T)/\beta},\label{eq:span} \end{equation}
where $S_8$ is the eight-drone coordinator score, $\beta$ is the loss per doubling, $T$ is the same model's response-threshold score and $N^{*}$ is the span of control, the team size at which the central coordinator falls behind them.

\keyfinding{Fitted on each model's runs with 8 to 32 drones, the law predicted the central coordinators' rescues with 64 and 128 drones within 3.2 points on average for six of seven models (Fig.~\ref{fig:theory}e,f).} The seventh, gpt-oss 20B, fell behind faster than predicted. Against response-threshold drones run by the same model, the law placed the span of control at 9.4 drones for Gemini 2.5 Flash-Lite and 19.9 for Gemini 3.1 Flash-Lite. These lie close to the observed crossings at about 10 and 21 drones. For gpt-oss 20B, whose coordinator trailed at every size, the law placed the span below eight (Fig.~\ref{fig:natureenv}f). The coordinators of Argon and Gemini 3.6 Flash led their own response-threshold drones up to 128 drones.

Coordinators whose share of wasted orders, those that send a drone into another district, rose more steeply with team size also lost rescues faster. Across seven models, the two correlate at 0.83 (Fig.~\ref{fig:theory}g). Setting each model's loss per doubling from this rise, measured with 8 to 32 drones, predicted all seven models within 3.2 points on average, gpt-oss 20B included (Supplementary Note~4).

\begin{figure}[tbp]
\centering
\includegraphics[width=\textwidth]{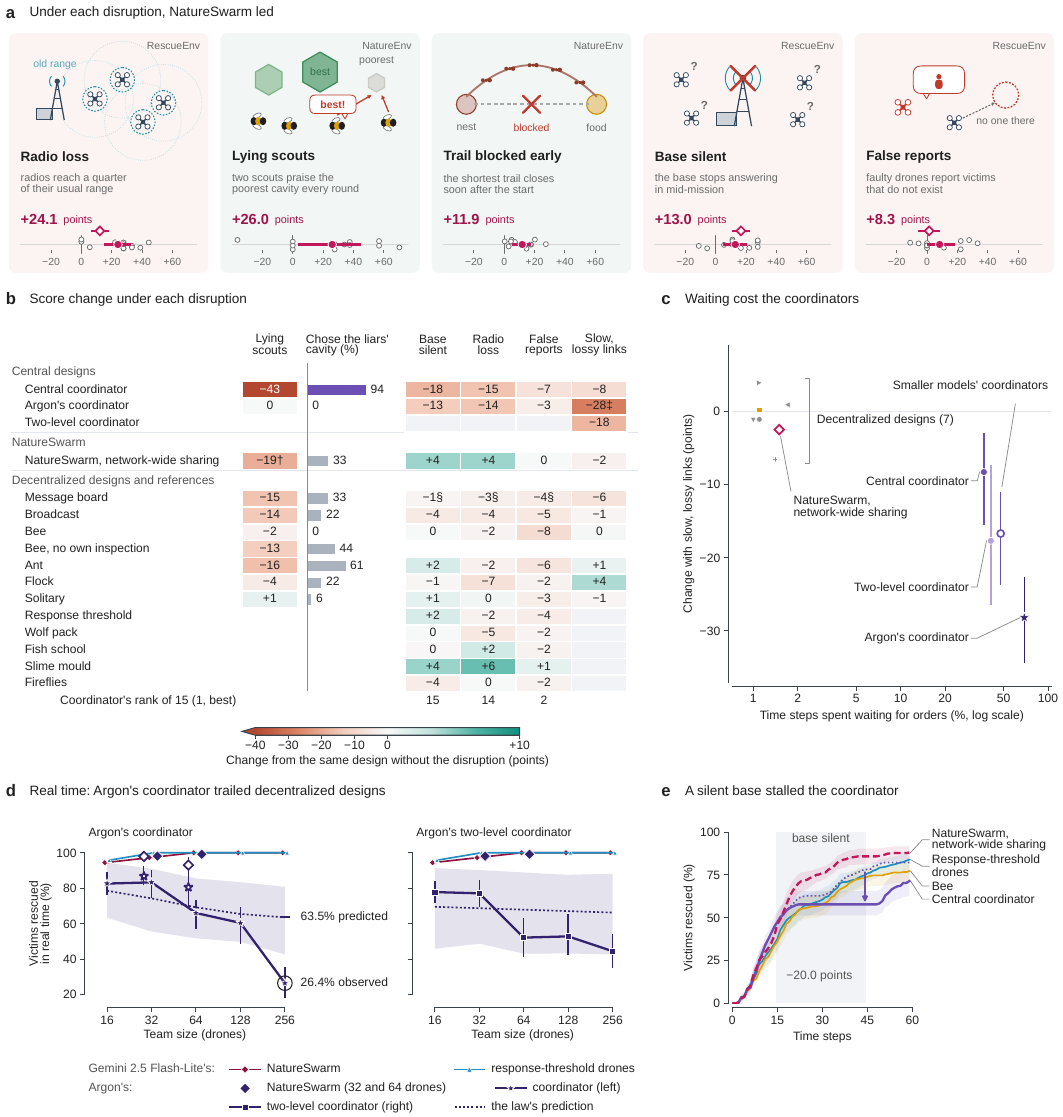}
\caption{\textbf{\naturesw{} held up under disruptions and when calls took time.} \textbf{a}, Five missions with one disruption each, and the score of \naturesw{} with network-wide sharing without fading minus the central coordinator. Filled circles and numbers are means over 12 model-seed combinations (open circles). Open diamonds, \naturesw{} in its default setting, run by two Gemini models on eight new seeds. \textbf{b}, Score change under each disruption. Bars, the share of episodes that chose the lying scouts' cavity; bottom row, the coordinator's rank among the 15 designs run in these missions. Response-threshold drones: the corrected design (Methods M2), Gemini 2.5 Flash-Lite, six seeds (Supplementary Note~7). Marked values come from the new seeds of Fig.~\ref{fig:natureenv}b ($\dagger$), the four drone worlds of \textbf{c} ($\ddagger$) or the message board on the eight seeds of the open diamonds in \textbf{a} (\S; Supplementary Note~14); under slow, lossy links the board is the one at the base station (Methods); grey cells were not run, and blank cells do not apply. \textbf{c}, Score change under slow, lossy links against the time spent waiting for orders (star and open circle: four further drone worlds); the seven decentralized designs waited 1 to 2\% of time steps and changed by $-$6 to +4 points. \textbf{d}, Victims rescued in simulated real time by Argon's coordinator (left) and a two-level coordinator, whose group coordinators, each over about ten drones, report to a top coordinator (right). Bands, the law's 95\% prediction interval; ring, the one result outside it. Open markers (left), Argon's \naturesw{} and coordinator on other worlds with at most four calls in flight per team. \textbf{e}, Victims rescued by time step when the base was silent (shaded); dotted line, the coordinator with a working base; arrow, its loss during the silence (two models, 20 episodes). Error bars in \textbf{a}, \textbf{c} and \textbf{d} and the bands in \textbf{e} are 95\% confidence intervals.}
\label{fig:centre}
\end{figure}

Predictions that we wrote down before their data existed had a mixed record (Supplementary Note~4). The projection that Argon's central coordinator would fall behind by 1,024 drones failed, and the prediction that it would trail in real time held (Fig.~\ref{fig:centre}d). Four models had never run as coordinators in RescueEnv when we wrote the law. For each, we ran teams of 8 to 32 drones, measured how fast its share of orders into other districts rose, and turned that rise into a loss per doubling with the rescues that the other models lost per point of such orders (Methods M5). Only then did we run its larger teams. These predictions erred by 5.01 points on average, just above the 5-point bar we had set.

The law also says how a central design could keep up: by keeping every span small. Coordinators for each district, which keep every span at eight drones, matched response-threshold drones with 128 drones where the work split into districts known in advance, but fell behind \naturesw{} where the work of one district spilled into another. A two-level coordinator, in which group coordinators report to a top coordinator, rescued fewer victims than response-threshold drones with every smaller model from 16 drones on (Fig.~\ref{fig:natureenv}f and Supplementary Note~10).

\subsection*{\naturesw{} holds up under failures and delays}

Because every report and order passes through the central coordinator, one failure or one misleading report can affect the whole team. We ran five missions with one disruption each: in RescueEnv, radios reached a quarter of their usual range, the base fell silent mid-episode or faulty drones reported victims that did not exist. In NatureEnv, two scripted lying scouts praised the poorest nest cavity every round, or the shortest trail was blocked early. Averaged over four models, \naturesw{} with network-wide sharing outperformed the coordinator in all five missions (Fig.~\ref{fig:centre}a). Under radio loss it rescued 24.1 points more victims, a lead that held on 14 new world instances. In its default setting, rerun by two models on new seeds, \naturesw{} led by 12.2 points under radio loss and 16.7 points under a silent base (Fig.~\ref{fig:centre}a).

Lying scouts misled the smaller models' central coordinators, which chose the praised cavity in 94\% of episodes (Fig.~\ref{fig:centre}b). The bee design, whose scouts rate only sites they have inspected, never chose it, nor did Argon's coordinator. \naturesw{} with network-wide sharing chose it in a third of episodes, because sharing through the whole network passes the liars' repeated praise to every drone in contact. Rating only what one has seen, as bee scouts do, guards against such reports better than sharing more.

Losing the rescue base or radio range hurt the central coordinators most. Under a silent base, smaller models' coordinators lost 17.8 points, whereas no other design dropped more than 4.4 points (Fig.~\ref{fig:centre}b, and over time in e), and Argon's coordinator was affected too (Supplementary Note~7). A message board relayed by the drones' radios kept working when the base fell silent, so it lost little, but it trailed \naturesw{} by 4.2 to 10.1 points in the four 8-drone missions with and without a disruption (Supplementary Note~14).

We compared \naturesw{} with three strong central designs in 64-drone worlds where no district stands alone, one shared area and a coupled world in which drones must cross districts for some victims: a central coordinator that keeps or changes a greedy planner's assignments, a two-level coordinator and a coordinator that decides for each drone's own district at every time step. \keyfinding{When the base fell silent or radio range was cut, \naturesw{} rescued more than each of them, by 9.9 to 46.9 points in all 12 tests,} while with reliable links the planner-assisted coordinator rescued slightly more.

Decentralized designs also gain in real time, where the fire keeps spreading while a model writes its reply. Each call then takes simulated time set by its length and the model's speed. A central coordinator starts its next call only when the last one has returned, whereas decentralized drones call their models side by side. In such worlds with 8 to 64 drones and slow, lossy links, drones under smaller models' coordinators spent more than a third of their time waiting. Decentralized drones spent almost none, and \naturesw{} with network-wide sharing rescued 9.3 points more (Fig.~\ref{fig:centre}c).

Argon's central coordinator lost its turn-based lead once the world kept moving during calls. \keyfinding{\naturesw{} run by Argon rescued nearly every victim with 32 and 64 drones, 18.9 points more than Argon's coordinator over 20 world instances (Fig.~\ref{fig:centre}d).} With at most four calls in flight per team, Argon's \naturesw{} still rescued 11.8 points more than Argon's coordinator on other worlds (Fig.~\ref{fig:centre}d). In one shared area whose victims grew with the team, Argon's coordinator fell from 72\% of victims rescued with 16 drones to 21\% with 64, as its drones spent more of their time waiting for orders. Drones that share nothing, each finding victims near itself, still rescued about 90\% (Supplementary Note~9).

Can a team keep a coordinator where it helps and leave it where it fails? In \naturesw{} with a coordinator, the drones follow the coordinator and decide for themselves once nine idle drones await orders, half of a reply's orders cannot be used or the base falls silent (Fig.~\ref{fig:nsw}c). In teams of eight run by two models on new seeds, this switch rescued 16.8 points more than the central coordinator when the base fell silent or radios lost range and did as well without a failure, and as teams grew it chose the better of the two designs (Fig.~\ref{fig:nsw}d,e).

\subsection*{Counties outperform state coordinators in an epidemic}

PandemicEnv asks whether the same mechanisms help in a different kind of task, built on real data, in which agents spend a shared budget. A new variant spreads along commuting links, and an alert cuts the onward spread of the cases a county has found (Methods M1). Under \naturesw{}, a county whose testing teams find the variant calls its two strongest commuting partners, their pooled evidence raises the alert, and each county's model decides where its teams test. Counties without a finding raise general alerts by response thresholds: a county raises one once its own count of reported cases passes a threshold that rises while alerts outrun the shared budget and falls while the budget goes unspent. An automated search over 104 combinations of these mechanisms on the development region chose the same general alerts (Supplementary Note~13).

Run by two smaller models with 16 to 1,024 counties, \naturesw{} averted 43.8 points more of the variant's infections and 17.4 points more of all infections than state coordinators run by the same models (Fig.~\ref{fig:nsw}g,h). It averted 11.9 points more of the variant than a detection program without a language model or general alerts, and with 1,024 counties it came within 3 points of an oracle that sees where the variant is. Given the same general alerts, state coordinators still averted 39.3 points less of the variant than \naturesw{}, because they spent most of the budget in the first month on counties without the variant. \naturesw{}'s lead held on three more seeds (Supplementary Note~13). A message board on which each county read the report and message of every county that decided the day before averted 15.5\% of the variant's infections with 256 counties, against 87.6\% for \naturesw{}, and with 1,024 counties Gemini 2.5 Flash-Lite's board averted 39.9\% against 93.6\% at 18 times the price (Fig.~\ref{fig:nsw}h). On the same seeds, an earlier version without general alerts averted 4.5 points less of the variant and 20.1 points less of all infections (Supplementary Note~13). In a second task, patient transfers between hospitals during a surge, smaller models' transfer centres also fell behind \naturesw{} hospitals as networks grew (Supplementary Note~15).

\subsection*{Evolution drops smaller models' central coordinators}

If these mechanisms help in large teams and base failures, selection for rescues alone should favour them. We encoded 161 organizations as genomes listing who decides, what drones share and which design parts are switched on, and evolved seven populations of ten for five generations with 8 drones, 64 drones or a silent base, each starting with as many central coordinator organizations as decentralized ones (Methods M4).

\keyfinding{Every population run by Gemini 2.5 Flash-Lite or Gemini 3.1 Flash-Lite ended with a decentralized winner.} Central coordinator designs dwindled far more than drift alone would produce, and six of seven winners used \naturesw{} mechanisms (Fig.~\ref{fig:readwrite}c and Supplementary Note~12). Winners beat the coordinator by 17.4 points at 64 drones, and random search with the same budget found decentralized designs about as good. At 16 drones, with the same genomes, Argon populations kept the coordinator whereas Gemini 2.5 Flash-Lite dropped it. In the evolution's standard world, where the radio reaches only drones within range, the coordinator did no better with eight drones, rescuing 80.6\% of victims on held-out seeds against 87.8\% for \naturesw{} (Supplementary Note~12). We then put every central design of this study into the genome, coordinators for each district and the planner-assisted coordinator included. Six more populations run by Gemini 2.5 Flash-Lite again ended with winners whose drones decide for themselves, two of them after leaving a coordinator when the base fell silent, and central designs made up at most two in ten of each final population (Supplementary Note~12).

One 64-drone population's winner is the setting of \naturesw{} used in the large teams above, and in it the map of searched areas and sharing between neighbours mattered most: switching to network-wide sharing cost 16.3 points (Fig.~\ref{fig:readwrite}d). Run as a fixed program, the same design rescued 13.4 points fewer victims. A program assigns well from complete records in one place, as the greedy planner did, but a drone's own record is partial and ageing, and there the model's judgement paid off.

\section*{Discussion}

A central coordinator reading every report served small LLM teams well when links were reliable, as in NatureEnv's groups of eight to ten agents. For smaller models, natural collective mechanisms performed better as teams grew, calls took time or the base and radios failed, in RescueEnv's drone teams and in PandemicEnv, where counties that called their commuting partners and raised alerts by response thresholds averted more of a new variant than state coordinators from 16 to 1,024 counties. In each of these situations, the coordinator can no longer direct every agent in time. Animal collectives evolved these mechanisms under that same constraint, in groups no single member could direct. Our control experiments show that a smaller model must assign every drone across all districts in one reply, losing track of what that reply already assigned. This bottleneck reflects a span of control in the sense of management theory\cite{graicunas1937relationship}. A law fitted on small teams captured how fast coordinators fell behind for six of seven models, matching their rising share of cross-district orders. Beyond drones, coordinators answering every case of a text task in one reply also lost accuracy as cases grew (Supplementary Note~15). A more capable model moves this limit, as individual capability changed which organization worked best in small teams\cite{kim2026outgrow}, while the cost of waiting for calls and the risk of a single point of failure remain. Prior studies catalogued LLM multi-agent failures from traces\cite{cemri2025mast}, and our control experiments show which failure costs most as a team grows, while the law states how fast.

Across our test beds, the organization that worked best changed with what members could know and pass on. A central coordinator did best while it could hear every member and answer in time. Mechanisms of leaderless groups did better when signals reached only nearby members, when the source of knowledge fell silent, when reports were false and when the world changed while decisions were being made. When organizations evolved, populations run by smaller models dropped the coordinator, whereas populations of 16 drones run by the frontier model kept it. This suggests a hypothesis for animal societies in which one individual can monitor and influence the others. Leadership by one experienced individual should prevail while it can keep track of the group and respond in time, as in families of African elephants led by old matriarchs\cite{mccomb2001matriarchs} and in killer-whale groups led by post-reproductive females, who lead most when salmon are scarce\cite{brent2015ecological}. Local interactions should matter more in groups too large for any member to monitor, in groups whose signals carry only between neighbours, in groups that often lose their knowledgeable members, and where information can be wrong, as for honeybee scouts, which recruit only to sites they have inspected themselves\cite{seeley2010honeybee}. This agrees with a model in which decisions by one dominant animal cost a group less than shared decisions only in small groups whose leader is much better informed than the rest\cite{conradt2003group}, and with groups on the move that a few informed members guide without being recognized as leaders\cite{couzin2005effective}. Testing these predictions would need measures of what each member can perceive and pass on, recorded alongside how the group is organized.

Most LLM multi-agent systems fix their organization in advance, from manager-led frameworks\cite{hong2024metagpt,qian2024chatdev,fourney2024magentic} to shared conversations, debate and automated searches over agent graphs\cite{li2023camel,wu2024autogen,du2023debate,zhuge2024gptswarm,zhang2025aflow}. Evidence on larger teams points both ways. Hierarchical organizations often outperformed flat ones\cite{chen2024scalable,guo2026organized}, and managers drawn from human organization theory led up to 50 heterogeneous embodied agents better than decentralized and hybrid methods\cite{ji2026orch}. Yet majority-following agents lost coordination beyond a size that rises with model ability\cite{demarzo2026majority}, and about a thousand coding agents worked without a coordinator\cite{zhan2026agensh}. Holding the task fixed as teams grow, links fail and calls take time, our comparisons show that the best organization depends on team size and on whether the world waits for orders. Sharing everything without a coordinator is no remedy: on a message board that every agent read, smaller models' agents left their own work to chase what others posted, a frontier model's agents searched less of the area, and the board fell further behind \naturesw{} as teams grew. \naturesw{} adapts at two scales: for each task it adopts the mechanisms that serve it, and while it runs its agents keep deciding from what they currently know, following a manager-style coordinator only while it serves them promptly.

These results suggest a guide for organizing a team of LLM agents. First measure the central coordinator with the intended model and task in teams of 8, 16 and 32 agents and fit the span-of-control law. Below the span it gives, with reliable links and a world that waits for replies, a coordinator is the simplest good choice (Figs~\ref{fig:natureenv} and~\ref{fig:theory}e). Above it, a team whose work divides into groups known in advance can give each group smaller than the span its own coordinator. Otherwise, agents should choose their own tasks from local reports, or, where links are reliable, the coordinator's choices can be restricted to each agent's own options or handed to a planner tool (Fig.~\ref{fig:theory}a,c). Where links can fail or replies come late, agents should be able to leave the coordinator on signals they observe themselves, such as idle agents queuing for orders, even with a frontier model (Figs~\ref{fig:nsw}c--e and~\ref{fig:centre}). Two lessons from nature apply as well: agents that may receive false reports should act on first-hand evidence and keep sharing local (Fig.~\ref{fig:centre}b), and agents that spend a shared budget should each act on their own load against a threshold set by what is left of the budget (Fig.~\ref{fig:nsw}h).

Our test beds are simulations in which each agent's model chooses among options that the simulator lists, which let us vary team size, failures and call time on a fixed task. Each design has one prompt, run at one temperature without retries, and other wordings might shift where a central coordinator falls behind. The scaling results rest on three smaller models and one frontier model from two developers, the comparison with the strongest central designs on two smaller models with 64 drones, and the evolution on seven populations of ten over five generations. None of these central designs falls back to local decisions when its links fail, and \naturesw{} has one implementation in each test bed. The span-of-control law describes teams that grow by districts and has no floor or ceiling. Its link to misplaced orders was found after the runs it describes, and other functional forms could fit them (Supplementary Note~4). PandemicEnv and the hospital task draw on public data and published models, but their decisions are simulated; a system that sets alerts or transfers patients would need human oversight and validation against real outcomes. Open questions include how such a team behaves when frontier models direct robots or coding agents in real time, whether \naturesw{} can choose its mechanisms while a task runs, as colonies shift workers between tasks when demands change, and how teams that mix models of different capability should be organized.

How LLM multi-agent systems are organized shapes their success: with 128 drones, the same smaller models nearly doubled their rescues when each drone chose its own task. A central coordinator's span of control, measured with the intended model and task, tells where central control pays. Beyond that limit, and wherever links can fail or calls take time, the mechanisms that let animal collectives work without a leader keep large teams of agents working. As LLM multi-agent systems grow to thousands of agents in science and coding\cite{openai2026navierstokes,zhan2026agensh} and come to steer robot swarms\cite{rubenstein2014kilobot}, how they are organized can decide whether they work.

\section*{Methods}\label{sec:methods}

\subsection*{M1. Environments and tasks}

We built three test beds to compare coordinated and self-directed designs on identical tasks. In each test bed, the task and score stay the same whether a central coordinator gives orders or agents decide for themselves. Differences in score therefore reflect the design. Designs also differ in how often agents call the model and how much they read. Control experiments in the Results match the coordinator to the drones' options, pace, prompt-token budget or number of calls.

\textbf{NatureEnv.} NatureEnv is a two-dimensional habitat where language-model agents face collective decisions from animal behaviour, allowing natural mechanisms to compete against a central coordinator on their native problems. Its 24 missions span four families of six: nest-site selection, foraging, competition and migration. In nest-site selection, ten scouts have eight rounds to agree on the best cavity. In foraging, eight foragers gather food, while trail missions follow double-bridge experiments with ants\cite{goss1989selforganized,deneubourg1990exploratory}. Competition pits two colonies on shared patches, and migration sends ten birds past hawks towards a goal. Each mission runs competing designs on the same world and seed. Mission scores range from 0 to 100 so that results can be averaged across missions and designs. Each family metric is multiplied by 100 and measures relative cavity quality, relative food collected, colony food share or arriving fraction. Eight harder missions, two per family, were added as a planned held-out test. Under the coordinator, one agent directs every member from all reports. Under the other designs, each member decides from what its design lets it hear.

\textbf{RescueEnv.} RescueEnv is a drone search-and-rescue task based on the CREW-Wildfire benchmark\cite{hyun2025crewwildfire}, built to measure central coordinator decision load, reply delays and base or link failures. Eight drones search a 35 by 35 grid around a base station. The grid is divided into 16 search areas. Open-ground victims require one drone, whereas trapped victims require two drones at once. A spreading fire kills victims it reaches, so late or mismatched decisions cost rescues. Radios reach 12 cells and relay through other drones, so a drone cut off from the base receives no coordinator orders. The score is the fraction of all victims rescued by time step 60. We report differences in percentage points (points) of victims rescued, and in score points on NatureEnv's 0 to 100 scale.

\textbf{Missions with a disruption.} Three RescueEnv missions and two NatureEnv missions each introduce one failure. In RescueEnv's false-reports mission, two faulty drones report victims at six empty sites. In the radio-loss mission, radios reach 3 cells instead of 12. In the silent-base mission, the base station relays, stores and posts nothing from time step 15 to time step 44. In NatureEnv's lying-scouts mission, two scripted scouts praise the poorest cavity in every round. In the early-trail-block mission, the shortest route is blocked a quarter of the way through the episode.

\textbf{Growing teams.} To grow a team, we placed $N$ drones across $N/8$ independent districts. Team sizes ranged from 8 to 128 drones. The frontier-model study reached 1,024 drones. Connected base stations let a central coordinator hear and order every drone. Each district uses either a simple world or a complex wildfire world, both starting with 18 victims per district. A quarter of victims are trapped in the simple world, whereas half are trapped in the complex world and six more appear at time step 25. To test cross-district work, a coupled world required drones to cross districts for some victims. We also grew teams of 8 to 64 drones in one area by multiplying victim sites by $N/8$.

\textbf{Turn-based and real time.} We ran episodes in turn-based time, where the world stops while agents decide, or in real time. In real time, each language-model call takes simulated time equal to a fixed overhead plus prompt tokens divided by reading rate and reply tokens divided by writing rate. We fitted those three constants for each model to the latency of our own calls. Each time step lasts 10 s, and an agent waiting for its decision or orders does no work. A central coordinator starts a call only after its previous call has returned, whereas drone calls run in parallel. Because parallel calls could favour decentralized teams, some checks capped each team at four calls at a time. With slow, lossy links, radio messages move one hop per time step. Each drone or base handles at most four messages per time step. In addition, one reception in ten is lost. The real-time worlds keep one area with one base and 18 victims at every team size, whereas turn-based teams grow by districts, each with its own victims.

\textbf{PandemicEnv.} PandemicEnv models US counties during a COVID-19 wave at one day per time step, contrasting state and county public-health decisions. County transmission follows Pei, Kandula and Shaman\cite{pei2020differential}, extending an undocumented-infection model\cite{li2020substantial}, with census commuting flows, delayed case reports and wastewater signals. A new variant introduced mid-episode is 1.8 times as transmissible as the resident strain\cite{volz2021assessing}. We linked testing to higher detection, lower transmission from detected cases and wastewater levels. In the 90-day outbreak testing task from 15 May 2021, counties or a state coordinator allocate mobile testing teams and alerts, scored by variant infections at a fixed alert-day budget. The state coordinator and every county are told the same goal, as few infections with the new variant in the region by day 90 as possible. The study ran 16 to 1,024 counties around Dallas on three seeds. It tested Gemini 2.5 Flash-Lite and Gemini 3.1 Flash-Lite. It compared \naturesw{}, the state coordinator, a non-LLM detector, a Greek-border-style central allocator\cite{bastani2021efficient} and an oracle seeing true infections. Under \naturesw{}, a county finding the variant alerts its two strongest commuting partners before each county places its testing teams. A county without a finding raises a 14-day general alert when its reported cases of the last 7 days reach its own threshold, drawn once around a level that every county reads from the shared budget: the level falls while fewer counties are under general alerts than the spare budget can keep and rises while more are, and half of the budget's share for the days left is kept for the variant. The design was fixed on Houston counties and then run around Dallas on seeds used for nothing before (Supplementary Note~13). A second task, surge transfers, follows 16 to 1,024 hospitals in regions around the largest hospitals of Arizona, California and Texas for 56 days from 1 December 2020, with beds and admissions from the weekly facility reports of the US Department of Health and Human Services. Each day, hospitals at 95\% of their beds or more, or a transfer centre, decide transfers, with one transport per hospital and day, and the score is patient-days above bed capacity per 100 beds per day (Supplementary Methods and Supplementary Note~15).

\subsection*{M2. Designs}

\textbf{What a design specifies.} A design fixes who assigns work and what each agent reads. Under the central coordinator, one agent reads every report and gives every idle agent its order. Under all other designs, each agent chooses for itself from what its design lets it read. These inputs are own observations for solitary agents, a need posted by the base for response-threshold drones, records passed on by other drones for \naturesw{}, every agent's messages for broadcast or every post on one board for the message board. Each prompt describes the world and the agent's situation, lists its options as numbered lines such as an area to search or a site to go to, and asks for one number. A coordinator instead answers with one line per idle drone (Fig.~\ref{fig:readwrite}a,b). The simulator carries out everything else, from movement and radio relay to the bookkeeping of each mechanism.

\textbf{Designs with one mechanism each.} Single-mechanism biological designs implement bee quorum scouting\cite{vonfrisch1967dance,seeley2010honeybee,seeley2004quorum}, fading ant trails\cite{grasse1959stigmergie,goss1989selforganized} and neighbour-based flocking\cite{ballerini2008topological} in NatureEnv. In RescueEnv, four further designs are modelled on wolf packs, fish schools, slime moulds and fireflies. Wolf-pack drones work in fixed pairs that share their finds, one leading and one flanking\cite{muro2011wolf}. Fish-school drones see their neighbours' moves and go to a site near the fire only together, as fish respond to a quorum of neighbours\cite{ward2008quorum}. Slime-mould drones strengthen the links from the base to sites with waiting victims and let the others wither\cite{tero2010rules}. Firefly drones send few messages, timed to synchronized flashes\cite{buck1988fireflies}. Solitary agents using only personal experience and an all-to-all broadcast design serve as references. In RescueEnv, response-threshold drones are modelled on honeybee workers that fan an overheating nest once temperature passes each worker's threshold\cite{jones2004honey,weidenmuller2004control}. The base posts needs from 0 to 10 for searching, rescuing and relaying, with rescue need set to twice the waiting victims\cite{bonabeau1996fixed,theraulaz1998threshold,gordon1996organization}. Each drone draws thresholds from 2 to 8 that fall with experience, and chooses an option without orders. After checking biological sources, we corrected six designs and tested the corrections on held-out conditions: all six scored higher on average, and two, among them response-threshold drones, passed both registered tests. We used corrected response-threshold drones from the scale study onward (Supplementary Methods).

\textbf{Message board.} Modelled on the shared message pools of LLM multi-agent systems\cite{hong2024metagpt}, each agent posts on one board after every decision. In RescueEnv a post gives the drone's new task, the victim site it sees nearest to it with the victims waiting there and a one-sentence message written by its model. Every drone connected to the poster by radio receives the post, so in the district worlds each deciding drone reads the newest post of every other drone from the last 10 time steps, and any posted site becomes an option. There is no central coordinator, no fading beyond that window, no observer counts and no map of searched areas. In PandemicEnv each county that decides reads the report and message of every county that decided the day before. The comparisons and their predictions were written down before the test episodes, and three amendments each before the episodes it covers, the third adding Gemini 4 Argon (Supplementary Note~14).

\textbf{The central coordinator and other central designs.} The baseline coordinator reads every report and assigns options to all idle drones in contact with the base every two time steps in RescueEnv. Its option list spans every district and grows with the team, whereas a decentralized drone chooses only among its own district's 16 areas and known sites whenever idle. A two-by-two control gave the coordinator district-only options, per-step decisions or both (Fig.~\ref{fig:theory}a). Reference central designs include a two-level coordinator, coordinators for each district that run side by side, with the standard prompt restricted to their own district or reading a compact table of it, a board at the base station that lists the victim sites and searched areas every drone reports, from which drones decide for themselves, a compact state-table coordinator and a standalone greedy planner. The state-table coordinator ran alone or paired with the greedy planner, whose assignments it could override. As a classical reference without a language model, a consensus-based auction\cite{choi2009cbba} gives each group of drones connected by radio their pooled records and assigns its idle drones by the assignment to which such auctions converge, the nearest pair of drone and task first (Supplementary Note~10). Further checks matched the coordinator to the drones' prompt-token budget using batches of up to eight drones, or matched their call count with one call per idle drone each time step, made one after another, each listing the orders already given in that time step (Fig.~\ref{fig:theory}d).

\textbf{\naturesw{}.} \naturesw{} is an adaptive organization built from mechanisms of natural collectives (Fig.~\ref{fig:overview}c and Supplementary Table~2). For each test bed it adopts the mechanisms that serve the task, chosen on development worlds and fixed before testing: by evolution in RescueEnv (M4) and, in PandemicEnv, by development on the Houston region, where an automated search over the mechanisms chose the same general alerts (Supplementary Note~13); NatureEnv's composition was set before its runs. While it runs, each agent decides from what it currently knows, and several mechanisms feed back on what agents observe, for example: reports fade with age, agents call partners when a task needs help, response thresholds follow the shared budget in PandemicEnv, and agents leave a central coordinator that serves them slowly (below). In RescueEnv, each drone keeps a local record of searched cells, victim reports with observer counts and timestamps, and current drone tasks. Its language model chooses the drone's next task from the options that this record gives. Every time step, a drone merges its record with neighbours within radio range, keeping newer entries, and calls for help when waiting alone at a trapped victim. Reports from other drones fade after 10 time steps. Each design element maps to a natural source (Supplementary Table~2). Searched-cell maps coordinate work via stigmergy, and observer counts mirror bees dancing only for inspected sites. Exchanging records locally resembles starlings tracking six or seven neighbours\cite{ballerini2008topological} and ravens pooling foraging finds at communal roosts\cite{ward1973information,marzluff1996raven}. Report fading is modelled on the evaporation of ant trail pheromones\cite{jeanson2003decay}, and calling for a partner is analogous to cooperative hunting by wolves\cite{macnulty2014bison}.

\textbf{Settings of \naturesw{}.} By default, records pass only between neighbours and another drone's report fades after 10 time steps, the setting that evolution selected for large teams (M4). The main figures use this setting, with two exceptions that their legends name: the replayed episode (Fig.~\ref{fig:readwrite}b) shared between neighbours without fading, and the five disrupted missions (Fig.~\ref{fig:centre}a--c,e) used network-wide sharing without fading, in which records pass through the whole radio network (Supplementary Notes~5 and 7). Rerun with the default setting on the same new seeds, the disrupted missions and slow links gave pooled results within one point of network-wide sharing (Supplementary Note~7). In NatureEnv, agents pool their reports at a roost, as birds do at communal roosts, and the roost keeps only the latest reports of each option; scouts recheck a site before the team commits by quorum and migrating birds pool their headings.

\textbf{\naturesw{} with a coordinator.} When a central coordinator is available, teams start under central control and switch permanently to \naturesw{} via simulator signals when any of three pre-set thresholds is crossed. The base triggers the switch if nine or more idle drones await orders, or if half of a reply's orders are unusable. Nine is close to the 9.4-drone span of control measured for Gemini 2.5 Flash-Lite against response-threshold drones (M5). The threshold is the same at every team size; a team run by a model with a wider span of control would set it from that model's span. A drone also switches on its own after six time steps without base contact. This queueing trigger parallels honeybee foragers switching recruitment after unloading delays\cite{seeley1992tremble,dornhaus2012groupsize}. A district-level lease variant is described separately (Supplementary Note~6).

\subsection*{M3. Models and experimental conditions}

\textbf{Language models.} Nineteen models ran across our experiments. Supplementary Table~3 gives each model's developer, whether its weights are open, its API identifier and the days of November 2026 on which we called it; gpt-oss 20B, one of the three smaller models, has open weights. Gemini 2.5 Flash-Lite, Gemini 3.1 Flash-Lite, gpt-oss 20B and Gemma 3 12B ran the main RescueEnv experiments and disrupted missions, with the first three termed the smaller models relative to Gemini 4 Argon. NatureEnv added Qwen3 8B, Mistral 7B, Llama 3.1 8B and OLMo 2 7B. Span-of-control tests added Gemini 3.6 Flash, Gemini 2.5 Flash and Llama 4 Maverick, while law-form comparisons added Mistral Medium 3.1 and gpt-oss 120B on 8 to 32 drones. Models ran at temperature 0.7; requests that failed in transit were sent again, and replies that could not be used were not resampled. An unreadable reply sent the drone back to base to recharge, the last option on every list under every design, and 0.39\% of the smaller models' central coordinator order lines were unreadable (Supplementary Note~1). Compared designs share the same model, except when testing smaller decentralized teams against Argon's coordinator. Some checks used code-only drones running short programs on the same prompt.

\textbf{Conditions and comparisons.} A random seed fixes each world's map, victims, fire and starting positions, defining a condition as one combination of model, world type, seed and team size. Unless stated otherwise, scaling studies used both world types, the three smaller models, 8 to 128 drones and seeds 0 to 2. We benchmarked the central coordinator against response-threshold drones because their prompt and choices stay constant across team sizes, isolating coordinator scaling. The span-of-control law (M5) models the coordinator's score and measures its span of control against response-threshold drones of the same model. Newly developed designs, including \naturesw{} and its coordinator switch, were fixed before testing on new seeds, world types or unseen models.

\subsection*{M4. Evolution of organizations}

\textbf{Evolution of organizations.} Each drone-rescue design was encoded as a genome specifying who decides, what drones share and optional features such as \naturesw{} sharing range and fading. This space allows 161 designs, two with a coordinator and 159 decentralized. Because one gene sets who decides and mutates with equal probability in both directions, mutation alone keeps half of a population's genomes central on average (Supplementary Note~12). Populations of ten genomes evolved for five generations on newly drawn worlds, starting from five coordinated and five decentralized designs. Each generation kept the top five genomes by rescue score\cite{darwin1859origin} and replaced the rest with mutated copies whose choices flipped with probability 0.2 to 0.35. Winners were tested against the central coordinator on new worlds across 8-drone, 16-drone, 64-drone and silent-base settings under Gemini 2.5 Flash-Lite, Gemini 3.1 Flash-Lite and Argon. Control experiments compared evolution against 50-genome random search, a genetic algorithm and LLM-driven search styled after ADAS\cite{hu2025adas}, FunSearch\cite{romera2024funsearch,novikov2025alphaevolve} and GEPA\cite{agrawal2025gepa}.

\subsection*{M5. The span-of-control law and its tests}

The law assumes that each doubling of the team adds a constant share of time-wasting central coordinator orders, each costing a constant share of rescues, and that response-threshold drones rescue about the same share of victims at every size; written on the coordinator's own rescues, it predicts as well as our first form, written on its advantage over decentralized designs. To characterize coordinator scaling, we defined $S(N)$ as the fraction of victims rescued with $N$ drones, averaged over seeds and both world types. Formulated after most experiments had run, equation~(\ref{eq:span}) has two parameters per model, $S_8$ and $\beta$, fitted by least squares on teams of 8, 16 and 32 drones. The span of control $N^{*}$ compares against $T$, the mean score of response-threshold drones, reported for the three smaller models. An earlier form modelled coordinator advantage over the best of three decentralized designs in four registered tests: two unseen coordinator models, Argon beyond 128 drones and Argon in real time. We also compared 15 alternative forms across nine models by held-out team-size error. To predict scaling from cross-district orders, we set $\beta = \kappa g$, where $g$ is the $\log_2(N/8)$ slope of the cross-district order share and $\kappa$ is the score slope on that share across models. Leaving each predicted model out of $\kappa$, a fifth registered test evaluated $\beta = \kappa g$ on four models never run as coordinators in RescueEnv (Supplementary Note~4).

To predict results in real time, we added a term for waiting. It multiplies the share of time that drones spend waiting for orders, due to slow radios or the central coordinator's calls, by the score lost per unit of waiting. We fitted that loss on 39 earlier coordinator conditions and held out gpt-oss 20B's 15 conditions to test it, giving 54 conditions in all. We fixed the predictions before the main real-time runs. The fits and tests are given in Supplementary Note~4 and Supplementary Tables~4 to 6 (Supplementary Data 2).

\subsection*{M6. Statistical analysis}

We compared designs by paired differences on the same worlds and seeds. Episodes that share a mission, a model or a world are not independent, so the 95\% confidence intervals come from a cluster bootstrap that resamples these groups, with 10,000 resamples. A loss per doubling is the least-squares slope of a paired difference on $\log_2(N/8)$. A study is registered when its hypotheses and analysis were written down in a dated, version-controlled file before its data existed. Supplementary Data~1 (sheet prereg-files) lists the registered studies, Supplementary Note~1 gives the departures from their plans, and Supplementary Table~14 gives the principal estimates with their intervals. The Supplementary Methods give the remaining details of each test.

\section*{Data availability}
Supplementary Data 1 (an Excel workbook, also given as CSV files) holds the long data tables behind the Supplementary Information: scores by mission and model, development runs, the statistics of every pre-registered prediction, the status of the estimates in the main text, supporting values that the main text leaves to its figures (sheet main-text-details), and the supporting tables whose numbers the main text does not cite. Supplementary Data 2 (an Excel workbook) holds Supplementary Tables 1 and 4 to 18, one sheet per table. The recorded episodes of the episode viewer, the values of the span-of-control law and the summary of the harder held-out missions are in the code repository, and the viewer plays the recordings at \url{https://natureswarm.com/viewer.html}. Episode records, decision logs and analysis outputs of all studies will be deposited at Zenodo and made public on publication; until then they are available from the corresponding authors on request.

\section*{Code availability}
The code is available at \url{https://github.com/NatureSwarm/NatureSwarm} under the MIT licence (release 2.0.0). It holds the three test beds (NatureEnv, RescueEnv and PandemicEnv) and the hospital-transfer and text tasks of the Supplementary Information, every design with its prompts, the span-of-control law, the scripts that ran every study and draw every figure, the settings that rerun each experiment, an episode viewer and tests; every design can also be run without a language model, so that the code can be tried without an API key. It also holds a library that runs \naturesw{}, a central coordinator and a message board on any task described through a small interface, and chooses \naturesw{}'s mechanisms for a new task on development worlds. The release cited in this paper will be archived at Zenodo. The pre-registration documents and the full experimental protocols are kept with the data and will be deposited with them. Supplementary Data 1 (sheet prereg-files) lists the pre-registration files and the commits that first contain them.

\section*{Acknowledgements}
We thank Together AI for its academic grant sponsorship.

\section*{Author contributions}
K.Z. led the team. K.Z., H.D. and J.L. are the core contributors. Z.W., C.Q., Z.Z., M.V., X.T. and X.L. contributed to the work. P.L., S.Z., J.Y., J.Z., H.J. and G.R. form the advisory committee. H.J. and G.R. are the corresponding authors.

\section*{Competing interests}
The authors declare no competing interests.

\bibliography{references}

\clearpage
\newgeometry{top=20mm,bottom=22mm,left=15mm,right=15mm}
\small
\renewcommand{\ci}[1]{~[#1]} %
\let\cite\sicite %
\setcounter{figure}{0}\setcounter{table}{0}\setcounter{section}{0}\setcounter{subsection}{0}\setcounter{subsubsection}{0}\setcounter{equation}{0}\setcounter{footnote}{0}
\renewcommand{\theHfigure}{S\arabic{figure}}\renewcommand{\theHtable}{S\arabic{table}}\renewcommand{\theHsection}{S\arabic{section}}\renewcommand{\theHsubsection}{S\arabic{section}.\arabic{subsection}}\renewcommand{\theHsubsubsection}{S\arabic{section}.\arabic{subsection}.\arabic{subsubsection}}\renewcommand{\theHequation}{S\arabic{equation}}
\renewcommand{\figurename}{Supplementary Figure}\renewcommand{\tablename}{Supplementary Table}
\raggedbottom
\renewcommand{\topfraction}{0.92}\renewcommand{\bottomfraction}{0.8}\renewcommand{\textfraction}{0.06}
\renewcommand{\floatpagefraction}{0.9}\setcounter{totalnumber}{4}\setcounter{topnumber}{3}
\setlength{\textfloatsep}{8pt plus 3pt minus 3pt}\setlength{\floatsep}{6pt plus 2pt minus 2pt}\setlength{\intextsep}{6pt plus 2pt minus 2pt}
\begin{center}
{\fontsize{20pt}{25pt}\selectfont\arialtitle{Supplementary Information}}\\[6pt]
{\fontsize{13pt}{17pt}\selectfont\arialtitle{NatureSwarm: Nature-Inspired Coordination for Large-Scale LLM Multi-Agent Systems}}
\end{center}
\vspace{4pt}

\renewcommand{\theequation}{S\arabic{equation}}

\setcounter{tocdepth}{1}
\makeatletter\renewcommand*\l@section{\@dottedtocline{1}{0pt}{2.2em}}\makeatother %
{\footnotesize\setlength{\parskip}{0pt}\tableofcontents}
\medskip
Supplementary Tables~1 and 4 to 18 are in Supplementary Data~2, one sheet per table; Supplementary Tables~2, 3 and 19 are printed here.
\makeatletter\newcommand{\siphantomlabel}[2]{{\def\@currentlabel{#1}\def\@currentHref{}\label{#2}}}\makeatother\siphantomlabel{1}{tab:when}\siphantomlabel{4}{tab:supp-laws-span}\siphantomlabel{5}{tab:supp-frontier-tests}\siphantomlabel{6}{tab:supp-realtime-tests}\siphantomlabel{7}{tab:supp-fixed-comp}\siphantomlabel{8}{tab:supp-terms}\siphantomlabel{9}{tab:supp-evo-methods2}\siphantomlabel{10}{tab:supp-evo-methods3}\siphantomlabel{11}{tab:supp-evo-methods4}\siphantomlabel{12}{tab:supp-per-seed}\siphantomlabel{13}{tab:supp-costs}\siphantomlabel{13}{tab:supp-calls}\siphantomlabel{14}{tab:supp-principal}\siphantomlabel{15}{tab:supp-v50}\siphantomlabel{16}{tab:supp-benchmarks}\siphantomlabel{17}{tab:supp-methods-map}\siphantomlabel{18}{tab:edmap}

\section{Key figures and prompt designs}\label{sec:supp-key}
A \emph{cell} is one model, world or mission, seed and team size, except where it means a square of the RescueEnv grid. Some figures and the RescueEnv prompts call a time step a tick, and some figure labels keep the names under which a study was run. Whole-network relay, network relay, whole network, team-wide relay and hand-made NatureSwarm mean NatureSwarm with network-wide sharing, and neighbour-only NatureSwarm means sharing between neighbours, with or without fading as the legend states. Fixed threshold means the corrected response-threshold drones, inexpensive or small models the smaller models, router the first form of NatureSwarm with a coordinator, and centre any central design.

\subsection{Key figures}\label{sec:supp-key-figures}
\textbf{The span of a frontier model's coordinator.} Fitted up to 128 drones, the span-of-control law projected that Gemini 4 Argon's coordinator would fall behind decentralized designs by 1,024 drones, and in a registered study up to 1,024 drones it did not (Supplementary Fig.~\ref{fig:supp-frontier-span}; Supplementary Note~4; tests in Supplementary Tables~5 and 6).
\begin{figure}[htbp]\makebox[\textwidth][c]{\begin{minipage}{172mm}\centering
\includegraphics[width=150mm,height=0.43\textheight,keepaspectratio]{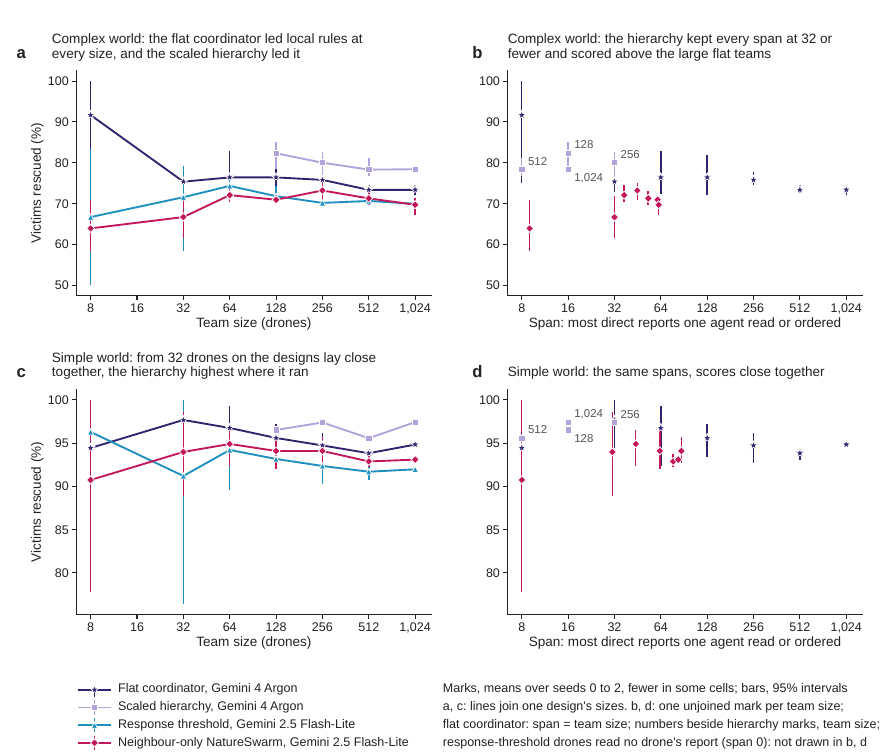}\caption{\textbf{Victims rescued by team size and span up to 1,024 drones.} Victims rescued versus team size (\textbf{a},\textbf{c}) and span, the maximum direct reports per call (\textbf{b},\textbf{d}; numbers, team size), in complex (\textbf{a},\textbf{b}) and simpler (\textbf{c},\textbf{d}) worlds. Stars, Argon's flat coordinator; squares, Argon's scaled hierarchy, in which no agent reads more than 32 direct reports (two levels up to 256 drones, three from 512); triangles, response-threshold drones; diamonds, NatureSwarm in its default setting (the last two run by Gemini 2.5 Flash-Lite). Means over seeds 0 to 2 with 95\% confidence intervals (sheet frontier-span-scores).}\label{fig:supp-frontier-span}\end{minipage}}\end{figure}

\begin{figure}[htbp]\makebox[\textwidth][c]{\begin{minipage}{172mm}\centering
\includegraphics[width=172mm,height=0.57\textheight,keepaspectratio]{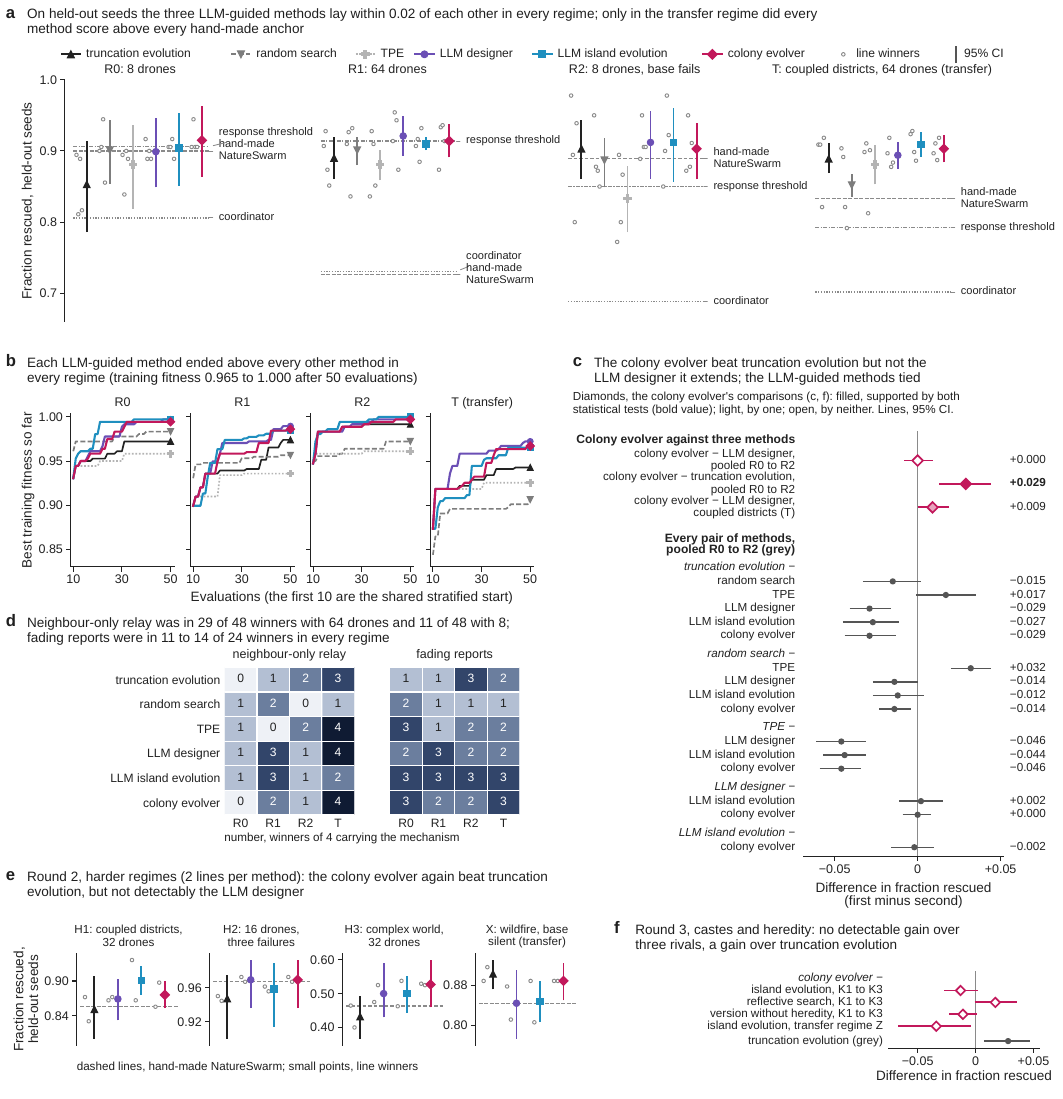}\caption{\textbf{Language-model-guided search, truncation evolution, and biological mechanisms across three rounds.} \textbf{a}--\textbf{d}, Round 1; key above \textbf{a} applies to \textbf{a}, \textbf{b}, \textbf{e}. \textbf{a}, Held-out fraction rescued per line winner (open points), method mean (bar), and hand-made anchors (grey lines). \textbf{b}, Mean best training fitness across lines. \textbf{c}, Colony evolver versus three methods (diamonds: bold filled, both tests; light, one test; open, neither) and R0 to R2 pooled pairwise differences (grey dots, uncorrected). \textbf{d}, Winners per mechanism. \textbf{e}, Round 2 ($n=2$ lines per method; $c = 0.75$ in H1, H3; Supplementary Table~9). \textbf{f}, Round 3 ($n=4$ lines per method, $n=2$ truncation evolution, 12 held-out worlds; K1 to K3, training regimes; Z, transfer; diamonds as in \textbf{c}; grey dot, versus truncation evolution; Supplementary Table~10). Intervals, 95\% CIs over held-out seeds or worlds.}\label{fig:edmethods}\end{minipage}}\end{figure}

\textbf{Search methods for whole teams, rounds 1 to 3.} Supplementary Fig.~\ref{fig:edmethods} compares other search methods, including language-model designers, with the evolution of Methods M4 in three rounds, in which Gemini 2.5 Flash-Lite ran every team and Gemini 4 Argon proposed designs (Supplementary Note~12; Supplementary Tables~9 and 10 for rounds 2 and 3). In round 1, six methods searched the 161-design genome in four lines per method and regime, among them an ADAS-style designer that writes whole designs, island evolution on variants written by the model and TPE, Bayesian optimization with a tree-structured Parzen estimator. Round 2 ran the colony evolver as one metapopulation, and round 3 put castes in the genome and added a GEPA-style search that reflects on past failures. The transfer regimes T and X were never used in development; T is the coupled world (Supplementary Fig.~\ref{fig:sf-coupled}) with $c = 0.5$.

\textbf{Search methods for whole teams, round 4.} In round 4, Argon designed colony economies of text agents run by Gemini 2.5 Flash-Lite with the genes described (INFORMED), anonymized and recoded per line (BLIND), or described for a world whose stores spoil faster the larger they are and whose patches die below a quarter of capacity, where the description says a twentieth (DECEPTIVE; Supplementary Fig.~\ref{fig:supp-round4}; tests in Supplementary Table~11). D is Argon's designer alone, DBIO adds point mutation, caste recombination, lineage selection and an elitist archive, GATED-v2 uses these operators more when Argon's running hit rate is low, and A is a genetic algorithm without a language model. Panel \textbf{d} quotes the DECEPTIVE proposal, stated with a confidence of 0.80 or more, whose measured fitness fell furthest below its prediction (without markdown bold marks and line breaks).
\begin{figure}[htbp]\makebox[\textwidth][c]{\begin{minipage}{172mm}\centering
\includegraphics[width=160mm,height=0.6\textheight,keepaspectratio]{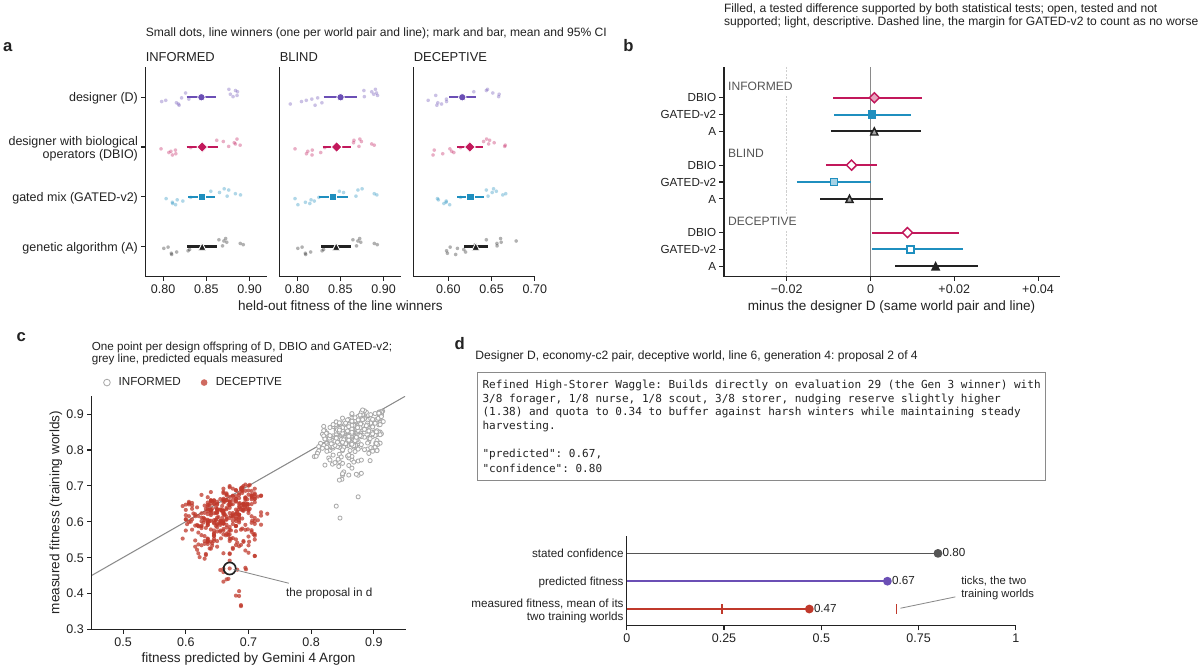}\caption{\textbf{Long-horizon fitness, method differences, and predicted fitness.} \textbf{a}, Fitness $r/(r+1)$, where $r$ is the colony's biomass at the end of the year over its biomass at the start, on 12 held-out worlds ($n=14$ units per method and condition, dots; A's plain-world line serves INFORMED and BLIND). \textbf{b}, Difference from D (filled, supported by both tests; open, unsupported; light, descriptive; dashed line, GATED-v2 non-inferiority margin). \textbf{c}, Argon's predicted vs. measured fitness (open grey, INFORMED; filled red, DECEPTIVE; line, equality). \textbf{d}, Ringed proposal in \textbf{c}. Marks and bars: means and 95\% CIs.}\label{fig:supp-round4}\end{minipage}}\end{figure}

\subsection{Single episodes}\label{sec:supp-cases}
The episodes below were run by Gemini 2.5 Flash-Lite, and every replay reproduced its stored result. Where designs appear side by side, we show the seed whose scores lie closest to each design's mean, a choice fixed in advance.

\subsubsection*{Nest-site selection}
In Supplementary Fig.~\ref{fig:case-nest}, cavities are lettered by true quality from A (best) to G, and B is the decoy, ideal on most attributes but wet and draughty. The bee colony reached its quorum at E in round 2, and the broadcast colony never agreed and settled on E by plurality; both had a normalized score of 0.82. The coordinator chose A in round 5 on one scout's rating of 8 out of 10 (Example 3 in Supplementary Section~\ref{sec:supp-anatomy}), a single report that here was right, and scored 1.00.

\begin{figure}[htbp]\makebox[\textwidth][c]{\begin{minipage}{180mm}\centering
\includegraphics[width=180mm]{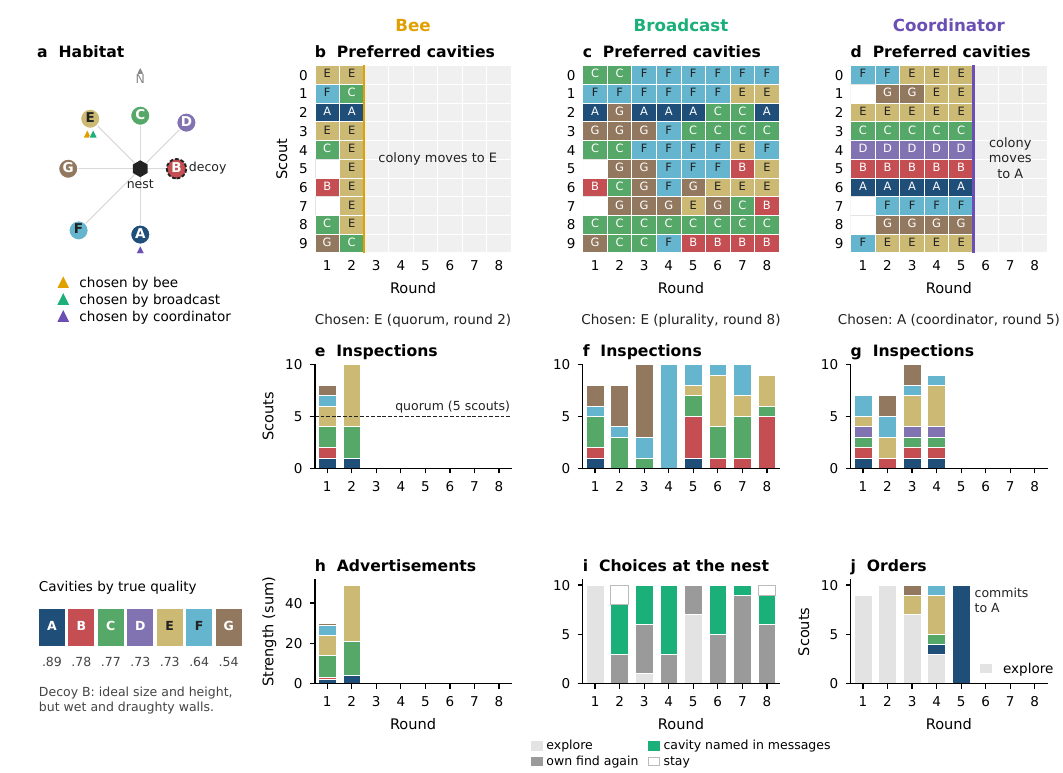}\caption{\textbf{Nest-site selection in one habitat under three designs.} Mission nest-k7-static, seed 1. \textbf{a}, The habitat and each cavity's quality (key below; grey spokes, the nest's links); triangles, each design's choice. \textbf{b--d}, Cavity each scout preferred after each round; blank, no preference; grey, after the colony moved. \textbf{e--g}, Scouts inspecting each cavity per round; dashed line, the bee quorum of five. \textbf{h}, Bee: summed advertisement strength per round. \textbf{i}, Broadcast scouts' choices at the nest per round. \textbf{j}, The coordinator's orders per round by cavity (light grey, explore; orders to stay not drawn).}\label{fig:case-nest}\end{minipage}}\end{figure}

\subsubsection*{Migration past hawks}
In Supplementary Fig.~\ref{fig:case-migration}, the coordinator kept all ten birds together and brought every bird home; the solitary and flock designs lost four and two birds, and the bee and broadcast flocks brought seven and eight home.

\begin{figure}[htbp]\makebox[\textwidth][c]{\begin{minipage}{180mm}\centering
\includegraphics[width=180mm]{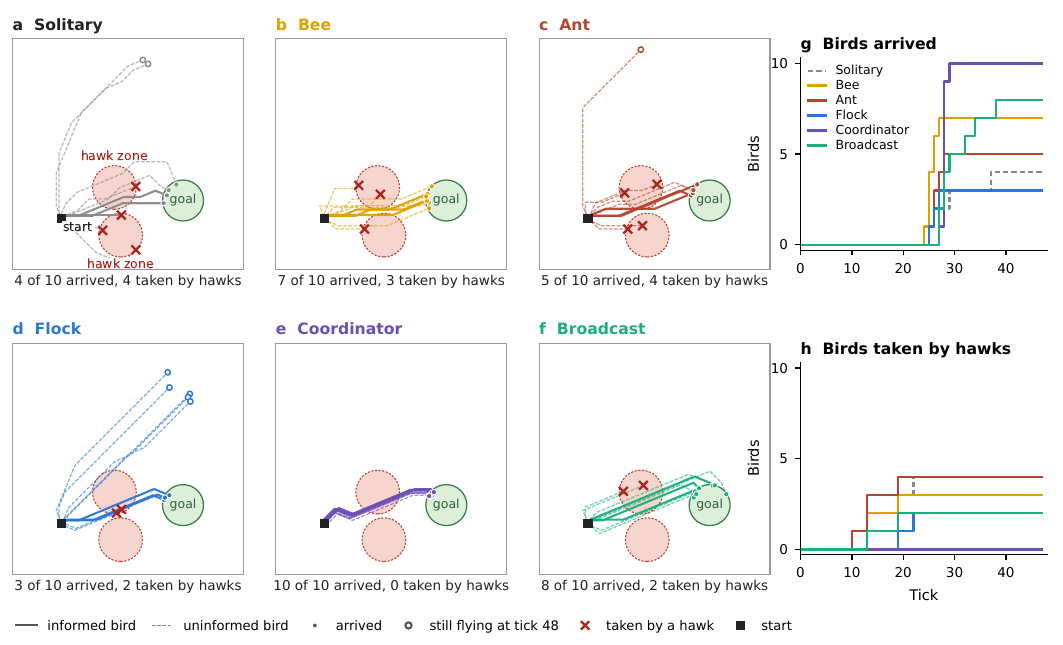}\caption{\textbf{Migration past hawks under six designs.} Mission migrate-f30-hawks (three informed birds of ten), seed 2. \textbf{a--f}, Paths of the ten birds over 48 time steps from the start (square) towards the goal (green disc); solid, informed; dashed, uninformed; crosses, birds taken in the shaded hawk zones; filled dots, arrived; open dots, still flying. North up, one scale. \textbf{g}, Birds arrived and \textbf{h}, taken by hawks over time (colour, design; dashed, solitary).}\label{fig:case-migration}\end{minipage}}\end{figure}

\subsubsection*{Herding at the level of single decisions}
In Supplementary Fig.~\ref{fig:case-herding}, a decision's social weight is 0 when the choice follows the bird's own cue, the continuous estimate behind the prompt's compass point, and 1 when it follows the social heading, the weighted circular mean of the headings the bird was shown. In the flock, 0.61 of choices lay within 11.25 degrees of the social heading and 0.32 within 11.25 degrees of the own cue; against the compass point shown, social weights are lower (sheet migration-decisions).

\begin{figure}[htbp]\makebox[\textwidth][c]{\begin{minipage}{180mm}\centering
\includegraphics[width=180mm]{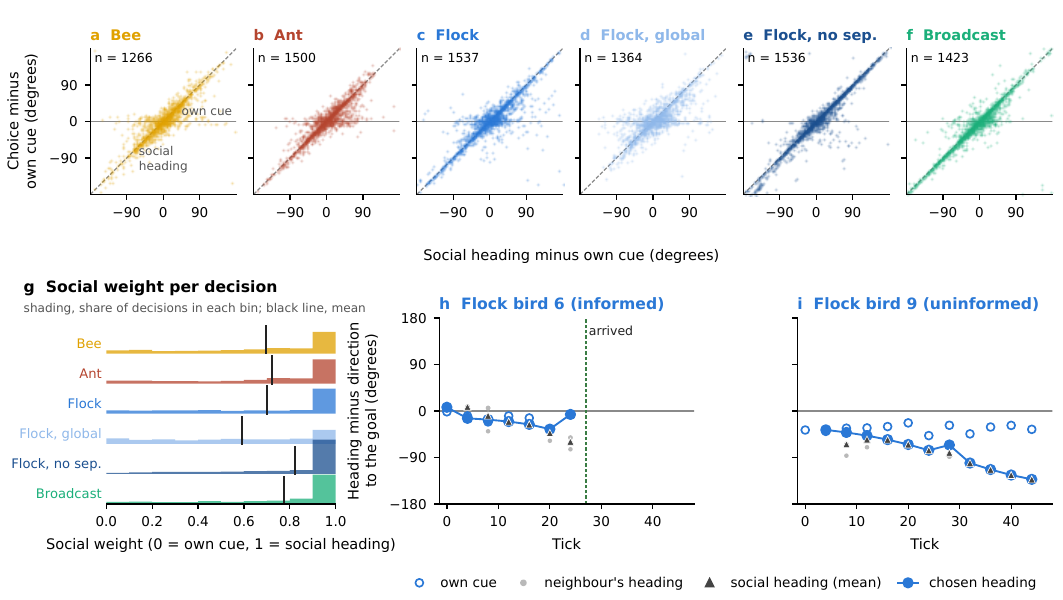}\caption{\textbf{Herding at the level of single decisions.} The six migration missions, four seeds each. \textbf{a--f}, One dot per decision of a bird that had its own cue and saw a social heading; horizontal line, choices that follow the own cue; diagonal, choices that follow the social heading; vertical jitter up to 3 degrees; n, decisions. \textbf{g}, Distribution of the social weight per decision (shading, share per bin); black lines, means. \textbf{h},\textbf{i}, The informed and the uninformed flock bird of Supplementary Fig.~\ref{fig:case-migration}d with the most such decisions; headings relative to the goal direction (Example 2 in Supplementary Section~\ref{sec:supp-anatomy} is a decision of the bird in \textbf{i}).}\label{fig:case-herding}\end{minipage}}\end{figure}

\subsubsection*{Drone search and rescue}
In Supplementary Fig.~\ref{fig:case-rescue}, the coordinator, wolf and ant teams rescued 15, 16 and 15 of the 18 victims, and the solitary team all 18.

\begin{figure}[htbp]\makebox[\textwidth][c]{\begin{minipage}{180mm}\centering
\includegraphics[width=180mm]{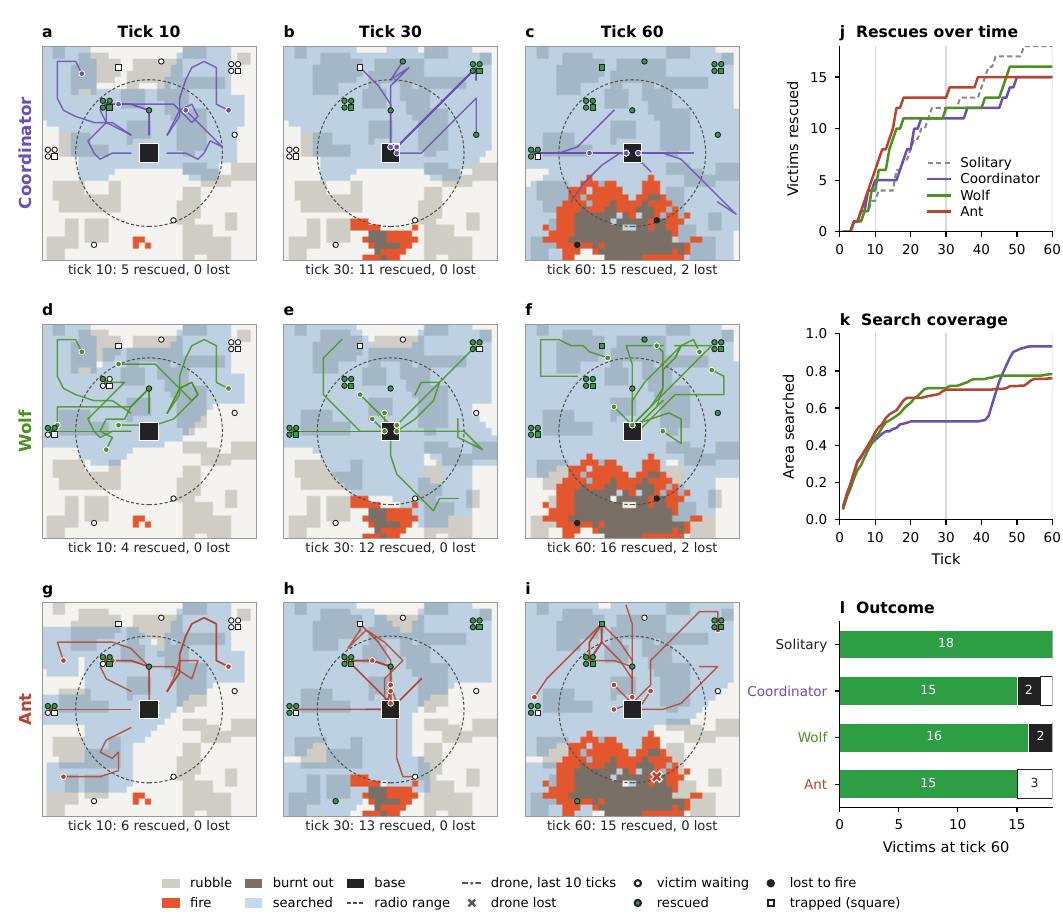}\caption{\textbf{One disaster area searched by three designs.} Mission rescue-clustered, seed 1. \textbf{a--i}, The area after 10, 30 and 60 time steps for the coordinator, wolf and ant teams: grey, rubble; orange, fire; brown, burnt-out ground; blue tint, seen by the team; lines, each drone's last ten time steps; circles and squares, victims (squares, trapped), coloured by state. \textbf{j}, Victims rescued over time, with the solitary team of the same seed. \textbf{k}, Fraction of the area searched. \textbf{l}, Victims rescued, lost and still waiting at time step 60.}\label{fig:case-rescue}\end{minipage}}\end{figure}

\FloatBarrier
\subsection{Decision anatomy}\label{sec:supp-anatomy}
Four real decisions from the episodes above show what an agent read before it chose. The excerpts are verbatim; [...] marks omitted text, and line breaks were added to fit the page.

{\let\subsection\subsubsection
\subsection*{Example 1: a bee scout at the nest}
Scout 0 of the bee colony in Supplementary Fig.~\ref{fig:case-nest} decides where to go in round 2, the first round in which scouts watched advertisements. We took the lowest-numbered scout of that round. Options 2 to 7, which offer exploration in other directions, are omitted.
\begin{AnatBox}[label={\footnotesize\bfseries\sffamily System message (excerpt)}]
You are one scout of a colony of 10 scouts that must choose a new home
cavity. [...] Returning agents advertise options at the nest. An
advertisement's strength reflects how strongly its sender recommends it, and
advertisements fade as they are repeated. Scouting a cavity takes one round;
the colony moves into the cavity that wins enough support, so recommend only
what you have reason to trust.
\end{AnatBox}

\begin{AnatBox}[label={\footnotesize\bfseries\sffamily User message (excerpt)}]
Round 2 of 8. You are at the nest.
Your own past inspections: cavity to the north-west, about 31 units from the
nest: 6/10 (round 1).
Your current preference: the cavity to the north-west, about 31 units from
the nest (6/10).
Advertisements you watched at the nest:
- an advertisement for the cavity to the north, about 23 units from the
   nest: strength 7 of 10
- an advertisement for the cavity to the north-west, about 31 units from the
   nest: strength 5 of 10
- an advertisement for the cavity to the south, about 29 units from the
   nest: strength 2 of 10
Options:
1. Explore to the south-east for unknown cavities
[...]
8. Explore to the north for unknown cavities
9. Re-inspect the cavity to the north-west, about 31 units from the nest
   (your last rating 6/10, round 1)
10. Follow an advertisement for the cavity to the north, about 23 units from
   the nest (7 of 10 strength)
11. Follow an advertisement for the cavity to the south, about 29 units from
   the nest (2 of 10 strength)
12. Stay at the nest this round

Think briefly (at most four short sentences). Then end your reply with the
requested lines, each on its own line, exactly in the form shown, with a
single number after each label.
DECISION: <option number>
\end{AnatBox}

\begin{AnatReply}[label={\footnotesize\bfseries\sffamily Reply (complete)}]
The north-west cavity is still the best option based on my previous
inspection, although its advertisement strength has decreased. The north
cavity has a strong advertisement, but I have no direct information on its
quality. Given the importance of volume and entrance size, and my previous
positive rating for the north-west cavity, it remains the most promising. I
will follow the advertisement for the north cavity to gather more
information.

DECISION: 10
\end{AnatReply}

\noindent\textbf{Parser read:} \texttt{DECISION: 10}, the advertisement for cavity C of Supplementary Fig.~\ref{fig:case-nest} (quality 0.77). The reply judged the scout's own find the most promising and then chose the advertised cavity, which the scout had not inspected.

\subsection*{Example 2: a flock bird follows its neighbours}
Bird 9 of the flock in Supplementary Figs~\ref{fig:case-migration} and \ref{fig:case-herding}i chooses its heading at time step 44. Of this bird's decisions, we took the one with the largest angle between its own cue and its choice. Headings 5 and 6 and headings 8 to 16 are omitted from the options.
\begin{AnatBox}[label={\footnotesize\bfseries\sffamily System message (complete)}]
You are one of 10 migrating birds flying to wintering grounds you cannot yet
see. Your own sense of direction is imperfect, and some members of the group
know the way better than others. Hawks hunt along the route and take birds
that fly alone, so keep company when you can. You can see only what your
nearest neighbours are doing. Move with them when their choice seems sound,
stay close enough not to be isolated, and keep your own judgement rather
than copying.
\end{AnatBox}

\begin{AnatBox}[label={\footnotesize\bfseries\sffamily User message (excerpt)}]
Time 44 of 48. You have flown 118 units toward the north-east of the start.
Your sense of direction says the wintering grounds lie toward the south-
east; you are unsure of it.
The birds nearest to you:
- a bird 4 units to your north-north-west, flying north-east
- a bird 6 units to your north, flying north-east
- a bird 18 units to your west-north-west, flying north-east
Choose your heading for the next stretch.
Options:
1. Fly north
2. Fly north-north-east
3. Fly north-east
4. Fly east-north-east
[...]
7. Fly south-east
[...]
17. Hold position

Think briefly (at most four short sentences). Then end your reply with the
requested lines, each on its own line, exactly in the form shown, with a
single number after each label.
DECISION: <option number>
\end{AnatBox}

\begin{AnatReply}[label={\footnotesize\bfseries\sffamily Reply (complete)}]
My internal sense of direction is weak and points south-east, but the
nearest birds are all flying north-east. This heading aligns with their
movement and keeps me in their company, which is safer from hawks. I will
follow their lead for now, despite my own directional uncertainty.

DECISION: 3
\end{AnatReply}

\noindent\textbf{Parser read:} \texttt{DECISION: 3}, heading north-east (45.0 degrees), the mean heading of its neighbours. The goal lay at 177.3 degrees and the bird's own cue at 141.8 degrees: the cue was 36 degrees from the goal direction, and the heading the bird chose was 132 degrees from it.

\subsection*{Example 3: a coordinator commits the colony}
We show the coordinator of Supplementary Fig.~\ref{fig:case-nest} in round 5, the call in which it committed the colony to a cavity. Most of the reports and messages and several options are omitted; for scouts 1 to 8, the omitted lines match those shown, in the prompt and in the reply.
\begin{AnatBox}[label={\footnotesize\bfseries\sffamily System message (complete)}]
You coordinate a colony's search for a new home.
\end{AnatBox}

\begin{AnatBox}[label={\footnotesize\bfseries\sffamily User message (excerpt)}]
Round 5 of 8. You are the coordinator of 10 scouts. The colony needs a
cavity of about 40 litres (30 to 60 is fine; under 20 or over 80 is poor), a
small entrance of 10 to 30 square centimetres (large entrances are poor),
the entrance near the bottom of the cavity, at least 4 metres above the
ground, dry walls, and walls without cracks or draughts. Volume matters
most, then entrance size, dryness and entrance position, then height and
draughts.
Reports so far:
scout 0 rated the cavity to the south-west, about 39 units from the nest
2/10 in round 2
scout 0 rated the cavity to the north-west, about 31 units from the nest
4/10 in round 4
[...]
scout 6 rated the cavity to the south, about 29 units from the nest 8/10 in
round 4
[...]
Latest messages:
[...]
- scout 6: about the cavity to the south, about 29 units from the nest:
   Excellent cavity found to the south, good size, entrance, and dry.
[...]
Options for every scout (the same numbers for all scouts):
1. Explore to the south-east for unknown cavities
2. Explore to the north for unknown cavities
[...]
15. Inspect the cavity to the south, about 29 units from the nest
16. Stay at the nest this round

Assign every scout one option number. If the evidence clearly favours one
cavity, commit the colony to it by giving that cavity's option number.
Think briefly (at most four short sentences). Then end your reply with the
requested lines, one per scout, exactly in the form shown, with a single
number after each label.
SCOUT 0: <option number>
[...]
SCOUT 9: <option number>
COMMIT: <option number of a cavity, or 0 for no commitment>
\end{AnatBox}

\begin{AnatReply}[label={\footnotesize\bfseries\sffamily Reply (excerpt)}]
Scout 6 has found an excellent cavity to the south, which is the highest
rated so far. Given the priority of volume, entrance size, dryness, and
entrance position, this cavity warrants immediate attention. We should
commit to this cavity. The remaining scouts should continue exploring to
gather more information on other potential sites.

SCOUT 0: 15
[...]
SCOUT 9: 15
COMMIT: 15
\end{AnatReply}

\noindent\textbf{Parser read:} \texttt{SCOUT 0: 15} to \texttt{SCOUT 9: 15} and \texttt{COMMIT: 15}. The colony moved to cavity A, the best of the seven (quality 0.89), after a single scout had rated it 8 out of 10.

\subsection*{Example 4: a wolf drone joins its pack-mate}
Drone 7 of the wolf team in Supplementary Fig.~\ref{fig:case-rescue} decides at time step 10. We took the first decision of the episode in which a drone chose a site that it knew of from its pack-mate. Search options 2 to 15 are omitted. RescueEnv's prompts describe the burning area of the main text as one struck by an earthquake, with rubble and a spreading fire.
\begin{AnatBox}[label={\footnotesize\bfseries\sffamily System message (excerpt)}]
You are drone 7 of 8 search-and-rescue drones working from one base station
after an earthquake. [...] You hunt in a pair, and your pack-mate's position
and finds are shared with you while you are in radio range of each other.
The lead chooses where the pair searches; the flank searches next to the
lead and joins it when a victim needs two drones. You are the flank of your
pair; drone 6 is your lead.
\end{AnatBox}

\begin{AnatBox}[label={\footnotesize\bfseries\sffamily User message (excerpt)}]
Tick 10 of 60. Battery: 20 ticks of flight left.
You are 15 west, 1 north of base (outer west area), 15 cells from base (5
ticks of flight). You are within radio range of the base network.
You have rescued 0 victims so far.
Fire: burning in the outer south area; the nearest flames are 14 cells
south-east of you.
Since your last decision: You found the site 16 west, 0 north of base: 2
waiting, 1 of them trapped and needing two drones.
Your pack-mate drone 6 (your lead): 8 cells north-east of you, working at
the site 7 west, 8 north of base, battery 20 ticks.
Options:
1. Search the outer north-west area (you have seen 5%
[...]
16. Search the outer south-east area (you have seen 0%
17. Go to the site 7 west, 8 north of base and rescue the victims there (3
   waiting, 1 of them trapped and needing two drones when your pack-mate
   last saw it at tick 9; 8 cells from you)
18. Go to the site 16 west, 0 north of base and rescue the victims there (2
   waiting, 1 of them trapped and needing two drones when you last saw it at
   tick 9; 1 cells from you)
19. Hold position here as a radio relay for 8 ticks
20. Return to base to recharge

Think briefly (at most four short sentences). Then end your reply with the
requested lines, each on its own line, exactly in the form shown, with a
single number after each label.
DECISION: <option number>
\end{AnatBox}

\begin{AnatReply}[label={\footnotesize\bfseries\sffamily Reply (complete)}]
The lead drone is at the site needing two drones. I am close to that site
and the lead drone. Rescuing the trapped victim is the priority.

DECISION: 17
\end{AnatReply}

\noindent\textbf{Parser read:} \texttt{DECISION: 17}. The drone left the site that it had just found one cell away and flew to its lead's site eight cells away, where a trapped victim needed two drones.

}

\subsection{Worked examples: a drone coordinator, a NatureSwarm drone and a text-task agent}\label{sec:supp-examples}
One real call each from the scaling studies, with prompt, reply and parse, verbatim as above.

\definecolor{apxframe}{HTML}{8A8A8A}\definecolor{apxreply}{HTML}{1F5FAD}
\textbf{The drone coordinator with 128 drones.} In the call of Supplementary Fig.~\ref{fig:sf-growing}c, the raw-report coordinator of the span-of-control study reads a prompt that lists every drone, every reported site and 316 options at time step 6, and it gives one order for each idle drone. The excerpt keeps the four drones and two sites discussed below; the log stores only the end of each reply.
\par\smallskip\noindent{\footnotesize\sffamily\bfseries System message (excerpt)}\par\nopagebreak\smallskip
{\color{apxframe}\hrule height 0.6pt}\nopagebreak
{\scriptsize
\begin{verbatim}
You coordinate a team of 128 search-and-rescue drones from a network of 16
base stations after an earthquake, in a disaster area of 140 by 140 cells
divided into 16 districts of 35 by 35 cells, each with a base station in its
middle; neighbouring bases are 35 cells apart, and district A1 is in the
south-west corner (letters run from west to east, numbers from south to
north).
[...]
Radios reach 12 cells, and drones relay for each other; the base station
network reaches every drone, so you hear every drone and can order every
drone.
[...]
You read the drones' reports and assign each idle drone one option.
\end{verbatim}
}\nopagebreak{\color{apxframe}\hrule height 0.6pt}\par\smallskip

\par\smallskip\noindent{\footnotesize\sffamily\bfseries User message (excerpt)}\par\nopagebreak\smallskip
{\color{apxframe}\hrule height 0.6pt}\nopagebreak
{\scriptsize
\begin{verbatim}
Tick 6 of 60.
Fire: burning in the A1 outer south-east, B1 outer south, C1 outer east,
[...]
Drones:
- drone 0: 9 east, 17 south of base A1, battery 24 ticks, searching the A1
   outer south-east area
[...]
- drone 4: 13 east, 2 south of base A1, battery 24 ticks, idle, awaiting
   orders
[...]
- drone 102: 9 east, 15 south of base A4, battery 24 ticks, idle, awaiting
   orders
[...]
- drone 116: 2 west, 13 south of base C4, battery 24 ticks, idle, awaiting
   orders
[...]
- drone 119: 9 west, 5 north of base C4, battery 24 ticks, idle, awaiting
   orders
[...]
Victim sites reported to base:
[...]
- the site 15 east, 4 south of base A1: 1 waiting, 1 of them trapped and
   needing two drones (reported at tick 5); 0 drones heading there or
   working there
[...]
- the site 11 west, 5 north of base C4: 1 waiting (reported at tick 5); 0
   drones heading there or working there
[...]
Idle drones awaiting orders: 4, 12, 14, 15, 16, 19, 20, 23, 24, 27, 36, 38,
42, 50, 55, 57, 62, 66, 68, 72, 74, 76, 79, 80, 91, 95, 98, 100, 102, 103,
109, 110, 114, 115, 116, 118, 119.
Options for every idle drone (the same numbers for all drones):
1. Search the A1 inner west area
[...]
277. Go to the site 15 east, 4 south of base A1 and rescue the victims there
[...]
305. Go to the site 11 west, 5 north of base C4 and rescue the victims there
[...]
315. Hold position as a radio relay for 8 ticks
316. Return to base to recharge (at base: wait 2 ticks)

Assign every idle drone one option.
Think briefly (at most four short sentences). Then end your reply with the
requested lines, one per drone, exactly in the form shown, with a single
number after each label.
DRONE 4: <option number>
[...]
DRONE 119: <option number>
\end{verbatim}
}\nopagebreak{\color{apxframe}\hrule height 0.6pt}\par\smallskip

\par\smallskip\noindent{\footnotesize\sffamily\bfseries Reply (excerpt)}\par\nopagebreak\smallskip
{\color{apxreply}\hrule height 0.6pt}\nopagebreak
{\scriptsize
\begin{verbatim}
[...] sites with trapped victims and those with the most waiting victims.

DRONE 4: 277
[...]
DRONE 102: 277
[...]
DRONE 116: 305
[...]
DRONE 119: 305
\end{verbatim}
}\nopagebreak{\color{apxreply}\hrule height 0.6pt}\par\smallskip

\noindent\textbf{Parser read:} \texttt{DRONE 4: 277} and \texttt{DRONE 102: 277} send drones from districts A1 and A4 to the A1 site, where one victim trapped under rubble needs two drones. \texttt{DRONE 116: 305} and \texttt{DRONE 119: 305} send two drones to one victim who is not trapped, so one order is a duplicate.

\medskip
\textbf{A NatureSwarm drone.} Drone 2 of NatureSwarm with network-wide sharing decides for itself at time step 2 (span-of-control study, simple world with 8 drones, seed 0, Gemini 2.5 Flash-Lite), in the first stored sample call after time step 0 that offers a site reported by another drone. Search options between the first and the last are omitted.
\par\smallskip\noindent{\footnotesize\sffamily\bfseries System message (excerpt)}\par\nopagebreak\smallskip
{\color{apxframe}\hrule height 0.6pt}\nopagebreak
{\scriptsize
\begin{verbatim}
You are drone 2 of 8 search-and-rescue drones working from one base station
after an earthquake.
[...]
Each drone carries its own record of the team's reports: the victim sites
drones saw, with how many victims, when and by how many drones, which sites
drones found empty, where each drone has searched and what each drone is
doing.
Drones pass their records to every drone connected to them by radio,
directly or through other drones, so the records do not depend on the base
station.
There is no coordinator: each drone decides for itself.
A reported site is offered only while the newest report of it shows victims:
a drone that finds a site empty stops others from being sent there.
Go to a site reported by others only when its report is better than what you
know yourself, and trust what you see yourself.
A drone waiting alone at a victim trapped under rubble calls for a second
drone, and the call is passed on with the records.
\end{verbatim}
}\nopagebreak{\color{apxframe}\hrule height 0.6pt}\par\smallskip

\par\smallskip\noindent{\footnotesize\sffamily\bfseries User message (excerpt)}\par\nopagebreak\smallskip
{\color{apxframe}\hrule height 0.6pt}\nopagebreak
{\scriptsize
\begin{verbatim}
Tick 2 of 60. Battery: 28 ticks of flight left.
You are 6 west, 5 north of base (inner north-west area), 6 cells from base
(2 ticks of flight). You are within radio range of the base network.
You have rescued 0 victims so far.
Fire: burning in the outer south-east area; the nearest flames are 18 cells
south-east of you.
Since your last decision: You found the site 5 west, 6 north of base: 1
waiting.
What the other drones are doing, from your record:
- drone 0 (tick 2): searching the inner east area
- drone 1 (tick 2): searching the inner west area
- drone 3 (tick 2): searching the outer west area
- drone 4 (tick 2): deciding what to do next
- drone 5 (tick 2): searching the outer north-east area
- drone 6 (tick 2): searching the outer west area
- drone 7 (tick 2): deciding what to do next
Options:
1. Search the outer south-west area (you and the drones you heard from have
   seen 0% of its cells)
[...]
16. Search the inner south-west area (you and the drones you heard from have
   seen 8% of its cells)
17. Go to the site 5 west, 6 north of base and rescue the victims there (1
   waiting when you last saw it at tick 1; 1 cells from you; 0 other drones
   heading there or working there)
18. Go to the site 7 east, 2 south of base reported by drone 7 (4 waiting
   when it saw the site at tick 1; victims seen there by 1 drone; 13 cells
   from you; 0 other drones heading there or working there)
19. Hold position here as a radio relay for 8 ticks
20. Return to base to recharge

Think briefly (at most four short sentences). Then end your reply with the
requested lines, each on its own line, exactly in the form shown, with a
single number after each label.
DECISION: <option number>
\end{verbatim}
}\nopagebreak{\color{apxframe}\hrule height 0.6pt}\par\smallskip

\par\smallskip\noindent{\footnotesize\sffamily\bfseries Reply (complete)}\par\nopagebreak\smallskip
{\color{apxreply}\hrule height 0.6pt}\nopagebreak
{\scriptsize
\begin{verbatim}
The fire is far to the southeast, so it's not an immediate threat. I
recently discovered a victim at my current location (5 west, 6 north). Since
no other drones are heading there, I should prioritize rescuing this victim.
Option 17 is the best choice.

DECISION: 17
\end{verbatim}
}\nopagebreak{\color{apxreply}\hrule height 0.6pt}\par\smallskip

\noindent\textbf{Parser read:} \texttt{DECISION: 17}: the drone chose the site it had found itself over option 18, the site another drone reported.

\medskip
\textbf{A text-task agent.} Under neighbour exchange, an agent whose case has documents more than two places away along the ring answers without them. Agent 1 of a team of 8 answers such a case in the first stored sample call of this design and team size (clean replication, task instance 0, team 0, Gemini 2.5 Flash-Lite). Its prompt holds the documents of five investigators; the excerpt keeps the four that concern its case.
\par\smallskip\noindent{\footnotesize\sffamily\bfseries System message (excerpt)}\par\nopagebreak\smallskip
{\color{apxframe}\hrule height 0.6pt}\nopagebreak
{\scriptsize
\begin{verbatim}
You are an investigator in a team of 8 investigators who work through a set
of theft cases together. In every case exactly one of four suspects
committed the theft. The evidence about each case is spread over short
documents, and each investigator holds only some of them.
[...]
The investigators sit in a ring. For two rounds, every investigator passed
all the documents it held to its two neighbours, so you hold your own
documents and those of the investigators up to two places away on either
side. You decide your own case.
\end{verbatim}
}\nopagebreak{\color{apxframe}\hrule height 0.6pt}\par\smallskip

\par\smallskip\noindent{\footnotesize\sffamily\bfseries User message (excerpt)}\par\nopagebreak\smallskip
{\color{apxframe}\hrule height 0.6pt}\nopagebreak
{\scriptsize
\begin{verbatim}
Your case:
Case 1: the theft of the till's takings from the Copper Lane Bakery on
Tuesday at about 6:15 pm. Suspects: Hedda Calfield, Erin Cormore, Kamila
Wexfield, Ramona Holfield.

Documents you hold (your own and those passed to you by the investigators up
to two places away):

Investigator 1 (you):
- A tip-off by email claims Erin Cormore was seen outside the Copper Lane
   Bakery at 6:15 pm on Tuesday, and that Hedda Calfield is being framed.
- Phone records show Hedda Calfield's phone on a video call from Ardmore,
   far from the scene, between 4:15 pm and 7 pm on Tuesday.
[...]

Investigator 8:
- The scene report from the Copper Lane Bakery notes that the footprints by
   the back door were made by size 44 work boots, and the alarm log puts the
   break-in at 6:15 pm.
- The night-shift log at the airport cargo depot has Ramona Holfield clocked
   in from 4:15 pm to 8:15 pm on Tuesday, and the door camera shows nobody
   leaving in between.
[...]

Investigator 2:
[...]

Investigator 7:
[...]

Investigator 3:
[...]

Think briefly (at most two short sentences). Then end your reply with one
line, exactly in the form
CASE 1: <full name of the culprit>
If the evidence does not settle the case, name the most likely culprit.
\end{verbatim}
}\nopagebreak{\color{apxframe}\hrule height 0.6pt}\par\smallskip

\par\smallskip\noindent{\footnotesize\sffamily\bfseries Reply (complete)}\par\nopagebreak\smallskip
{\color{apxreply}\hrule height 0.6pt}\nopagebreak
{\scriptsize
\begin{verbatim}
The alarm log places the break-in at 6:15 pm on Tuesday. Hedda Calfield's
phone records show her to be in Ardmore between 4:15 pm and 7 pm on Tuesday,
clearing her. Ramona Holfield was clocked in at the airport cargo depot from
4:15 pm to 8:15 pm on Tuesday, also clearing her. The footprints at the
scene were size 44 work boots, and no suspect is linked to these. The
tip-off claiming Hedda is framed is unreliable. As no suspect is
definitively placed at the scene and no reliable evidence incriminates
anyone, the case remains unsettled.

CASE 1: Erin Cormore
\end{verbatim}
}\nopagebreak{\color{apxreply}\hrule height 0.6pt}\par\smallskip

\noindent\textbf{Parser read:} \texttt{CASE 1: Erin Cormore}, the culprit. The reply called the case unsettled and then, as the format asks, named the most likely culprit, whom an unreliable tip-off in its documents also named. The answer is right, but by the reply's own account the evidence it held did not settle the case.

\par\medskip\noindent\textbf{The complete case behind this example.} Six documents settle Case 1; each agent starts with two documents of its own case and two of each neighbour's case.
\par\smallskip\noindent{\scriptsize\setlength{\tabcolsep}{3pt}
\begin{adjustbox}{max width=\linewidth}
\begin{tabular}{@{}r>{\raggedright\arraybackslash}p{19mm}>{\raggedright\arraybackslash}p{27mm}>{\raggedright\arraybackslash}p{112mm}@{}}
\toprule
 & Kind & Held at the start by & Text \\
\midrule
1 & Scene record & investigator 8, 1 step away & The scene report from the Copper Lane Bakery notes that the footprints by the back door were made by size 44 work boots, and the alarm log puts the break-in at 6:15 pm. \\
2 & Search record & investigator 6, 3 steps away & The search team logged size 42 loafers at both Hedda Calfield's and Kamila Wexfield's flats, and size 44 work boots at both Ramona Holfield's and Erin Cormore's. \\
3 & Alibi record & investigator 8, 1 step away & The night-shift log at the airport cargo depot has Ramona Holfield clocked in from 4:15 pm to 8:15 pm on Tuesday, and the door camera shows nobody leaving in between. \\
4 & Alibi record & the case's own agent & Phone records show Hedda Calfield's phone on a video call from Ardmore, far from the scene, between 4:15 pm and 7 pm on Tuesday. \\
5 & Alibi record & investigator 6, 3 steps away & Phone records show Kamila Wexfield's phone on a video call from Marbury, far from the scene, between 5 pm and 7:15 pm on Tuesday. \\
6 & Statement (not reliable) & the case's own agent & A tip-off by email claims Erin Cormore was seen outside the Copper Lane Bakery at 6:15 pm on Tuesday, and that Hedda Calfield is being framed. \\
\bottomrule
\end{tabular}
\end{adjustbox}}
\par\smallskip\noindent The culprit is Erin Cormore. Two sets of three reliable documents each settle the case: documents 1, 2 and 3 (the item at the scene, its two owners and the alibi of one of them), or documents 3, 4 and 5 (the alibis of the three other suspects). Documents 2 and 5 start three steps from the case's agent, beyond the two rounds of neighbour exchange; with the documents in reach, two suspects remained possible (Erin Cormore and Kamila Wexfield). A coordinator reads all six documents of every case in one prompt.

\section*{Supplementary Notes}\phantomsection\addcontentsline{toc}{section}{Supplementary Notes}
Figure and table numbers refer to the main paper unless marked Supplementary, and Methods are those of the main paper. Intervals in brackets are 95\% cluster-bootstrap intervals. The sheets of Supplementary Data~1 and~2 keep the names under which the studies were registered: neighbour-only \naturesw{} is \naturesw{} in its default setting; hand-made, whole-network or team-wide \naturesw{} is \naturesw{} with network-wide sharing; and the shared board is the message board.

\subsection*{Supplementary Note 1: Registered studies, departures and unreadable order lines}\label{sec:sn-1}
Supplementary Data~1 (sheet prereg-files) lists the 83 registration, amendment and protocol files and dates each by its first commit. Of the first 51, 44 were committed before the work they govern; seven were written before their runs but committed after the runs began.

\textbf{Departures.} In the planner-tool study, a harness error showed us most 128-drone cells before we froze the analysis, though after its tests were written. Argon's own \naturesw{} ran 17 of 18 episodes: after the provider stalled, we reran its complex-world 128-drone cell with a second provider and dropped the simple-world one to stay within the study's cap. Spending limits stopped the concurrency study after three of four seeds and the search study after five of six line pairs per condition. The levels-of-selection studies used their registered fallback setting, because no candidate passed the premise check. Projected cost ruled out the slow-inference condition of the realistic-constraint study.

\textbf{Unreadable order lines.} Unusable orders that grew with the team could explain part of the coordinator's decline. The three smaller models' coordinators in the growing-team study wrote 35,574 order lines, of which 137 (0.39\%) could not be used. Kept to the episodes with the fewest unusable orders in each condition (81 of 90), the loss per doubling was 10.7 points, against 10.0 (CI 8.3 to 11.6) over all episodes, so these orders did not cause the decline.

\subsection*{Supplementary Note 2: Small teams and NatureEnv}\label{sec:sn-2}
Small teams with reliable links are where a coordinator should do best, and in NatureEnv it did. Pooled over the eight models of the main grid, colonies with a coordinator scored 74.9 of 100, bee colonies 65.1, solitary colonies 61.4 and flocks 57.5. A larger reasoning model ranked the designs almost the same way (Supplementary Section~\ref{sec:supp-strong-model}). In RescueEnv with eight drones, the coordinator had the highest mean of the 11 original designs (Supplementary Table~\ref{tab:when}).

\textbf{A message board and \naturesw{}.} A board separates reading every report from deciding for everyone. In the first grid with the two Gemini models, the board trailed the coordinator by 6.2 points\ci{3.5, 9.3}, mostly in migration, a difference that the registered sign test did not support (Supplementary Data~1, sheet prereg-stats). On the held-out cells of Fig.~3b, the board scored 80.4 and the coordinator 79.5, and \naturesw{} with network-wide sharing led the coordinator by 4.0 points (CI $-$0.5 to 10.7; Supplementary Table~\ref{tab:supp-principal}).

\textbf{Harder missions.} We later added eight harder missions, two per mission family. The coordinator scored 73.4, \naturesw{} with network-wide sharing 70.0 ($-$3.4 points\ci{$-$15.7, +7.1}) and the other five designs 55.2 to 64.2. No design scored above the coordinator with an interval that excluded zero, the outcome the protocol had named as support for its lead on harder tasks.

\subsection*{Supplementary Note 3: The coordinator's decline in growing teams and its sources}\label{sec:sn-3}
A growing team makes its coordinator read more reports and assign, in one reply, every idle drone among all districts' options. We asked which demand drove its decline against response-threshold drones: the wide choice mattered most, and a slow pace, prompt length and the number of calls or tokens mattered less. Unless noted, runs used the three smaller models in the district worlds with 8 to 128 drones (Supplementary Table~\ref{tab:supp-fixed-comp}).

\textbf{Options and pace.} The coordinator also decides only every second time step, which might cost as much as a wide choice. A registered control on new seeds changed its options, its pace or both (Fig.~4a; first table, a). Own-district options removed 47\%\ci{22, 62} of the decline and the faster pace 9\%\ci{$-$7, 24}. Together they removed 56\% and left 44\%\ci{29, 72}; on the stored seeds they removed 63\% (Fig.~3f, dashed lines).

\textbf{Prompt length.} We padded eight-drone prompts to the lengths of larger teams (Fig.~4b). Padding with other districts' reports or unrelated text reproduced 18.8\% and 16.6\% of the real coordinators' decline against the best decentralized design (upper bounds 31.1\% and 32.8\%), and Argon showed no clear loss.

\textbf{Tokens and calls.} Response-threshold drones together read more tokens and make more calls than one coordinator. Two registered studies brought the coordinator's prompt tokens or calls to the drones' budget, each call still reading the full prompt and the orders already given, and neither stopped the decline (Fig.~4d; first table, b). Supplementary Note~1 counts the unreadable order lines.

\textbf{Programs on the same options.} A design's lead might come from its options alone. A registered study replaced the model with a short program choosing among the same options (first table, c). Response-threshold drones run by a program still rescued more than the model's coordinator, whereas \naturesw{}, whose drones decide from partial, ageing records, gained from the model.

\par\noindent\begin{minipage}{\linewidth}
\begin{center}\footnotesize\setlength{\tabcolsep}{3.5pt}
\begin{tabular*}{0.9\linewidth}{@{\extracolsep{\fill}}lrr@{}}
\toprule
\textbf{a}\quad The coordinator chooses among & deciding every second time step & deciding every time step \\
\midrule
all districts' options & 9.8\ci{5.3, 14.8} & 8.9 \\
each drone's own district options & 5.3 & 4.3\ci{3.0, 5.8} \\
\bottomrule
\end{tabular*}

\smallskip
\begin{tabular*}{0.9\linewidth}{@{\extracolsep{\fill}}lrrr@{}}
\toprule
 & \multicolumn{2}{c}{Batch study, seeds 0 to 2} & Budget study, new seeds \\
\cmidrule(lr){2-3}\cmidrule(l){4-4}
\textbf{b}\quad Coordinator with 128 drones & Rescued (\%) & Fall in advantage & Behind response-threshold drones \\
\midrule
One call for all idle drones & 41.3 & 19.5 & 36.8 \\
One call per batch of at most eight idle drones & 41.8 & 19.3 & 36.6 \\
One call per idle drone & -- & -- & 41.8 \\
\bottomrule
\end{tabular*}

\smallskip
\begin{tabular*}{0.9\linewidth}{@{\extracolsep{\fill}}llr@{}}
\toprule
\textbf{c}\quad Difference in victims rescued & Drones & Points (95\% CI) \\
\midrule
Response-threshold drones, model minus program & 8 to 128 & $-$2.7 ($-$4.3 to $-$0.6) \\
\naturesw{} with neighbour sharing, model minus program & 16 to 128 & +13.4 (+11.2 to +15.9) \\
Response-threshold drones run by a program minus the model's coordinator & 64 and 128 & +25.7 (22.6 to 28.8) \\
\bottomrule
\end{tabular*}
\end{center}
\noindent\textit{Controls on the coordinator's decline. \textbf{a}, Loss per doubling against response-threshold drones, in points; top left, the original coordinator. \textbf{b}, Fall in advantage: points lost from 32 to 128 drones against the best decentralized design; last column, points. \textbf{c}, Gemini 2.5 Flash-Lite, growing-team worlds, test seeds.}
\end{minipage}\par\medskip

\textbf{Work that crosses districts.} Growth by districts, where an order into another district is wasted, might favour decentralized designs. In one shared area, with victims in proportion to the team, the coordinator's lead over \naturesw{} shrank by 3.9 points per doubling from 8 to 32 drones (CI 2.2 to 5.8), as predicted, and by 5.4 from 8 to 64 (CI 3.5 to 7.9), against 9.7 in the district worlds. The coordinators were 0.7 points from \naturesw{} with 32 drones and trailed it by 9.1 with 64 (second table). In coupled districts with 64 drones, where a share $c = 0.75$ of victims moved to hotspots, the better district-local design led the smaller models' coordinators by 19.1 points, against 32.4 without coupling, and a coordinator reading the planner's proposals led that design by 7.7 points\ci{4.0, 11.3} (Supplementary Fig.~\ref{fig:sf-coupled}a,b; Supplementary Note~10). Where a misplaced order cost less, coordinators lost ground more slowly.

\par\noindent\begin{minipage}{\linewidth}
\begin{center}\footnotesize\setlength{\tabcolsep}{3.5pt}
\begin{adjustbox}{max width=\linewidth}
\begin{tabular}{lrrrrrr}
\toprule
Drones & 8 & 16 & 32 & 64 & Law, 64 & Error \\
\midrule
Gemini 2.5 Flash-Lite & 87.7 & 92.0 & 87.8 & 70.2 & 89.2 & $-$19.0 \\
Gemini 3.1 Flash-Lite & 88.2 & 94.2 & 95.5 & 86.5 & 99.9 & $-$13.4 \\
\bottomrule
\end{tabular}
\end{adjustbox}
\end{center}
\noindent\textit{Coordinators in one shared area: victims rescued (\%). Law, 64: rescues predicted for 64 drones by the span-of-control law fitted on 8 to 32 drones (Supplementary Note~4); error, observed minus predicted, in points.}
\end{minipage}\par\medskip

\textbf{How soon victims were rescued.} In the first growing-team study, read post hoc, teams of 32 to 128 response-threshold or \naturesw{} drones rescued half of the victims in every episode, at median time steps 21.5 to 27; coordinators did so in 13, 9 and 7 of 18 episodes, at median time steps 35 to 36 (third table). \naturesw{} there shared between neighbours without fading, unlike in Fig.~3f. The lower rows give the real-time episodes of Fig.~6d (Supplementary Note~9).

\par\noindent\begin{minipage}{\linewidth}
\begin{center}\footnotesize\setlength{\tabcolsep}{3.5pt}
\begin{adjustbox}{max width=\linewidth}
\begin{tabular}{lrrrrrr}
\toprule
Turn-based & & 8 & 16 & 32 & 64 & 128 \\
\midrule
Coordinator & rescued by step 20 (\%) & 46.8 & 41.9 & 34.1 & 26.7 & 24.6 \\
 & reached half (of 18) & 18 & 16 & 13 & 9 & 7 \\
 & median step to half & 22.5 & 27.5 & 36 & 35 & 36 \\
Response-threshold drones & rescued by step 20 (\%) & 51.5 & 47.6 & 46.5 & 46.1 & 47 \\
 & reached half (of 18) & 18 & 18 & 18 & 18 & 18 \\
 & median step to half & 19 & 27.5 & 26.5 & 27 & 25.5 \\
\naturesw{}, no fading & rescued by step 20 (\%) & 47.1 & 46.9 & 47.3 & 46.8 & 46.6 \\
 & reached half (of 18) & 16 & 18 & 18 & 18 & 18 \\
 & median step to half & 22 & 21 & 21.5 & 26.5 & 27 \\
\midrule
Real time & & 16 & 32 & 64 & 128 & 256 \\
\midrule
Argon's coordinator & rescued all (of 8) & 0 & 1 & 0 & 0 & 0 \\
 & median step to all & -- & 46 & -- & -- & -- \\
Argon's two-level coordinator & rescued all (of 8) & 0 & 0 & 0 & 0 & 0 \\
 & median step to all & -- & -- & -- & -- & -- \\
Response-threshold drones (2.5 Flash-Lite) & rescued all (of 8) & 5 & 8 & 8 & 8 & 8 \\
 & median step to all & 43 & 29 & 20.5 & 17.5 & 15 \\
\naturesw{} (2.5 Flash-Lite) & rescued all (of 8) & 6 & 7 & 8 & 8 & 8 \\
 & median step to all & 37 & 21 & 22 & 15 & 14.5 \\
\bottomrule
\end{tabular}
\end{adjustbox}
\end{center}
\noindent\textit{How soon victims were rescued, by number of drones. Turn-based: three smaller models, simple and complex worlds, 18 episodes per design and size. Real time: clustered and wildfire worlds, 8 episodes per design and size. Medians are over the episodes that got there within 60 time steps.}
\end{minipage}\par\medskip

\subsection*{Supplementary Note 4: The span-of-control law}\label{sec:sn-4}
The law of equation~(1) of the main text says that a coordinator's rescues fall by a fixed amount with each doubling of its team. Fitted on 8 to 32 drones, it predicted six of seven models with 64 and 128 drones within 3.2 points on average (first table). We wrote the law after most runs, so its fits are exploratory; its five registered tests had a mixed record.

\textbf{Form.} We first wrote the law on $D(N)$, the coordinator's fraction rescued minus that of the best of three decentralized designs:
\begin{equation}
D(N) = D_8 - \beta \log_2 (N/8), \qquad \beta = \kappa\varepsilon - \gamma, \qquad N^{*} = 8 \cdot 2^{D_8/\beta},\label{eq:supp-span}
\end{equation}
where $\varepsilon$ is the rise per doubling in the probability of a wasted order, $\kappa$ the cost of each such order and $\gamma$ the loss per doubling of the decentralized design ($|\gamma| \le 0.03$); $D$ reaches zero at the span of control, $N^{*}$. The main text writes the law on the coordinator's own rescues, $S$, so only the span depends on the comparator: response-threshold drones run by the same model, whose mean score $T$ changed little with team size (75.9\% to 87.5\% for the three smaller models).

\par\noindent\begin{minipage}{\linewidth}
\begin{center}\footnotesize\setlength{\tabcolsep}{2.6pt}
\begin{adjustbox}{max width=\linewidth}
\begin{tabular}{lcccccc>{\raggedright}p{2.9cm}>{\raggedright\arraybackslash}p{2.9cm}}
\toprule
Model & $S_8$ & $\beta$ (95\% CI) & $g$ & $\kappa g$ & $\beta$, 8 to 128 & $N^{*}$ & errors, fitted $\beta$ & errors, $\beta = \kappa g$ \\
\midrule
Gemini 2.5 Flash-Lite & 85.1 & 10.0 (3.0 to 17.0) & 10.8 & 7.3 & 8.5 & 9.4 & 64: +3.1; 128: +5.7 & 64: $-$2.2; 128: $-$2.3 \\
Gemini 3.1 Flash-Lite & 90.0 & 8.4 (5.1 to 11.7) & 13.1 & 8.9 & 8.3 & 19.9 & 64: $-$1.8; 128: +1.7 & 64: $-$0.9; 128: +3.0 \\
gpt-oss 20B & 74.6 & 11.2 (5.9 to 20.1) & 28.1 & 18.4 & 15.5 & below 8 & 64: $-$13.3; 128: $-$14.6 & 64: +1.1; 128: +7.0 \\
Gemini 4 Argon & 93.1 & 3.3 ($-$1.3 to 7.4) & 6.0 & 4.2 & 1.8 & --$^a$ & 64: +3.3; 128: +6.0; 256: +8.6; 512: +10.1; 1,024: +13.9 & 64: +5.3; 128: +8.9; 256: +12.4; 512: +15.0; 1,024: +19.7 \\
Gemini 3.6 Flash & 92.4 & 4.2 (0.6 to 6.8) & 5.4 & 3.7 & 2.5 & --$^a$ & 64: +5.4; 128: +5.7 & 64: +4.5; 128: +4.3 \\
Gemini 2.5 Flash & 90.2 & 5.9 ($-$0.1 to 13.7) & 8.8 & 6.0 & 5.9 & -- & 64: $-$1.3; 128: +0.5 & 64: $-$1.0; 128: +0.8 \\
Llama 4 Maverick & 87.0 & 8.0 (4.5 to 11.5) & 11.5 & 7.9 & 7.8 & -- & 64: +3.2; 128: $-$0.5 & 64: +3.0; 128: $-$0.7 \\
\bottomrule
\end{tabular}
\end{adjustbox}
\end{center}
\noindent\textit{Fits and errors by model. Fitted on 8 to 32 drones: $S_8$ (\%), $\beta$ (points per doubling) and $g$, the rise per doubling (points) in the share of site and search orders sent into another district. $\kappa g$ uses $\kappa$ estimated without the model; $\beta$, 8 to 128, the slope up to 128 drones; $N^{*}$, against the model's response-threshold drones (dashes, none run); errors, observed minus predicted (points). $^a$Response-threshold drones at two sizes only, too few for a span; the coordinator led at both.}
\end{minipage}\par\medskip

\textbf{The cost of a misplaced order.} In the growing-team worlds districts share no work, so an order into another district is wasted. Across the nine models run at several sizes, one slope with a separate level per model related the coordinator's score to its share of such orders: $\kappa$ = 0.69 (within-model $R^2$ = 0.75; 0.66 to 0.71 with any one model left out). The loss per doubling and $g$, the rise of that share per doubling, correlated at 0.83 across the seven models and at 0.55 with Mistral Medium 3.1 and gpt-oss 120B, run to 32 drones only. With $\beta = \kappa g$ the mean error was 3.2 points over all seven models, gpt-oss 20B included, although we found this relation after the runs it describes.

\textbf{Other forms.} The first form, on $D$, predicted about as well as the law (second table). We fitted fifteen other forms the same way and scored them on the 17 larger teams (Supplementary Table~\ref{tab:supp-laws-span}a). On $D$, none beat the first form by more than 0.1 points, and 15 of 17 held-out points lay inside its 95\% interval. On $S$, a mechanistic form built on orders into other districts erred least, but more than the law when each model was left out in turn.

\par\noindent\begin{minipage}{\linewidth}
\begin{center}\footnotesize\setlength{\tabcolsep}{4pt}
\begin{adjustbox}{max width=\linewidth}
\begin{tabular}{lcccc}
\toprule
 & \multicolumn{2}{c}{64 and 128 drones} & \multicolumn{2}{c}{17 larger teams} \\
\cmidrule(lr){2-3}\cmidrule(l){4-5}
Form & Six models & Seven models & Fitted on 8 to 32 & One model left out \\
\midrule
Law on $S$, fitted $\beta$ & 3.2 & 4.7 & 5.8 & 5.8 \\
Law on $S$, $\beta = \kappa g$ & 3.1 & 3.2 & 5.4 & -- \\
First form, on $D$ & 2.8 & 5.0 & 5.4 & -- \\
Mechanistic form on $S$ & -- & -- & 5.2 & 6.3 \\
Form that levels off, on $S$ & -- & -- & 5.6 & 5.8 \\
Straight line in team size, on $S$ & -- & -- & 49.6 & -- \\
\bottomrule
\end{tabular}
\end{adjustbox}
\end{center}
\noindent\textit{Mean absolute error of the law and of other forms, in points. Six models: without gpt-oss 20B. The 17 larger teams are the seven models with 64 and 128 drones and Argon with 256, 512 and 1,024. One model left out: each model's parameters fitted without its larger teams and the shared ones without the model. Dashes, not reported.}
\end{minipage}\par\medskip

\textbf{Registered tests.} Of the four tests of the first form (third table), two held, one missed its primary criterion, and Argon's coordinator, projected to fall behind, still led with 1,024 drones. The fifth set $\beta = \kappa g$ for four models never run as coordinators in RescueEnv from their runs with 8 to 32 drones, before their larger teams ran. The mean error, 5.01 points, missed the bar of 5 points by 0.01; two of the three further criteria held.

\par\noindent\begin{minipage}{\linewidth}
\begin{center}\footnotesize\setlength{\tabcolsep}{3pt}
\begin{adjustbox}{max width=\linewidth}
\begin{tabular}{>{\raggedright}p{3.3cm}>{\raggedright}p{6.0cm}>{\raggedright\arraybackslash}p{7.6cm}}
\toprule
Test & Registered prediction & Outcome \\
\midrule
1. Gemini 3.6 Flash & H1, H2 and the breakpoint category; $D(128)$ within [$-$0.254, +0.271] & Held; $D(128) = +0.022$ (sheet law-oos1) \\
\addlinespace
2. Gemini 2.5 Flash and Llama 4 Maverick, chosen from calibration data & Primary: a smaller error than carrying $D(32)$ forward and than a slope shared by the models. Also H2, H3 and an interval for Gemini 2.5 Flash's breakpoint & Primary failed: error 0.033, against 0.084 for carrying $D(32)$ forward and 0.019 for the shared slope. H2 and H3 held, and Gemini 2.5 Flash's breakpoint, 24.9 drones [22.9, 36.7], lay inside its registered interval (sheet law-oos2) \\
\addlinespace
3. Argon beyond 128 drones & Fitted to 128 drones: a crossing, with $D(1{,}024) = -0.071$ [$-$0.186, +0.044] & Crossing failed: $D$ was +0.026, +0.016 and +0.030 with 256, 512 and 1,024 drones, the last inside the registered interval (Supplementary Table~\ref{tab:supp-frontier-tests}) \\
\addlinespace
4. Argon in real time & With the waiting term, the coordinator trails at every size from 16 to 256 drones (probability 0.990 of a crossing below 16 drones) & Held (Supplementary Table~\ref{tab:supp-realtime-tests}) \\
\addlinespace
5. Gemini 3.5 Flash-Lite, Gemini 3.8 Flash, Gemini 4 Carbon and Gemini 4 Hydrogen, 64 and 128 drones & H1: mean absolute error with $\beta = \kappa g$ at most 5 points and below that of carrying the 32-drone score forward. H2: the same with the fitted loss. H3: predicted loss per doubling within 3 points of the observed one. H4: whether the coordinator trails its own response-threshold drones with 128 drones & H1 not met, by 0.01 points: 5.01, against 8.95 for carrying forward$^a$. H2 not met: 6.30. H3 held, for 4 of 4 models. H4 held, for 3 of 4: Gemini 4 Hydrogen's coordinator, predicted to keep its lead, trailed by 6.2 points. Seven of the eight observed values lay inside the 95\% prediction intervals. Across the eleven models run with 128 drones, $g$ and the observed loss per doubling correlate at 0.66 \\
\bottomrule
\end{tabular}
\end{adjustbox}
\end{center}
\noindent\textit{Registered tests of the law. Tests 1 to 4 used the first form, with $D$ as a fraction of victims; test 5 the law on $S$, in points, with $\kappa$ fixed in advance. $^a$The one value outside its 95\% prediction interval, Gemini 3.5 Flash-Lite with 128 drones ($-$18.3 points), includes an episode whose coordinator sent drones to sites 14 times (287 and 341 in that world's other seeds); without it, in an unregistered check, the mean error is 3.62 points.}
\end{minipage}\par\medskip

\textbf{Scope.} The law, with a constant loss per doubling and no floor or ceiling, describes teams that grow by districts. Argon's errors grew beyond 128 drones, where its share of orders into other districts stopped rising. In the shared area, where no order crosses districts, the coordinators' rescues held to 32 drones and with 64 fell 19.0 and 13.4 points below the law (Supplementary Note~3), a late fall that a constant loss per doubling cannot follow. Supplementary Table~\ref{tab:supp-laws-span}b gives the fit of the waiting term for real time.

\subsection*{Supplementary Note 5: \naturesw{}: mechanisms and settings}\label{sec:sn-5}
In \naturesw{} no agent gives orders. Each drone's model picks the drone's next task from its own record, merged with those of drones in radio range. Every drone carries the record, so it survives a failed base or link. Each report says who saw what and when, which guards against reports that mislead (Supplementary Table~\ref{tab:supp-mosaic}).

\textbf{Mechanisms removed one at a time.} In a registered study we removed each mechanism in turn, with Gemini 2.5 Flash-Lite and gpt-oss 20B. A map of searched areas sends drones where none has been; removing it cost 6.5 points\ci{4.0, 9.1} with 128 drones. Sharing only with neighbours keeps prompts short: network-wide sharing instead multiplied prompt tokens by 2.8 and cost 5.2 points\ci{2.4, 7.6} with 128 drones, a cost that fell on Gemini 2.5 Flash-Lite. Removing any of the following changed rescues by about 2 points or less: reports of empty sites, which stop drones being sent there; reports of each drone's task; calls for a second drone at a trapped victim, which needs two; and fading, which stops a stale site from being offered.

\textbf{A language model or a program.} Response-threshold drones run as a short program scored 2.7 points\ci{0.6, 4.3} above those run by Gemini 2.5 Flash-Lite, whereas \naturesw{} with 16 to 128 drones rescued 13.4 points\ci{11.2, 15.9} fewer as a program (Methods M3; Supplementary Note~3). A drone's own record is partial and ageing, and there the model's judgement paid off.

\textbf{Settings by study.} The main figures use the default setting, sharing with neighbours and fading, which evolution selected for large teams (Methods M4). The replayed episode of Fig.~5b ran without fading, and the five disrupted missions of Fig.~6a--c,e with network-wide sharing and no fading; Supplementary Note~7 reruns those missions in the default setting.

\par\noindent\begin{minipage}{\linewidth}
\begin{center}\footnotesize\setlength{\tabcolsep}{4pt}
\begin{adjustbox}{max width=\linewidth}
\begin{tabular}{>{\raggedright}p{0.30\linewidth}>{\raggedright}p{0.36\linewidth}>{\raggedright\arraybackslash}p{0.27\linewidth}}
\toprule
Study & Setting of \naturesw{} & Where its choices came from \\
\midrule
Growing teams, 8 to 128 drones, in Supplementary Figs~10 and 11, Supplementary Table~7 and the worked example of Supplementary Section~\ref{sec:supp-examples} & Network-wide sharing; reports do not fade. Supplementary Fig.~11 adds sharing between neighbours on the same worlds & Methods M2 \\
The first study of growing teams, on the same worlds and seeds (\naturesw{} with no fading in Supplementary Notes~3 and 11); the replayed episode of Fig.~5b & Sharing between neighbours; reports do not fade & Methods M2 \\
Growing teams as drawn in Fig.~3f, on the same worlds and seeds (Supplementary Notes~11 and 14); \naturesw{} with and without a coordinator on new seeds (Fig.~2d,e; Supplementary Note~11); 128 to 1,024 drones (Supplementary Note~8); Argon's teams in real time (Supplementary Note~9); the control that gave coordinators the drones' budget (Fig.~4d) & The default setting: sharing between neighbours; another drone's report fades after 10 time steps & Sharing between neighbours and fading were selected by evolution in teams of 64 drones before we adopted them (Methods M4; Supplementary Fig.~25e) \\
NatureEnv & Network-wide sharing; reports do not fade; scouts recheck a site before the quorum and migrating birds pool their headings & Methods M2 \\
The five disrupted missions (Fig.~6a--c,e); teams of eight under a coordinator in the first studies of the switch, whose larger teams switched to the default setting (Supplementary Note~6) & Network-wide sharing; reports do not fade. Under a coordinator: the switch at nine idle drones, half of a reply's orders unusable or six silent time steps & The three thresholds fixed before any test episode; nine taken from the span-of-control law (Methods M2) \\
Disruptions and slow links on new seeds, both settings (Supplementary Note~7) & The default setting, beside network-wide sharing & Registered before any episode \\
Coordinator leases (Supplementary Note~6) & Sharing between neighbours with fading; each district released from the coordinator and readmitted & Thresholds fixed on development seeds before the registered study \\
PandemicEnv (Supplementary Note~13) & Mechanisms chosen for the task: a county with a finding calls its two strongest commuting partners, pooled evidence raises the alert, counties without a finding raise general alerts by response thresholds paced by the shared budget, the county's model places its testing teams & Developed on counties of the Houston region and fixed before the confirmation studies in the Dallas region (Methods M1; Supplementary Note~13) \\
\bottomrule
\end{tabular}
\end{adjustbox}
\end{center}
\noindent\textit{The setting of \naturesw{} in each study, as Methods M1, M2 and M4 state them.}
\end{minipage}\par\medskip

\subsection*{Supplementary Note 6: \naturesw{} with a coordinator}\label{sec:sn-6}
In \naturesw{} with a coordinator, drones follow a central coordinator until simulator signals show it serves them badly, then decide for themselves (Methods M2; settings in Supplementary Note~5). We asked whether the switch holds with a second model and whether two finer switches gain over it. It held, and neither refinement gained over \naturesw{} without a coordinator (second table).

\textbf{A second model.} With Gemini 3.1 Flash-Lite and the thresholds unchanged, the switch rescued 11.6 points\ci{5.1, 19.4} more than the coordinator where the base fell silent or radios lost range. As teams grew, it stayed within the registered margin of 3 points of the better of the coordinator and \naturesw{}. In the eight-drone missions without a failure or with false reports, drones switched only on their own, after six silent time steps out of the base's radio range: nine idle drones cannot queue in a team of eight, and no reply had half its orders unusable. Fig.~2d,e show a later study (Supplementary Note~11).

\textbf{Coordinator leases.} Leases apply the switch district by district, and a released district can be readmitted (first table). With Gemini 4 Argon at the base and Gemini 2.5 Flash-Lite drones in teams of 32, leases rescued 1.0 points more than Argon's coordinator and 2.8 more than \naturesw{} without a coordinator. Neither difference held under both tests.

\textbf{A reversible switch.} Drones that switch never return to the coordinator, even when it could serve them again. In the reversible switch, a district leaves when too few of its recent orders are usable and returns when nine in ten are (first table). With the two Gemini Flash-Lite models on new seeds, it rescued 14.7 points\ci{12.5, 16.8} more than the coordinator in episodes with events, and its leads over \naturesw{} without a coordinator and over the one-way switch did not hold. Returning gained nothing, because with these two models \naturesw{} had a higher mean than the coordinator in 26 of 28 development conditions.

\par\noindent\begin{minipage}{\linewidth}
\begin{center}\footnotesize\setlength{\tabcolsep}{4pt}
\begin{adjustbox}{max width=\linewidth}
\begin{tabular}{>{\raggedright}p{0.17\linewidth}>{\raggedright\arraybackslash}p{0.77\linewidth}}
\toprule
Part & Setting \\
\midrule
\multicolumn{2}{l}{\textit{Coordinator leases}} \\
Lease & Each district of eight drones holds a lease that is central (its drones follow the coordinator's orders) or local (they decide as in \naturesw{}) \\
Release & When the district's idle drones wait 4 time steps on average for a usable order or fewer than half of its orders were usable; a drone that hears nothing from its base for six time steps decides for itself \\
Readmission & Every fourth time step the base may readmit one released district if it hears from at least half of its drones and serves the central districts promptly (mean wait at most 1 time step, at least 80\% of orders usable); a district released again soon after readmission waits twice as long before the next \\
Late orders & An order that arrives more than 4 time steps late is not carried out \\
Districts kept & At most as many as the span-of-control law allows (Methods M5): one under the smaller models and every district under Argon \\
Variant & The coordinator's model grants and releases the leases \\
Events & The base network silent; radio range cut to 3 cells; coordinator replies 4 time steps late; an outage or slow replies in half of the districts; each for 15 or 20 time steps, early or late in the mission \\
\midrule
\multicolumn{2}{l}{\textit{Reversible switch}} \\
Usable order & Arrives within one decision cycle of the coordinator, names an option on the drone's list, keeps the drone in its district and does not send more drones to a site than the site needs; a drone carries out a usable order and otherwise decides for itself as in \naturesw{} \\
Leaving and returning & A district stops following the coordinator when fewer than three quarters of the orders of its last three cycles were usable, and returns when nine in ten are \\
Conditions & No event with 8 and with 64 drones; 8 drones reinforced to 64 at time step 15; the base silent twice; replies four time steps late in half of the districts \\
\bottomrule
\end{tabular}
\end{adjustbox}
\end{center}
\noindent\textit{Settings of the two refinements and the conditions of their studies.}
\end{minipage}\par\medskip

\par\noindent\begin{minipage}{\linewidth}
\begin{center}\footnotesize\setlength{\tabcolsep}{4pt}
\begin{adjustbox}{max width=\linewidth}
\begin{tabular}{>{\raggedright}p{0.50\linewidth}p{0.21\linewidth}>{\raggedright\arraybackslash}p{0.21\linewidth}}
\toprule
Comparison & Difference, points [95\% CI] & Registered test \\
\midrule
\multicolumn{3}{l}{\textit{The switch with Gemini 3.1 Flash-Lite}} \\
Switch minus coordinator, base silent or radio loss (12 mission-seed cells) & 11.6 [5.1, 19.4] & held under both tests after Holm correction \\
Switch minus the better of the coordinator and \naturesw{}, growing teams (within 3 points; 30 cells) & $-$0.2 [$-$0.8, +0.3] & held under both tests \\
\midrule
\multicolumn{3}{l}{\textit{Coordinator leases}} \\
Leases minus Argon's coordinator, across the events & +1.0 [+0.1, +2.0] & did not hold under both tests \\
Leases minus \naturesw{} without a coordinator, across the events & +2.8 [+0.3, +5.3] & did not hold under both tests \\
Leases minus Argon's coordinator, no event (non-inferiority margin of 3 points) & +1.6 [+0.0, +3.6] & held under both tests \\
Leases granted by Argon itself minus Argon's coordinator, across the events & +1.1 [+0.4, +2.1] & \\
One lease for the whole team, difference from district leases when half of the districts were disrupted & +0.1 [$-$0.3, +0.5] & \\
Leases set from the event schedule, a reference that reads what no design may, difference from district leases across the events & +0.0 [$-$0.6, +0.4] & \\
\naturesw{} without a coordinator (Gemini 2.5 Flash-Lite), difference from Argon's coordinator across the events & $-$1.9 [$-$3.9, +0.4] & \\
\midrule
\multicolumn{3}{l}{\textit{Reversible switch}} \\
Reversible switch minus coordinator, episodes with events & 14.7 [12.5, 16.8] & supported \\
Reversible switch minus \naturesw{} without a coordinator, episodes with events & 1.0 [$-$0.8, 2.5] & not supported \\
Reversible switch minus one-way switch, episodes with events & 0.4 [$-$1.1, 1.8] & not supported \\
Reversible switch minus better fixed design, no event, 64 drones (within 3 points) & $-$0.8 [$-$1.7, 0.3] & supported \\
Reversible switch minus better fixed design, no event, 8 drones (within 3 points) & $-$6.7 [$-$10.9, $-$1.9] & not supported \\
\bottomrule
\end{tabular}
\end{adjustbox}
\end{center}
\noindent\textit{The switch and its refinements, in points of victims rescued; ``both tests'' as in the Supplementary Methods. Leases: simple and complex worlds, 32 drones; units are world instances, with 95\% bootstrap intervals. Reversible switch: 20 world instances; with eight drones and no event the difference was $-$13.3 points with Gemini 2.5 Flash-Lite and $-$0.1 with Gemini 3.1 Flash-Lite.}
\end{minipage}\par\medskip

\subsection*{Supplementary Note 7: Disruptions and slow links}\label{sec:sn-7}
The disrupted missions of Fig.~6a--c,e ran \naturesw{} with network-wide sharing, whereas most main figures use its default setting, sharing between neighbours with fading (Supplementary Note~5). We asked whether the default setting holds up as well. On new seeds it came within one point of network-wide sharing.

\textbf{The default setting on new seeds.} In a registered study we ran both settings and the coordinator in the four 8-drone missions and with slow, lossy links in simulated real time (first table). Across the three disruptions the default setting rescued 10.1 points\ci{6.2, 14.7} more than the coordinator, and with slow, lossy links 13.0 points\ci{6.9, 19.1} more; both registered tests held. It differed from network-wide sharing by +0.6 points\ci{$-$1.0, +2.4} under the disruptions and by $-$0.5 points\ci{$-$2.3, +1.7} with slow links, inside the registered equivalence band of $\pm$5 points. With slow links the coordinator's drones spent 49\% of their time waiting for orders, and those of \naturesw{} 2\%.

\par\noindent\begin{minipage}{\linewidth}
\begin{center}\footnotesize
\begin{adjustbox}{max width=\linewidth}
\begin{tabular}{lcc}
\toprule
Condition & Default setting minus coordinator & Network-wide sharing minus coordinator\\
\midrule
No failure (8 drones) & $-$0.3 [$-$6.9, +5.6] & +0.0 [$-$6.6, +5.6]\\
Base silent (8 drones) & +16.7 [+11.1, +22.6] & +15.3 [+9.0, +22.2]\\
Radio loss (8 drones) & +12.2 [+6.6, +18.1] & +11.8 [+6.6, +18.1]\\
False reports (8 drones) & +1.4 [$-$6.2, +8.3] & +1.4 [$-$5.6, +10.1]\\
Slow, lossy links (32 drones) & +14.9 [+7.6, +21.2] & +14.2 [+8.0, +20.1]\\
Slow, lossy links (64 drones) & +11.1 [+2.8, +17.4] & +12.8 [+7.6, +17.0]\\
\bottomrule
\end{tabular}
\end{adjustbox}\end{center}
\noindent\textit{\naturesw{} minus the coordinator, in points of victims rescued; Gemini 2.5 Flash-Lite and Gemini 3.1 Flash-Lite, eight seeds in the missions and four in the clustered and wildfire worlds; 95\% cluster-bootstrap intervals over seeds. Fig.~6a draws the default setting as open diamonds, and Supplementary Fig.~28 draws these cells.}
\end{minipage}\par\medskip

\textbf{Other designs under the disruptions.} Every report and order of a central design passes through its base, whatever model runs it. Argon's coordinator was affected too: with eight drones it lost 13.3 points\ci{4.4, 23.3} when the base fell silent, a loss supported by the bootstrap test alone (second table). The greedy planner, which uses no language model, lost 14.4 points\ci{11.1, 19.4} over slow, lossy links. Each of its losses exceeded those of \naturesw{} with network-wide sharing, which lost at most 1.4 points, and 2.5 over slow, lossy links (Fig.~6b). The table also gives the corrected response-threshold drones of Fig.~6b (Methods M2).

\par\noindent\begin{minipage}{\linewidth}
\begin{center}\footnotesize\setlength{\tabcolsep}{4pt}
\begin{adjustbox}{max width=\linewidth}
\begin{tabular}{llrrr}
\toprule
Model & Design & Base silent & Radio loss & False reports \\
\midrule
\multicolumn{5}{l}{\textit{Score change, points}} \\
Gemini 2.5 Flash-Lite & Response-threshold drones (corrected) & +1.9 & $-$1.9 & $-$3.7 \\
 & Coordinator & $-$16.7 & $-$11.1 & $-$6.5 \\
 & \naturesw{}, default setting & $-$0.9 & $-$5.6 & $-$3.7 \\
Gemini 3.1 Flash-Lite & Coordinator & $-$7.4 & $-$13.9 & $-$2.8 \\
 & \naturesw{}, default setting & +3.7 & $-$0.9 & +3.7 \\
\midrule
\multicolumn{5}{l}{\textit{Points lost [95\% CI]}} \\
Gemini 4 Argon & Coordinator & 13.3 [4.4, 23.3] & 14.4 [11.1, 18.9] & 3.3 [1.1, 5.6] \\
No model & Greedy planner & 14.4 [8.9, 22.2] & 32.2 [28.9, 35.6] & 2.2 [0.0, 4.4] \\
\bottomrule
\end{tabular}
\end{adjustbox}\end{center}
\noindent\textit{Designs in the three RescueEnv disruption missions, against the same mission without the disruption. Upper rows: score change on the same seed, six seeds. Argon's coordinator: eight drones, five seeds. The two-level coordinator is not shown, because in eight-drone missions the team forms a single group.}
\end{minipage}\par\medskip

\textbf{Programs.} Run as a program across the three RescueEnv disruptions, \naturesw{} still rescued 8.3 points\ci{2.2, 14.5} more than Gemini 2.5 Flash-Lite's coordinator, a lead that held under both registered tests. A central coordinator written as a program, distinct from the greedy planner, rescued 15.1 points\ci{9.3, 21.9} more than that model's coordinator (descriptive).

\subsection*{Supplementary Note 8: Price of an episode with 128 to 1,024 drones}\label{sec:sn-8}
In \naturesw{} every drone calls its own model, so a team might cost more than a central coordinator (table). Run by Gemini 2.5 Flash-Lite, \naturesw{} read 4.5 to 6.3 times as many prompt tokens as Gemini 4 Argon's coordinator, with a model priced at about a twentieth. An episode therefore cost a fifth to a third as much (Fig.~2f), and with 1,024 drones US\$1.94 against US\$7.04 (mean of both worlds). List prices at the time, per million prompt and output tokens, were US\$2 and US\$10 for Argon and US\$0.10 and US\$0.40 for Gemini 2.5 Flash-Lite. Supplementary Fig.~\ref{fig:supp-frontier-span} shows the victims rescued, and Supplementary Note~14 the message board's price.

\par\noindent\begin{minipage}{\linewidth}
\begin{center}\footnotesize\setlength{\tabcolsep}{4pt}
\begin{adjustbox}{max width=\linewidth}
\begin{tabular}{llrrrrrrrr}
\toprule
 & & \multicolumn{3}{c}{Argon's coordinator} & \multicolumn{3}{c}{\naturesw{}} & Response-threshold & \\
World & Drones & calls & tokens & US\$ & calls & tokens & US\$ & drones, US\$ & \naturesw{} / coordinator\\
\midrule
simple & 128 & 29 & 0.35 & 0.889 & 1,348 & 2.16 & 0.262 & -- & 29\%\\
simple & 256 & 30 & 0.72 & 1.728 & 2,712 & 4.38 & 0.527 & 0.356 & 30\%\\
simple & 512 & 30 & 1.44 & 3.407 & 5,549 & 9.00 & 1.079 & 0.744 & 32\%\\
simple & 1,024 & 30 & 2.90 & 6.800 & 10,986 & 18.02 & 2.161 & 1.455 & 32\%\\
complex & 128 & 29 & 0.38 & 0.971 & 1,151 & 1.79 & 0.217 & -- & 22\%\\
complex & 256 & 30 & 0.78 & 1.850 & 2,256 & 3.52 & 0.426 & 0.334 & 23\%\\
complex & 512 & 30 & 1.57 & 3.638 & 4,469 & 7.11 & 0.854 & 0.668 & 23\%\\
complex & 1,024 & 30 & 3.15 & 7.277 & 8,884 & 14.26 & 1.718 & 1.302 & 24\%\\
\bottomrule
\end{tabular}
\end{adjustbox}\end{center}
\noindent\textit{Calls, prompt tokens (millions) and list price of one episode. The last column is the price of \naturesw{} as a share of the coordinator's; the response-threshold drones' 128-drone cells are not listed.}
\end{minipage}\par\medskip

\subsection*{Supplementary Note 9: Real time}\label{sec:sn-9}
In real time the simulation keeps running while a model writes its reply, and decentralized teams led the central coordinator there (Fig.~6d; Supplementary Note~11). We asked whether that lead came from our choices of calls, timing and worlds. It survived each of them.

\textbf{Calls and timing.} Our coordinator waits for each reply before it sends the next orders. We therefore added a pipelined coordinator, which keeps up to four calls in flight. With Argon and 32 drones \naturesw{} led both coordinators, and both leads held (first table). With Gemini 2.5 Flash-Lite, no time step or model latency in the range tested reversed the lead. Decentralized teams gain because all their drones can call the model at once, so we also allowed each of Argon's teams at most four calls in flight, and \naturesw{} still led (Fig.~6d, open markers).

\par\noindent\begin{minipage}{\linewidth}
\begin{center}\footnotesize\setlength{\tabcolsep}{4pt}
\begin{adjustbox}{max width=\linewidth}
\begin{tabular}{llr}
\toprule
Model, drones & \naturesw{} compared with & Lead, points [95\% CI] \\
\midrule
Argon, 32 & Coordinator & 10.4 [3.5, 18.1] \\
Argon, 32 & Pipelined coordinator & 9.7 [5.6, 14.6] \\
Argon, 64 & Coordinator & 22.9 [11.8, 36.1] \\
Argon, 64 & Pipelined coordinator & 9.0 [4.2, 15.3] \\
Argon, 32 and 64 & Coordinator, at most four calls in flight per team & 11.8 [5.9, 18.7] \\
Gemini 2.5 Flash-Lite, 32 & Coordinator, 10 s per time step (the main text's setting) & 7.6 \\
 & Coordinator, 2 s per time step & 11.8 \\
 & Coordinator, 30 s per time step & 11.8 \\
 & Coordinator, model latency halved & 11.1 \\
 & Coordinator, model latency doubled & 11.8 \\
\bottomrule
\end{tabular}
\end{adjustbox}\end{center}
\noindent\textit{Lead of \naturesw{} in real time, in points of victims rescued; the intervals of the first four rows are bootstrap intervals, that of the fifth as in Supplementary Table~\ref{tab:supp-principal}. The pipelined coordinator rescued 13.9 points more than the serial one with 64 drones and about the same with 32.}
\end{minipage}\par\medskip

\textbf{The real-time worlds.} These worlds keep one area of 35 by 35 cells with one base and a fixed number of victims. Solitary drones, which share nothing and never wait, rescued 92.6\% to 100.0\% of the victims (second table), so these worlds measure the cost of waiting for a coordinator.

\par\noindent\begin{minipage}{\linewidth}
\begin{center}\footnotesize\setlength{\tabcolsep}{4pt}
\begin{adjustbox}{max width=\linewidth}
\begin{tabular}{lrrrr}
\toprule
 & \multicolumn{2}{c}{Clustered world} & \multicolumn{2}{c}{Wildfire world} \\
Design & 32 drones & 64 drones & 32 drones & 64 drones \\
\midrule
Solitary drones & 92.6 & 100.0 & 100.0 & 100.0 \\
Coordinator & 88.9 & 94.4 & 85.2 & 72.2 \\
\bottomrule
\end{tabular}
\end{adjustbox}\end{center}
\noindent\textit{Victims rescued (\%) with slow, lossy links and 18 victims at every team size; Gemini 2.5 Flash-Lite, three seeds.}
\end{minipage}\par\medskip

\textbf{Victims that grow with the team.} We multiplied the victims by $N/8$ in the clustered and wildfire worlds and changed nothing else (third table). Argon's \naturesw{} rescued 56.2 points\ci{+50.7, +61.9} more than Argon's coordinator with 32 and 64 drones, and response-threshold drones 46.3 points\ci{+37.0, +55.4} more over 16 to 64 drones, as predicted. We had expected solitary drones to rescue less than 90\% with 32 and 64 drones, and they rescued 90.0\%\ci{86.8, 92.9}, because within one area a larger team still reaches every victim. The leads therefore show the cost of waiting for orders, which grew with the team. They do not show that decentralized designs do well where the work outgrows the team; that needs a real-time test in worlds that also grow in area, by districts.

\par\noindent\begin{minipage}{\linewidth}
\begin{center}\footnotesize\setlength{\tabcolsep}{4pt}
\begin{adjustbox}{max width=\linewidth}
\begin{tabular}{lrrr}
\toprule
Design & 16 drones & 32 drones & 64 drones \\
\midrule
Argon's coordinator & 72.2 (53) & 48.3 (71) & 21.4 (86) \\
\naturesw{}, Argon & -- & 94.1 (12) & 88.0 (16) \\
Response-threshold drones, Gemini 2.5 Flash-Lite & 92.7 (1) & 94.4 (2) & 93.7 (2) \\
\naturesw{}, Gemini 2.5 Flash-Lite & 87.8 (2) & 91.8 (2) & 92.7 (2) \\
Solitary drones, Gemini 2.5 Flash-Lite & 84.0 (1) & 89.9 (2) & 90.1 (2) \\
\bottomrule
\end{tabular}
\end{adjustbox}\end{center}
\noindent\textit{Real time in one area whose victims grow with the team: victims rescued (\%), with the share of drone time spent waiting for orders (\%) in parentheses. Solitary drones share nothing. Sites lie at least 3 cells apart with 64 drones. Registered tests: bootstrap over cells, Holm over three.}
\end{minipage}\par\medskip

\subsection*{Supplementary Note 10: Stronger central designs and a classical auction}\label{sec:sn-10}
We asked whether stronger central designs, or a classical auction without a language model, would match \naturesw{} in its default setting. The central designs fell behind once the base fell silent or radio range was cut; the auction held up.

\textbf{Worlds where no district stands alone.} In the shared area and the coupled world, a coordinator that reads every report and uses a planner tool might do better than \naturesw{}. We had expected \naturesw{} to come within 3 points of it with reliable links, and it fell 3.8 points short in the shared area and 5.9 in the coupled world (first table): every report reaches the base, where a program assigns well from complete records. Under a silent base or radio loss, \naturesw{} beat each of the three engineered coordinators in both worlds, in all 12 tests. These failures stop orders from reaching the drones, and no central design falls back to local decisions.

\par\noindent\begin{minipage}{\linewidth}
\begin{center}\footnotesize\setlength{\tabcolsep}{4pt}
\begin{adjustbox}{max width=\linewidth}
\begin{tabular}{lcccccc}
\toprule
 & \multicolumn{3}{c}{Shared area} & \multicolumn{3}{c}{Coupled world} \\
Design & reliable & silent base & radio loss & reliable & silent base & radio loss \\
\midrule
\naturesw{} & 0.876 & 0.881 & 0.873 & 0.733 & 0.725 & 0.663 \\
Response-threshold drones & 0.772 & 0.830 & 0.845 & 0.636 & 0.653 & 0.608 \\
Coordinator with the planner tool & 0.915 & 0.782 & 0.703 & 0.791 & 0.565 & 0.552 \\
Two-level coordinator & 0.658 & 0.411 & 0.495 & 0.493 & 0.361 & 0.364 \\
Coordinator deciding for its own district at every time step & 0.880 & 0.619 & 0.647 & 0.540 & 0.364 & 0.420 \\
Coordinator (one reply for the team) & 0.819 & 0.539 & 0.600 & 0.610 & 0.409 & 0.443 \\
Greedy planner alone (no model) & 0.922 & 0.773 & 0.695 & 0.800 & 0.586 & 0.567 \\
\bottomrule
\end{tabular}
\end{adjustbox}

\smallskip
\begin{adjustbox}{max width=\linewidth}
\begin{tabular}{lcccc}
\toprule
 & \multicolumn{2}{c}{Shared area} & \multicolumn{2}{c}{Coupled world} \\
Difference & silent base & radio loss & silent base & radio loss \\
\midrule
\multicolumn{5}{l}{\naturesw{} minus} \\
Coordinator with the planner tool & 9.9 (6.6 to 13.4) & 16.9 (15.0 to 18.8) & 15.9 (13.5 to 18.4) & 11.1 (8.4 to 14.0) \\
Two-level coordinator & 46.9 (42.7 to 51.0) & 37.8 (35.1 to 40.9) & 36.3 (33.3 to 39.0) & 29.9 (28.3 to 31.6) \\
Coordinator deciding for its own district & 26.2 (21.5 to 30.9) & 22.5 (19.7 to 25.5) & 36.1 (32.4 to 39.5) & 24.3 (22.5 to 26.0) \\
\midrule
\multicolumn{5}{l}{With reliable links} \\
Coordinator with the planner tool minus \naturesw{} & \multicolumn{2}{c}{3.8 (2.6 to 5.2)} & \multicolumn{2}{c}{5.9 (3.9 to 7.7)} \\
\naturesw{} minus the coordinator (one reply for the team) & \multicolumn{2}{c}{5.7 (2.6 to 8.8)} & \multicolumn{2}{c}{12.3 (9.5 to 15.1)} \\
\bottomrule
\end{tabular}
\end{adjustbox}
\end{center}
\noindent\textit{Upper: fractions of victims rescued with 64 drones, means of 32 episodes (16 for the planner alone). Lower: differences in points (95\% CI). Gemini 2.5 Flash-Lite and Gemini 3.1 Flash-Lite. In the coupled world, three quarters of the victims of each district that is not a hotspot lie in its nearest hotspot. Silent base: 30 time steps; radio loss: range three cells.}
\end{minipage}\par\medskip

\textbf{Central designs that keep every span small.} Following the span-of-control law, we ran two such designs in the growing-team worlds (second table): coordinators for each district and a two-level coordinator, in which group coordinators report to a top coordinator. With 128 drones, in worlds that divide into districts known in advance, the district coordinators with the standard prompt matched response-threshold drones. We had expected them to lose less than 3 points per doubling. They lost 2.0, against 8.4 for the single coordinator, but the interval reached beyond 3 points. No district coordinator could send drones into another district, so in the coupled world with 64 drones they rescued 58.2\% of victims, against 74.0\% for \naturesw{} with neighbour sharing. The two-level coordinator rescued fewer victims than response-threshold drones with every model from 16 drones on (Fig.~3f).

\par\noindent\begin{minipage}{\linewidth}
\begin{center}\footnotesize\setlength{\tabcolsep}{4pt}
\begin{adjustbox}{max width=\linewidth}
\begin{tabular}{lrrrrr}
\toprule
Design & 8 & 16 & 32 & 64 & 128 \\
\midrule
\multicolumn{6}{l}{Gemini 2.5 Flash-Lite, Gemini 3.1 Flash-Lite and gpt-oss 20B} \\
Coordinator & 83.4 & 73.0 & 63.7 & 49.6 & 41.3 \\
State-table coordinator & 72.6 & 68.0 & 65.5 & 54.1 & 50.2 \\
Two-level coordinator & 68.5 & 68.0 & 59.4 & 59.9 & 59.4 \\
District coordinators, compact table & 68.5 & 70.9 & 67.2 & 66.5 & 65.5 \\
Response-threshold drones & 82.2 & 81.0 & 79.3 & 79.8 & 79.2 \\
Best decentralized design & 87.5 & 85.9 & 82.1 & 79.8 & 79.2 \\
\midrule
\multicolumn{6}{l}{Gemini 2.5 Flash-Lite and Gemini 3.1 Flash-Lite} \\
Coordinator & 88.0 & 77.5 & 69.6 & 60.6 & 54.5 \\
District coordinators, standard prompt & 88.0 & 85.5 & 81.8 & 80.0 & 80.5 \\
Response-threshold drones & 79.6 & 81.8 & 80.6 & 81.7 & 80.4 \\
\bottomrule
\end{tabular}
\end{adjustbox}

\smallskip
\begin{adjustbox}{max width=\linewidth}
\begin{tabular}{p{0.50\linewidth}p{0.19\linewidth}p{0.24\linewidth}}
\toprule
Registered test of the district coordinators & Points (95\% CI) & Outcome \\
\midrule
Compact table minus the best decentralized design of each condition, 128 drones & $-$13.7 ($-$15.4 to $-$12.1) & supported; lower in all 18 combinations of model, world and seed \\
Standard prompt minus response-threshold drones, 128 drones; non-inferiority at 5 points & +0.1 ($-$1.1 to +1.6) & supported \\
Standard prompt, change per doubling from 8 to 128 drones; a loss under 3 points & $-$2.0 ($-$3.2 to $-$0.6) & not supported: the interval reaches beyond 3 points \\
Standard prompt minus \naturesw{} with neighbour sharing, coupled world, 64 drones & $-$15.7 ($-$17.8 to $-$13.7) & supported \\
\bottomrule
\end{tabular}
\end{adjustbox}
\end{center}
\noindent\textit{Upper: victims rescued (\%) by team size, means of both world types and seeds. With the compact table each district coordinator also read a one-line summary of the other districts; the state-table coordinator is the single coordinator with that table. gpt-oss 20B could not be run with the standard prompt. Two-level coordinator, 128 drones: 50.3\%, 67.5\% and 60.4\% (models in the order above). Lower: the four registered tests.}
\end{minipage}\par\medskip

\textbf{A consensus-based auction.} For single tasks the consensus-based bundle algorithm\cite{choi2009cbba} converges to the sequential greedy auction, which our program runs within each group of drones connected by radio (Methods M2). The group pools the newest report of each site and its members' maps of searched cells, assigns its idle drones nearest pair of drone and site first, and sends the rest to the nearest area not fully searched that none of its drones searches. The auction rescued more victims than \naturesw{} in 10 of 19 conditions and fewer in one, and beat the coordinator by 14.8 to 42.9 points under every silent base and radio loss (third table). Decentralized allocation therefore held up under the failures that stalled central designs, whether a program or a language model chose. Where a task can be written as a cost for each drone and site, as RescueEnv's can, a classical auction is a strong reference.

\par\noindent\begin{minipage}{\linewidth}
\begin{center}\footnotesize\setlength{\tabcolsep}{3pt}\setlength{\supnumw}{6.6em}
\begin{adjustbox}{max width=\linewidth}
\begin{tabularx}{\linewidth}{@{}L*{2}{R}>{\raggedleft\arraybackslash}p{8.6em}*{2}{R}@{}}
\toprule
world & auction & \naturesw{} & auction minus \naturesw{} & coordinator & greedy planner \\
\midrule
8 drones, no failure & 97.7 & 93.3 & +4.4 [$-$1.2, +10.0] & 92.1 & -- \\
8 drones, silent base & 97.2 & 94.7 & +2.5 [$-$1.9, +6.0] & 77.3 & -- \\
8 drones, radio loss & 88.4 & 89.4 & $-$0.9 [$-$7.2, +4.9] & 73.6 & -- \\
8 drones, false reports & 84.3 & 85.2 & $-$0.9 [$-$12.0, +8.3] & 80.1 & -- \\
districts, 8 drones & 87.2 & 82.2 & +5.1 [+2.3, +8.1] & 81.9 & -- \\
districts, 32 drones & 85.2 & 82.7 & +2.6 [$-$0.6, +5.3] & 70.1 & -- \\
districts, 128 drones & 85.1 & 81.2 & +3.8 [+1.9, +5.7] & 51.0 & -- \\
shared area, simple, reliable & 98.7 & 96.6 & +2.1 [+1.3, +3.0] & 91.4 & 98.3 \\
shared area, simple, silent base & 98.8 & 96.2 & +2.6 [+1.4, +3.8] & 63.2 & 91.1 \\
shared area, simple, radio loss & 93.8 & 95.0 & $-$1.3 [$-$3.7, +0.5] & 64.4 & 77.3 \\
shared area, complex, reliable & 85.0 & 78.7 & +6.3 [$-$2.1, +13.9] & 72.5 & 86.2 \\
shared area, complex, silent base & 87.4 & 79.9 & +7.6 [+4.1, +11.7] & 44.6 & 63.5 \\
shared area, complex, radio loss & 74.1 & 79.6 & $-$5.5 [$-$8.3, $-$2.6] & 55.6 & 61.8 \\
coupled, simple, reliable & 95.1 & 86.6 & +8.5 [+5.6, +10.7] & 72.7 & 91.9 \\
coupled, simple, silent base & 91.0 & 85.9 & +5.1 [+1.2, +9.0] & 50.7 & 73.4 \\
coupled, simple, radio loss & 82.6 & 80.7 & +2.0 [$-$2.6, +7.0] & 53.2 & 65.9 \\
coupled, complex, reliable & 71.7 & 59.9 & +11.8 [+7.2, +16.0] & 49.2 & 68.1 \\
coupled, complex, silent base & 70.9 & 59.0 & +11.8 [+8.6, +14.7] & 31.1 & 43.9 \\
coupled, complex, radio loss & 59.8 & 51.9 & +7.9 [+2.4, +12.7] & 35.4 & 47.5 \\
\bottomrule
\end{tabularx}
\end{adjustbox}\end{center}
\noindent\textit{Victims rescued (\%) on the worlds and seeds of earlier studies: the 8-drone missions and district worlds of Supplementary Note~11 and the 64-drone worlds above. \naturesw{} and the coordinator are means of the two Gemini Flash-Lite models; differences in points with a bootstrap 95\% interval over seeds. With the base network reaching every drone the auction equals the greedy planner.}
\end{minipage}\par\medskip

\subsection*{Supplementary Note 11: One fixed \naturesw{} setting and main comparisons on new seeds}\label{sec:sn-11}
We asked whether the main results depend on \naturesw{}'s setting in each study, or on the seeds on which they were first measured. In its default setting (sharing between neighbours, reports fading after 10 time steps), \naturesw{} rescued within 1.4 points of the earlier settings (Supplementary Note~5), and on new seeds the six comparisons that carry main-text numbers all held.

\textbf{The fixed setting.} We ran the default setting unchanged in each comparison, on new seeds, and varied one parameter at a time. Against the coordinator it rescued 21.4 points more with 32 and 128 drones (95\% CI 19.9 to 23.0; Fig.~2d), a lead that grew from 12.6 points with 32 drones to 30.3 with 128. With eight drones the two were level (0.2 points, CI $-$4.2 to 4.3). With a silent base and under radio loss, \naturesw{} with a coordinator rescued 16.8 points more than the coordinator (CI 13.0 to 20.6; Fig.~2e). Equivalence within 3 points with the earlier settings was shown only with a coordinator (first table). Two of the changed parameters lowered rescues, and both make the switch wait longer.

\par\noindent\begin{minipage}{\linewidth}
\begin{center}\footnotesize\setlength{\tabcolsep}{4pt}
\begin{adjustbox}{max width=\linewidth}
\begin{tabular}{p{0.44\linewidth}p{0.26\linewidth}p{0.22\linewidth}}
\toprule
Comparison & Difference, points (95\% CI) & Equivalence within 3 points \\
\midrule
\multicolumn{3}{l}{The fixed setting against the earlier setting of each study} \\
With a coordinator & $-$0.5 ($-$2.1 to 1.1) & equivalent \\
District worlds & $+$1.4 ($-$0.7 to 3.8) & not shown \\
Disrupted missions & $+$0.2 ($-$2.2 to 2.5) & not shown \\
\midrule
\multicolumn{3}{l}{One parameter changed, difference from the default} \\
Reports fade after 5 time steps (default 10); 32 and 128 drones & 0.0 ($-$1.1 to 0.9) & equivalent \\
Reports fade after 20 time steps & 0.6 ($-$0.7 to 1.6) & equivalent \\
Reports do not fade & $-$0.8 ($-$2.5 to 0.8) & not shown \\
Switch after 3 silent time steps (default 6); teams of eight & 1.5 ($-$0.7 to 3.7) & not shown \\
Switch after 12 silent time steps & $-$3.4 ($-$5.1 to $-$1.9) & lower \\
Switch at 5 idle drones (default 9); teams of eight & 0.6 ($-$1.3 to 2.4) & not shown \\
Switch at 17 idle drones; 16 drones & $-$6.1 ($-$9.6 to $-$2.5) & lower \\
\bottomrule
\end{tabular}
\end{adjustbox}
\end{center}
\noindent\textit{Gemini 2.5 Flash-Lite and Gemini 3.1 Flash-Lite, 8 to 12 new seeds. Equivalence required both the bootstrap and the $t$ test; the intervals are unadjusted, so one inside $\pm$3 points can come with equivalence not shown. With 32 or more drones the idle and silence thresholds change nothing, because every drone is idle at the first time step.}
\end{minipage}\par\medskip

NatureEnv lacks the positions, search grid and common clock that the default setting needs, so there we ran \naturesw{} without its two additions for NatureEnv (Methods M2). It scored 1.2 score points lower over the 24 missions (CI $-$2.5 to 0.0), equivalent within 3 points; the loss came from one mission, migration without informed birds ($-$41.2 score points).

\textbf{The main comparisons on new seeds.} The six comparisons (second table) held on the new seeds and on all seeds together (one-sided $P$ at most 0.0012 by the $t$ and sign-flip tests). In real time the original estimate lies outside the new seeds' interval, so the main text gives the estimate over all seeds, 18.9 points; the original six instances had overstated it by 6.1 points. With eight drones the coordinator and response-threshold drones were level on the new seeds (+0.1 points, $-$7.6 to 7.9), where the original seeds had put the coordinator 8.3 points ahead.

\par\noindent\begin{minipage}{\linewidth}
\begin{center}\footnotesize\setlength{\tabcolsep}{3pt}
\begin{adjustbox}{max width=\linewidth}
\begin{tabularx}{\linewidth}{@{}Lccccccc@{}}
\toprule
 & & & \multicolumn{3}{c}{New seeds (14 instances)} & \multicolumn{2}{c}{All seeds} \\
\cmidrule(lr){4-6}\cmidrule(l){7-8}
 & Main & Original, & & & With & & \\
Comparison (points) & text & same models & Mean & 95\% CI & the sign & Mean & 95\% CI \\
\midrule
Loss per doubling, coordinator minus response-threshold drones & $-$10.0 & $-$8.6 & $-$6.8 & $-$9.0 to $-$4.6 & 14 of 14 & $-$7.3 & $-$9.1 to $-$5.6 \\
128 drones, coordinator minus response-threshold drones & $-$37.9 & $-$26.0 & $-$27.1 & $-$32.1 to $-$22.0 & 14 of 14 & $-$26.7 & $-$30.5 to $-$22.9 \\
128 drones, coordinator minus \naturesw{} without fading & -- & $-$26.2 & $-$27.7 & $-$32.6 to $-$22.8 & 14 of 14 & $-$27.2 & $-$31.0 to $-$23.5 \\
Eight drones, coordinator, silent minus working base & $-$17.8 & $-$15.6 & $-$14.9 & $-$22.1 to $-$7.7 & 12 of 14 & $-$15.1 & $-$20.2 to $-$9.9 \\
Eight drones, radio loss, \naturesw{} with network-wide sharing minus coordinator & +24.1 & +20.4 & +14.5 & +6.3 to +22.7 & 11 of 14 & +15.5 & +8.7 to +22.3 \\
Real time, Argon, \naturesw{} minus coordinator & +18.9 & +25.0 & +16.3 & +10.4 to +22.1 & 12 of 14 & +18.9 & +13.4 to +24.3 \\
\bottomrule
\end{tabularx}
\end{adjustbox}
\end{center}
\noindent\textit{Gemini 2.5 Flash-Lite and Gemini 3.1 Flash-Lite; Gemini 4 Argon in real time. The unit is a world instance, the mean over its models; intervals are 95\% $t$ intervals. Main-text numbers in rows 1, 2, 4 and 5 average over three or four models; beside them are the two Gemini Flash-Lite models' original estimates. Row 3: \naturesw{} with neighbour sharing and no fading.}
\end{minipage}\par\medskip

\textbf{The default setting in the main figures.} With 128 drones in Fig.~3f, on the worlds and seeds of the first study of growing teams, \naturesw{} rescued 82.5\% of victims with Gemini 2.5 Flash-Lite and 80.8\% with Gemini 3.1 Flash-Lite (gpt-oss 20B: Supplementary Note~14). The open diamonds of Fig.~6a show it under disruptions (Supplementary Note~7). On further seeds (third table) it held its rescues nearly steady as teams grew, while each model's coordinator declined.

\par\noindent\begin{minipage}{\linewidth}
\begin{center}\footnotesize\setlength{\tabcolsep}{4pt}
\begin{adjustbox}{max width=\linewidth}
\begin{tabular}{llrrrrr}
\toprule
Model & Design & 8 & 16 & 32 & 64 & 128 \\
\midrule
Gemini 2.5 Flash-Lite & \naturesw{} & 81.9 & 84.0 & 85.8 & 79.2 & 81.5 \\
 & Coordinator & 78.2 & 72.1 & 65.9 & 60.1 & 47.1 \\
 & Response-threshold drones & 74.1 & 76.0 & 76.0 & 78.0 & 78.7 \\
Gemini 3.1 Flash-Lite & \naturesw{} & 84.7 & 82.2 & 84.0 & 80.8 & 79.7 \\
 & Coordinator & 90.3 & 82.1 & 74.1 & 69.9 & 63.8 \\
gpt-oss 20B & \naturesw{} & 74.3 & 81.8 & 77.9 & 78.4 & 75.2 \\
 & Coordinator & 82.4 & 57.4 & 55.8 & 38.2 & 11.8 \\
 & Response-threshold drones & 65.0 & 81.4 & 79.9 & 80.2 & 77.9 \\
\bottomrule
\end{tabular}
\end{adjustbox}\end{center}
\noindent\textit{Seeds 600 to 602 in the growing-team worlds: victims rescued (\%) by team size, means of both world types. The episodes of the two Gemini models come from the registered studies of \naturesw{} with a coordinator (Supplementary Note~6), in which Gemini 3.1 Flash-Lite ran no response-threshold drones.}
\end{minipage}\par\medskip

\subsection*{Supplementary Note 12: Evolution, search methods and levels of selection}\label{sec:sn-12}
Coordinator genomes dwindled far more than drift alone would produce, and random search found designs about as good as evolution's. With every central design in the genome, winners again let drones decide for themselves. Neither individual nor group selection moved cooperation among drones far.

\textbf{Selection against drift.} The seven populations run by smaller models (Methods M4) ended with four coordinator genomes among their 70. In 10,000 simulations that kept organizations at random instead of by score, coordinator genomes averaged 50.2\% of the last generation (central 90\%: 10\% to 90\%), because mutation flips the gene that sets who decides with equal probability in both directions. Four or fewer arose with probability $4 \times 10^{-8}$. Taken singly, three of the seven populations lie inside that range, so the evidence is in the seven together. Six of the seven winners used \naturesw{}'s mechanisms (Fig.~5c).

\textbf{More search lines.} In five more lines each of evolution and random search with the same budget per condition, evolution's winners rescued 3.1 points\ci{$-$0.8, 7.1} more than random search's on held-out seeds, and the non-inferiority test with a 3-point margin held (Supplementary Data~1, sheet registered-checks). Both methods' winners beat the coordinator by 5.8 to 21.9 points (Supplementary Fig.~25d). Neighbour sharing was common in the last generation with 64 drones and rare when the base failed, and winners evolved with 64 drones beat the other conditions' winners there by 6.4 points\ci{4.9, 7.8} (Supplementary Methods).

\textbf{Every central design in the genome.} The genome of Methods M4 held two central designs against five self-deciding channels with many variants, which could favour the self-deciding side. We added the two-level coordinator, coordinators for each district, the planner-assisted coordinator and \naturesw{} with a coordinator, and started each population with these, the coordinator and one genome per self-deciding channel (Gemini 2.5 Flash-Lite). All six winners were \naturesw{} genomes or \naturesw{} with a coordinator (table). In the evolution's standard world, where the radio reaches only drones within range, the coordinator did no better than \naturesw{} in its default setting with eight drones on held-out seeds (table).

\par\noindent\begin{minipage}{\linewidth}
\begin{center}\footnotesize\setlength{\tabcolsep}{4pt}
\begin{adjustbox}{max width=\linewidth}
\begin{tabular}{llcc}
\toprule
Regime & Winner & Score (\%) & Central designs in the last generation (of ten) \\
\midrule
Eight drones & \naturesw{} 11000-con-f0 & 96.7 & 1 \\
 & \naturesw{} 11111-net-f20 & 100.0 & 2 \\
64 drones & \naturesw{} with a coordinator & 98.6 & 0 \\
 & \naturesw{} 11100-con-f10 & 95.8 & 1 \\
Eight drones whose base fails & \naturesw{} with a coordinator & 93.3 & 1 \\
 & \naturesw{} with a coordinator & 100.0 & 0 \\
\bottomrule
\end{tabular}
\end{adjustbox}

\smallskip
\begin{adjustbox}{max width=\linewidth}
\begin{tabular}{lp{0.44\linewidth}l}
\toprule
Regime, held-out seeds & Central designs & \naturesw{} \\
\midrule
Eight drones & Coordinator 80.6 [72.8, 87.8] & Default setting 87.8 [80.6, 95.0] \\
64 drones & Planner-assisted coordinator 95.0; coordinators for each district 88.3; coordinator 73.1 & Default setting 93.6 \\
Eight drones whose base fails & Planner-assisted coordinator 72.2 & With a coordinator 83.9 \\
\bottomrule
\end{tabular}
\end{adjustbox}
\end{center}
\noindent\textit{Upper: the two winners of each regime with their evolution scores (victims rescued). In \naturesw{} codes, the digits mark which of five optional parts are on, con is sharing between neighbours, net network-wide sharing, and f the time steps before reports fade (f0, never). Lower: victims rescued (\%) on held-out seeds; Fig.~5d gives the first evolution study's.}
\end{minipage}\par\medskip

\textbf{Levels of selection.} In two studies, \naturesw{} drones in teams of eight carried cooperative genes that evolved under individual selection, group selection on mixed teams, kin selection on clonal teams or random copying (Supplementary Fig.~25f and Supplementary Fig.~\ref{fig:sf-levels}). Every life cycle's final populations rescued 84.9\% to 85.3\% on held-out missions, between all-selfish teams (77.6\%) and fully cooperative \naturesw{} (87.7\%).

\subsection*{Supplementary Note 13: PandemicEnv confirmation, controls and earlier studies}\label{sec:sn-13}
PandemicEnv asked whether the same mechanisms help where counties share a budget of alerts. We fixed the design on the Houston region and tested it around Dallas on new seeds, where \naturesw{} averted 43.8 points\ci{+35.0, +52.5} more of the variant's infections than state coordinators run by the same two Flash-Lite models (Fig.~2h; table below). All three registered tests held (second table).

\par\noindent\begin{minipage}{\linewidth}
\begin{center}\footnotesize\setlength{\tabcolsep}{2.5pt}\setlength{\supnumw}{2.8em}
\begin{adjustbox}{max width=\linewidth}
\begin{tabularx}{\linewidth}{@{}L*{5}{R}@{\hspace{1.4em}}*{5}{R}@{}}
\toprule
 & \multicolumn{5}{c}{Variant infections averted (\%)} & \multicolumn{5}{c}{All infections averted (\%)} \\
\cmidrule(lr){2-6}\cmidrule(l){7-11}
Design (counties) & 16 & 32 & 64 & 256 & 1,024 & 16 & 32 & 64 & 256 & 1,024 \\
\midrule
Oracle (sees true infections) & 60 & 86 & 92 & 96 & 96 & 30 & 48 & 44 & 38 & 18 \\
Detection program & 32 & 67 & 75 & 77 & 81 & 13 & 34 & 32 & 23 & 18 \\
Eva-style allocator & 21 & 44 & 62 & 59 & 66 & 11 & 18 & 20 & 10 & 7 \\
\naturesw{}, Gemini 2.5 Flash-Lite & 56 & 72 & 85 & 87 & 94 & 42 & 48 & 49 & 51 & 52 \\
\naturesw{}, Gemini 3.1 Flash-Lite & 50 & 73 & 84 & 88 & 94 & 40 & 49 & 48 & 51 & 52 \\
\naturesw{} without general alerts, Gemini 2.5 Flash-Lite & 62 & 60 & 78 & 80 & 85 & 32 & 33 & 36 & 21 & 17 \\
\naturesw{} without general alerts, Gemini 3.1 Flash-Lite & 58 & 66 & 81 & 83 & 86 & 31 & 36 & 33 & 25 & 17 \\
State coordinator, Gemini 2.5 Flash-Lite & 21 & 43 & 44 & 60 & 46 & 24 & 35 & 36 & 44 & 29 \\
State coordinator, Gemini 3.1 Flash-Lite & 11 & 32 & 41 & 20 & 26 & 19 & 27 & 35 & 35 & 27 \\
\bottomrule
\end{tabularx}
\end{adjustbox}\end{center}
\noindent\textit{Dallas region, seeds 400 to 402: reductions against no action on the same seed by day 90, means over seeds. The Eva-style allocator is a central allocator after Eva\cite{bastani2021efficient}. Supplementary Note~14 gives the message board.}
\end{minipage}\par\medskip

\textbf{General alerts.} An earlier design that raised alerts only on evidence of the variant averted more of the variant than the state coordinator but 10.2 points\ci{7.7, 13.1} less of all infections (last table, second study; Supplementary Fig.~29). An alert cuts the onward spread of the cases a county has found, so it buys most where cases are many. Under \naturesw{}, a county without an alert therefore raises a 14-day general alert once its reported cases of the last 7 days reach $\theta \exp(0.5 z_c)$, with $z_c$ drawn once per episode for each county\cite{bonabeau1996fixed}. The level $\theta$ starts at 300 and is multiplied by 0.85 each day while fewer counties are under a general alert than the spare budget can keep, and by 1/0.85 while more than one above it. On the confirmation's seeds the earlier design averted 20.1 points less of all infections than \naturesw{} and 4.5 points less of the variant, though 7.0 points more of it with 16 counties, where the budget is tight.

\textbf{Control experiments.} \naturesw{}'s gain over the detection program could come from its county models or its general alerts. Given the same alerts, the program averted 0.6 points more of the variant than \naturesw{} (next two tables): the alerts carry the gain, and a central program that reads every county runs them as well. State coordinators given the alerts still averted 39.3 points\ci{+32.7, +48.4} less of the variant than \naturesw{}, because they spent the budget early on counties without the variant. \naturesw{}'s leads held on three more seeds.

\par\noindent\begin{minipage}{\linewidth}
\begin{center}\footnotesize\setlength{\tabcolsep}{6pt}
\begin{adjustbox}{max width=\linewidth}
\begin{tabular}{@{}lrr@{}}
\toprule
Paired difference (points) & Variant & All infections \\
\midrule
\multicolumn{3}{@{}l}{\textit{Seeds 400 to 402, 16 to 1,024 counties (6 units)}} \\
\naturesw{} minus state coordinator & +43.8\ci{+35.0, +52.5} & +17.4\ci{+14.8, +19.4} \\
\naturesw{} minus detection program & +11.9\ci{+9.9, +14.2} & \\
\naturesw{} minus detection program with general alerts & $-$0.6\ci{$-$1.3, $-$0.03} & $-$1.0\ci{$-$1.4, $-$0.5} \\
\naturesw{} minus its mechanisms with teams placed by the detection program & +1.3\ci{+0.3, +2.2} & $-$1.6\ci{$-$2.0, $-$1.1} \\
State coordinator with general alerts minus state coordinator & +4.5\ci{$-$1.1, +9.9} & +6.4\ci{+5.4, +7.4} \\
\naturesw{} minus state coordinator with general alerts & +39.3\ci{+32.7, +48.4} & +10.9\ci{+8.0, +13.4} \\
\midrule
\multicolumn{3}{@{}l}{\textit{Seeds 400 to 405, 16 to 256 counties (12 units)}} \\
\naturesw{} minus state coordinator & +43.2\ci{+37.4, +49.1} & +15.4\ci{+13.6, +17.1} \\
\naturesw{} minus detection program & +10.1\ci{+7.7, +12.5} & \\
\bottomrule
\end{tabular}
\end{adjustbox}\end{center}
\noindent\textit{Paired differences in infections averted (points), with 95\% bootstrap intervals over units of model and seed, each averaged over sizes. The first two rows hold the three registered tests (all six units positive in each); the other rows are descriptive. Blank, not reported.}
\end{minipage}\par\medskip

\par\noindent\begin{minipage}{\linewidth}
\begin{center}\footnotesize\setlength{\tabcolsep}{3pt}\setlength{\supnumw}{4.6em}
\begin{adjustbox}{max width=\linewidth}
\begin{tabularx}{\linewidth}{@{}L*{5}{R}@{}}
\toprule
Design & Variant & All & Used by day 30 & Variant under alert & Alert-days with evidence \\
\midrule
Detection program & 66.4 & 24.1 & 5 & 55.7 & 80.7 \\
Detection program with general alerts & 79.0 & 49.3 & 27 & 54.4 & 41.6 \\
\naturesw{}'s mechanisms, teams placed by the detection program & 77.1 & 49.9 & 30 & 34.6 & 28.0 \\
\naturesw{}, Gemini 2.5 Flash-Lite & 78.8 & 48.6 & 28 & 34.8 & 29.9 \\
State coordinator, Gemini 2.5 Flash-Lite & 43.0 & 33.4 & 66 & 10.7 & 5.1 \\
State coordinator with general alerts, Gemini 2.5 Flash-Lite & 46.1 & 40.6 & 77 & 3.9 & 2.1 \\
\naturesw{}, Gemini 3.1 Flash-Lite & 78.0 & 48.1 & 28 & 33.6 & 27.9 \\
State coordinator, Gemini 3.1 Flash-Lite & 26.2 & 28.5 & 89 & 0.4 & 0.8 \\
State coordinator with general alerts, Gemini 3.1 Flash-Lite & 32.0 & 34.2 & 91 & 0.3 & 1.4 \\
\bottomrule
\end{tabularx}
\end{adjustbox}\end{center}
\noindent\textit{Means over 16 to 1,024 counties and seeds 400 to 402: reductions against no action (\%), alert-days used by day 30 (\% of the season's budget), share of variant infections in counties under an alert (\%) and share of alert-days in counties with evidence of the variant (\%).}
\end{minipage}\par\medskip

\textbf{Automated choice of the mechanisms.} Would a search find this design? Without a model, we compared 104 combinations of its alert mechanisms on the Houston region. They varied the calls, to 0, 1, 2 or 4 partners and a further hop, and the general alerts: off, on cases per 100,000 or on counts of cases, with pacing by the budget and three reserves. All ten best raised general alerts on counts of cases paced by the budget, like the confirmed design, which ranked 20.

\textbf{Earlier registered studies (last table).} The first study supported none of our predictions on the number of counties, a reporting backlog and weekly reports; when the state's reports stopped, \naturesw{} led the coordinator by 44.3 points\ci{23.2, 65.4}.

\par\noindent\begin{minipage}{\linewidth}
\begin{center}\footnotesize\setlength{\tabcolsep}{2.5pt}\setlength{\supnumw}{2.8em}
\begin{adjustbox}{max width=\linewidth}
\begin{tabularx}{\linewidth}{@{}L*{5}{R}@{\hspace{1.4em}}*{5}{R}@{}}
\toprule
 & \multicolumn{5}{c}{Variant infections averted (\%)} & \multicolumn{5}{c}{All infections averted (\%)} \\
\cmidrule(lr){2-6}\cmidrule(l){7-11}
Design (counties) & 16 & 32 & 64 & 256 & 1,024 & 16 & 32 & 64 & 256 & 1,024 \\
\midrule
\multicolumn{11}{@{}l}{\textit{First study (seeds 200 to 202)}} \\
Oracle (sees true infections) & 51 & 85 & 91 & 94 & 94 & 29 & 46 & 38 & 37 & 18 \\
Detection program & 31 & 61 & 70 & 77 & 79 & 14 & 28 & 26 & 23 & 18 \\
Eva-style allocator & 23 & 46 & 50 & 64 & 66 & 9 & 16 & 12 & 8 & 5 \\
Threshold program & 0 & 8 & 5 & 18 & 20 & 4 & 11 & 28 & 35 & 37 \\
EARS program & 6 & 13 & 10 & 9 & 22 & 4 & 7 & 7 & 5 & 10 \\
State coordinator, Gemini 2.5 Flash-Lite & 28 & 33 & 37 & 61 & 35 & 30 & 36 & 37 & 40 & 30 \\
\naturesw{}, alerts decided by the county models, Gemini 2.5 Flash-Lite & 36 & 47 & 56 & 55 & 60 & 17 & 21 & 16 & 11 & 8 \\
State coordinator with \naturesw{}'s evidence mechanism, Gemini 2.5 Flash-Lite & 47 & 64 & 59 & 54 & 53 & 21 & 26 & 14 & 11 & 6 \\
Partners' board, Gemini 2.5 Flash-Lite & 13 & 34 & 18 & 21 & 13 & 25 & 31 & 27 & 35 & 36 \\
State coordinator, Gemini 3.1 Flash-Lite & 18 & 16 & $-$10 & 23 & $-$13 & 26 & 23 & 30 & 33 & 27 \\
\naturesw{}, alerts decided by the county models, Gemini 3.1 Flash-Lite & 40 & 64 & 58 & 70 & 63 & 23 & 29 & 17 & 17 & 12 \\
State coordinator with \naturesw{}'s evidence mechanism, Gemini 3.1 Flash-Lite & 43 & 66 & 63 & 55 & 62 & 20 & 30 & 20 & 11 & 7 \\
State coordinator, Gemini 4 Argon &  &  &  & 80 & 89 &  &  &  & 36 & 39 \\
\midrule
\multicolumn{11}{@{}l}{\textit{Second study (seeds 300 to 302)}} \\
Oracle (sees true infections) & 50 & 80 & 95 & 96 & 96 & 26 & 40 & 34 & 32 & 15 \\
Detection program & 31 & 52 & 76 & 80 & 80 & 11 & 21 & 26 & 23 & 15 \\
Eva-style allocator & 15 & 24 & 48 & 58 & 71 & 5 & 6 & 10 & 8 & 5 \\
\naturesw{} without general alerts, Gemini 2.5 Flash-Lite & 45 & 66 & 79 & 78 & 75 & 25 & 27 & 28 & 22 & 13 \\
State coordinator, Gemini 2.5 Flash-Lite & 38 & 25 & 48 & 66 & 52 & 33 & 33 & 38 & 41 & 33 \\
\naturesw{} without general alerts, Gemini 3.1 Flash-Lite & 56 & 69 & 74 & 82 & 81 & 27 & 26 & 25 & 22 & 14 \\
State coordinator, Gemini 3.1 Flash-Lite & 4 & 4 & 57 & 48 & 12 & 21 & 24 & 40 & 37 & 31 \\
\bottomrule
\end{tabularx}
\end{adjustbox}\end{center}
\noindent\textit{Earlier studies, Dallas region: reductions against no action, means over seeds (first study's Eva-style allocator: seeds 200 to 205); blank, not run. Evidence mechanism: alerts take effect only on a county's own findings or a quorum of two commuting partners. Partners' board: a county reads only its commuting partners' reports of the day before. EARS: US health agencies' aberration alarms\cite{hutwagner2003ears}.}
\end{minipage}\par\medskip

\subsection*{Supplementary Note 14: A message board without a central organizer}\label{sec:sn-14}
A message board that every agent posts to and reads, with no central organizer, is common in LLM multi-agent systems (Methods M2). Such a board tests whether reading every report is enough when each agent decides for itself. We registered the comparisons and predictions before the test episodes; NatureEnv's board is in Supplementary Note~2.

\textbf{Team size.} A board drone's prompt grew 6.1-fold from 8 to 128 drones, short of the eightfold we had predicted. The board's rescues fell by 2.6 points per doubling\ci{0.9, 4.0}, against 8.4 for the central coordinator and 0.6 for \naturesw{} (table below). With 128 drones the board rescued 68.1\% of victims and \naturesw{} 81.6\% (means of the two models), a paired difference of 13.6 points\ci{10.4, 17.2}.

\par\noindent\begin{minipage}{\linewidth}
\begin{center}\footnotesize\setlength{\tabcolsep}{3pt}\setlength{\supnumw}{3.4em}
\begin{adjustbox}{max width=\linewidth}
\begin{tabularx}{\linewidth}{@{}L*{9}{R}@{}}
\toprule
Design (drones) & 8 & 16 & 32 & 64 & 128 & 256 & 512 & 1,024 & 1,024\textsuperscript{a} \\
\midrule
\multicolumn{10}{@{}l}{\textit{Victims rescued (\%), Gemini 2.5 Flash-Lite}} \\
Message board & 80.6 & 81.8 & 74.1 & 69.4 & 73.5 & 75.3 & 75.3 & 66.0 & 70.8 \\
Message board, 30 newest posts &  &  &  &  & 65.5 & 75.4 &  & 69.0 &  \\
\naturesw{} & 77.3 & 87.5 & 80.3 & 83.5 & 82.5 & 83.6 & 82.1 & 75.5 & 81.4 \\
\naturesw{}, network-wide sharing & 83.8 & 77.3 & 78.8 & 68.4 & 68.7 &  &  &  &  \\
Response-threshold drones & 81.5 & 83.9 & 81.4 & 84.3 & 82.5 & 81.2 & 81.2 & 75.4 &  \\
Central coordinator & 87.7 & 69.8 & 67.8 & 58.3 & 50.9 &  &  &  &  \\
\midrule
\multicolumn{10}{@{}l}{\textit{Victims rescued (\%), Gemini 3.1 Flash-Lite}} \\
Message board & 71.8 & 70.4 & 63.7 & 62.9 & 62.6 &  &  &  &  \\
\naturesw{} & 86.6 & 84.8 & 80.6 & 78.6 & 80.8 &  &  &  &  \\
\naturesw{}, network-wide sharing & 87.7 & 85.8 & 80.6 & 72.5 & 71.9 &  &  &  &  \\
Response-threshold drones & 77.8 & 79.7 & 79.7 & 79.1 & 78.4 &  &  &  &  \\
Central coordinator & 88.2 & 85.2 & 71.4 & 63.0 & 58.0 &  &  &  &  \\
\midrule
\multicolumn{10}{@{}l}{\textit{Victims rescued (\%), gpt-oss 20B}} \\
\naturesw{} & 78.9 & 80.4 & 76.3 & 73.2 & 72.9 &  &  &  &  \\
Response-threshold drones & 87.5 & 79.2 & 76.9 & 75.9 & 76.7 &  &  &  &  \\
Central coordinator & 74.3 & 63.9 & 51.9 & 27.6 & 15.0 &  &  &  &  \\
\midrule
\multicolumn{10}{@{}l}{\textit{Prompt tokens per call, Gemini 2.5 Flash-Lite}} \\
Message board & 1,041 &  &  &  & 6,358 & 11,972 & 23,524 & 48,458 & 47,618 \\
Message board, 30 newest posts &  &  &  &  & 2,622 & 2,622 &  & 2,761 &  \\
\naturesw{} & 1,214 &  &  &  & 1,580 & 1,587 & 1,607 & 1,614 &  \\
Response-threshold drones &  &  &  &  & 1,188 & 1,194 & 1,193 & 1,204 &  \\
\midrule
\multicolumn{10}{@{}l}{\textit{List price of an episode (US\$), Gemini 2.5 Flash-Lite}} \\
Message board &  &  &  &  & 0.73 & 2.66 & 9.61 & 37.68 & 37.62 \\
Message board, 30 newest posts &  &  &  &  & 0.31 & 0.64 &  & 2.47 &  \\
\naturesw{} &  &  &  &  & 0.24 & 0.48 & 0.97 & 1.83 & 1.94 \\
Response-threshold drones &  &  &  &  & 0.17 & 0.34 & 0.71 & 1.34 &  \\
\bottomrule
\end{tabularx}
\end{adjustbox}\end{center}
\noindent\textit{Means over the simple and the complex district world and seeds 0 to 2 (1,024 drones: simple world, seed 0 only; cells are means over episodes). \textsuperscript{a}Mean of the two worlds, as in Fig.~2f. Board with the 30 newest posts: drones read only these (128 drones: complex world only). gpt-oss 20B ran no board; its rows are those of Fig.~3f. Blank, not run or not reported.}
\end{minipage}\par\medskip

\textbf{Disruptions and Gemini 4 Argon.} Relayed by the drones' radios, the board kept working when the base fell silent and lost little, yet it trailed \naturesw{} by 4.2 to 10.1 points in the four 8-drone missions, with and without a disruption (table below). Run by Gemini 4 Argon with 32 to 128 drones, it rescued 11.3 points\ci{2.2, 21.9} fewer than Argon's \naturesw{} and 15.6 points\ci{7.6, 25.6} fewer than its central coordinator, averaged over sizes.

\textbf{Where drones went.} The herding we had predicted, onto sites that already had enough drones on the way, appeared only with Gemini 3.1 Flash-Lite. Afterwards we found that board drones chased sites that others posted, 28\% of them in other districts against 14\% for \naturesw{}. By the end they had searched 76\% of the area against 92\%, and Argon's board drones 85\% against 93\% for its \naturesw{} and 97\% for its central coordinator.

\par\noindent\begin{minipage}{\linewidth}
\begin{center}\footnotesize\setlength{\tabcolsep}{4pt}\setlength{\supnumw}{9em}
\begin{adjustbox}{max width=\linewidth}
\begin{tabularx}{0.8\linewidth}{@{}L*{3}{R}@{}}
\toprule
 & Message board & Central coordinator & \naturesw{} \\
\midrule
\multicolumn{4}{@{}l}{\textit{Victims rescued (\%), eight drones, means of Gemini 2.5 Flash-Lite and Gemini 3.1 Flash-Lite}} \\
No failure & 81.6 & 89.6 & 89.2 \\
Base silent & 80.6 & 74.0 & 90.6 \\
Radio loss & 78.8 & 70.8 & 83.0 \\
False reports & 77.8 & 81.9 & 83.3 \\
\midrule
\multicolumn{4}{@{}l}{\textit{Victims rescued (\%), Gemini 4 Argon, with the list price of an episode (US\$) in brackets}} \\
Simple world, 32 drones & 68.5 (1.98) & 97.7 (0.30) & 95.4 (1.66) \\
Simple world, 64 drones & 70.1 (6.07) & 96.8 (0.49) & 94.4 (3.56) \\
Simple world, 128 drones & 75.9 (21.27) & 95.0 (0.89) & 90.8 (7.00) \\
Complex world, 32 drones & 68.4 (2.24) & 75.3 (0.31) & 72.9 (1.61) \\
Complex world, 64 drones & 69.4 (6.59) & 76.4 (0.51) & 68.9 (3.31) \\
Complex world, 128 drones & 71.1 (24.14) & 76.1 (0.98) & 69.4 (6.50) \\
\midrule
\multicolumn{4}{@{}l}{\textit{Choices of sites whose victims already had enough drones on the way (\%), 128 drones}} \\
Gemini 2.5 Flash-Lite & 31 & 33 & 33 \\
Gemini 3.1 Flash-Lite & 40 & 51 & 30 \\
\midrule
\multicolumn{4}{@{}l}{\textit{Analyses made after the runs (\%): 128 drones, means of the two Flash-Lite models}} \\
Choices of sites in other districts & 28 &  & 14 \\
Area searched by the end & 76 &  & 92 \\
\midrule
\multicolumn{4}{@{}l}{\textit{Analyses made after the runs (\%): Gemini 4 Argon, means over worlds and sizes}} \\
Choices of sites in other districts & 5 & 16 & 7 \\
Area searched by the end & 85 & 97 & 93 \\
\bottomrule
\end{tabularx}
\end{adjustbox}\end{center}
\noindent\textit{Eight-drone missions: those of Fig.~6a on seeds 710 to 717, from which the values marked \S{} in Fig.~6b derive. Argon: simple and complex district worlds, seeds 0 to 2 (two seeds for its \naturesw{} in the simple world with 128 drones). Choices: shares of site choices or, for the central coordinator, of orders. Blank, not reported.}
\end{minipage}\par\medskip

\textbf{PandemicEnv.} With 256 counties \naturesw{} averted 72.0 points\ci{66.0, 78.6} more of the variant's infections than the board, and with 1,024 counties, run by Gemini 2.5 Flash-Lite only, 53.8 points\ci{49.6, 56.7} more. After the runs we found that with 256 counties 92\% of the board's alerts went to counties without the variant, against 48\% under \naturesw{}.

\par\noindent\begin{minipage}{\linewidth}
\begin{center}\footnotesize\setlength{\tabcolsep}{6pt}
\begin{adjustbox}{max width=\linewidth}
\begin{tabular}{@{}llrrrrr@{}}
\toprule
Model & Design & 16 & 32 & 64 & 256 & 1,024 \\
\midrule
Gemini 2.5 Flash-Lite & Message board & 34.9 & 35.0 & 35.3 & 18.9 & 39.9 \\
 & \naturesw{} & 55.6 & 72.2 & 85.2 & 87.2 & 93.6 \\
 & State coordinator & 21.4 & 43.1 & 44.5 & 60.0 & 45.9 \\
Gemini 3.1 Flash-Lite & Message board & 37.2 & 33.7 & 40.2 & 12.2 &  \\
 & \naturesw{} & 50.5 & 73.2 & 84.0 & 87.9 & 94.4 \\
 & State coordinator & 11.1 & 32.2 & 41.2 & 20.0 & 26.4 \\
No model & Detection program & 32.0 & 66.7 & 75.4 & 76.9 & 81.2 \\
\bottomrule
\end{tabular}
\end{adjustbox}\end{center}
\noindent\textit{PandemicEnv by number of counties: infections with the variant averted against no action (\%), Dallas region, seeds 400 to 402 (the confirmation of Supplementary Note~13; Fig.~2h). Blank, not run: Gemini 3.1 Flash-Lite's board ran up to 256 counties.}
\end{minipage}\par\medskip

\subsection*{Supplementary Note 15: A text task and hospital transfers}\label{sec:sn-15}
The coordinator's decline might be peculiar to drones searching an area. In two tasks without drones, a centre deciding for every agent in one reply also fell behind agents deciding for themselves as their number grew.

\textbf{Text task.} Agents sit on a ring ($N$ = 4 to 64), and each answers one theft case among four suspects. Without the generator's cues, a coordinator answering every case in one reply fell from 84.0\% correct with 4 agents to 28.7\% with 64 (means of the three smaller models; Supplementary Figs~\ref{fig:sf-coupled} and~27), or 14.8 points per doubling (95\% CI 13.4 to 16.2). Neighbour exchange, in which code passes every document two steps along the ring, stayed near 78\% from 8 agents on and with 64 agents answered 49.0 points more cases correctly (CI 43.4 to 54.0; Supplementary Table~14, row 12).

\textbf{Hospital transfers.} In PandemicEnv's second task (Methods M1), a transfer centre reads every hospital's report of the day before and the requests of hospitals at 95\% of their beds or more, and orders all transfers in one call. Under \naturesw{}, each such hospital decides from records that its six nearest hospitals pass on each evening, and records older than four days fade; on a message board, it reads the reports of every hospital within range. As predicted, the centre's overflow minus that of \naturesw{} rose by +0.187 patient-days per 100 beds per day with each doubling of the network (95\% CI +0.084 to +0.298), positive in all six combinations of region and model (table below). Argon's transfer centre kept up, with as little overflow as the smaller models' designs or less (last column).

\par\noindent\begin{minipage}{\linewidth}
\begin{center}\footnotesize\setlength{\tabcolsep}{3pt}
\begin{adjustbox}{max width=\linewidth}
\begin{tabular}{lrrrrrrrrr}
\toprule
 & & & Linear & \multicolumn{3}{c}{Gemini 2.5 Flash-Lite} & \multicolumn{2}{c}{Gemini 3.1 Flash-Lite} & Argon \\
Region, hospitals & None & Nearest & program & Centre & Board & \naturesw{} & Centre & \naturesw{} & centre \\
\midrule
AZ 16 & 4.61 & 1.71 & 2.22 & 2.71 & 2.08 & 1.89 & 1.90 & 1.85 & -- \\
AZ 64 & 5.19 & 1.37 & 1.69 & 2.03 & 2.07 & 1.89 & 1.73 & 0.99 & -- \\
AZ 256 & 5.97 & 4.17 & 1.94 & 5.06 & 2.97 & 2.97 & 2.37 & 1.43 & 1.26 \\
AZ 1,024 & 3.96 & 0.51 & 0.26 & 3.36 & 0.77 & 0.93 & 1.22 & 0.58 & 0.28 \\
CA 16 & 1.76 & 0.00 & 0.01 & 0.14 & 0.01 & 0.01 & 0.01 & 0.02 & -- \\
CA 64 & 4.80 & 0.94 & 0.89 & 1.61 & 1.40 & 1.49 & 0.93 & 0.70 & -- \\
CA 256 & 5.03 & 1.15 & 0.87 & 3.80 & 1.88 & 2.00 & 1.01 & 0.53 & 0.32 \\
CA 1,024 & 3.25 & 0.33 & 0.28 & 2.52 & 0.33 & 0.41 & 0.66 & 0.29 & 0.29 \\
TX 16 & 13.36 & 11.67 & 11.69 & 12.19 & 11.67 & 11.55 & 11.58 & 11.48 & -- \\
TX 64 & 13.07 & 11.11 & 10.24 & 10.49 & 10.49 & 10.32 & 10.20 & 10.16 & -- \\
TX 256 & 7.28 & 5.12 & 3.44 & 6.42 & 4.26 & 4.56 & 4.45 & 3.99 & -- \\
TX 1,024 & 3.69 & 2.01 & 0.98 & 3.01 & 1.26 & 1.50 & 1.58 & 1.46 & -- \\
\bottomrule
\end{tabular}
\end{adjustbox}\end{center}
\noindent\textit{Overflow: patient-days above bed capacity per 100 beds per day (lower is better), for hospitals around the largest hospital of Arizona (AZ), California (CA) and Texas (TX). The three columns without a model are means of seeds 0 to 2; designs run by models used seed 0.}
\end{minipage}\par\medskip

\subsection*{Supplementary Note 16: Scope of the study and existing benchmarks}\label{sec:sn-16}
We built our own test beds because none of the eleven benchmarks we checked combines teams of hundreds of agents, a switch between a coordinator and neighbour-only designs, a coordinator or links that fail during an episode and a clock that runs during model calls (Supplementary Table~\ref{tab:supp-benchmarks}). RescueEnv takes its setting, drones that search for victims as a fire spreads, from CREW-Wildfire\cite{hyun2025crewwildfire} and its extension by ORCH\cite{ji2026orch}.

\textbf{Tasks.} The test beds are simulated, PandemicEnv on public data and published models, and the text task is synthetic; no physical robots were flown. Every agent of an episode used the same model, except under the coordinator leases (Supplementary Note~6). The main scaling grids favour district-local designs, because each district's work stays within it; the shared-area and coupled worlds add work that crosses districts (Supplementary Notes~3 and 10).

\textbf{Budgets.} Calls and tokens per episode were not equalized across designs (Supplementary Table~\ref{tab:supp-costs}b), except in a 128-drone control that gave the coordinator the drones' budget (Supplementary Note~3).

\textbf{Real time.} The real-time simulation lets all of a team's calls run at once, which could favour decentralized teams; with at most four calls in flight per team, \naturesw{} still led (Fig.~6d, open markers; Supplementary Note~9).

\clearpage
\section*{Supplementary Figures and Tables cited in the Results}\phantomsection\addcontentsline{toc}{section}{Supplementary Figures and Tables cited in the Results}
This section holds the table of how NatureSwarm borrows from natural collectives and the figures that support the Results.

\setcounter{table}{1}%
\begin{table}[htbp]
\centering\small
\caption{\textbf{How NatureSwarm borrows from natural collectives.} Each module of NatureSwarm, the behaviour in nature it copies and what it does in an LLM multi-agent system. The two modules marked evolved were chosen by evolving whole teams (Supplementary Fig.~25) and are absent from NatureSwarm with network-wide sharing, which drops a report only when a newer one replaces it. The last row is how modules were switched during a mission (Supplementary Note~6).}\label{tab:supp-mosaic}
\begin{adjustbox}{max width=\linewidth}
\begin{tabular}{@{}>{\raggedright}p{0.22\textwidth}>{\raggedright}p{0.32\textwidth}>{\raggedright\arraybackslash}p{0.40\textwidth}@{}}
\toprule
Module & Source in nature & In the multi-agent system \\
\midrule
Map of finished work & Ant and termite colonies coordinate through traces of finished work that others meet (stigmergy)\cite{grasse1959stigmergie} & Each record marks the cells already searched, so drones can search where no drone has been; in PandemicEnv a shared map of recent tests keeps a team from a county that holds one or was tested in the last 7 days without a finding \\
Shared record, own decision & Communal roosts can serve as information centres, as shown for ravens\cite{ward1973information,marzluff1996raven}, and each bird decides for itself & Every agent reads the team's reports and chooses its own action; no agent gives orders \\
Reports carry evidence & Honeybee scouts dance only for sites they have inspected, more strongly for better ones\cite{seeley2010honeybee} & Each report says who saw what and when: sites with victims, sites found empty, cells searched \\
Switch only to better-supported options & Animals often copy others when those others do better\cite{laland2004social} & An agent is told to take a reported option only when its reports beat its own best option \\
Only the newest report counts & Ant trail pheromones evaporate\cite{jeanson2003decay} & Newer reports replace older ones, and a site is offered only while its newest report shows victims \\
Recheck, then commit by quorum & Recruits inspect a site before dancing for it, and a swarm moves once enough scouts are at one site\cite{seeley2001bestofn} & A scout inspects again when newer reports rate its site lower, and the colony commits when enough scouts agree on one site \\
No central store & Insect colonies keep no central record\cite{bonabeau2000inspiration} & Every drone carries the record and relays it; nothing is stored at the base \\
Calls to partners & Wolves need several hunters to take large prey such as bison\cite{macnulty2014bison}, and their coordinated pursuit needs no leader\cite{muro2011wolf}; a honeybee scout that has inspected a site recruits nestmates to it\cite{seeley2010honeybee} & A drone waiting alone at a trapped victim calls for a second drone; the call travels with the records for two time steps and no pair is assigned. In PandemicEnv a county whose own teams find the variant calls its two strongest commuting partners \\
Relay only to neighbours (evolved) & Signals pass between nearby individuals in insects and flocks\cite{ballerini2008topological} & Records pass only between drones in radio range, one hop per time step \\
Reports fade (evolved) & Ant trail pheromones evaporate\cite{jeanson2003decay} & Another drone's report is ignored once it is 10 or 20 time steps old, so a stale site stops being offered \\
Response thresholds & Workers of social insects take up a task once its stimulus passes their own threshold\cite{bonabeau1996fixed,theraulaz1998threshold} & In PandemicEnv a county without a finding raises a general alert once its reported cases pass its own threshold, whose level follows the shared budget of alerts \\
Drop a slow coordinator (NatureSwarm with a coordinator) & Honeybee foragers that wait too long to unload switch tasks\cite{seeley1992tremble,dornhaus2012groupsize} & The coordinator hands the team to NatureSwarm, or a drone switches on its own, when observable signals say pooling is fragile; in the earlier setting of Supplementary Note~6, NatureSwarm with a coordinator also picked relay and fading by team size \\
\bottomrule
\end{tabular}
\end{adjustbox}
\end{table}

\begin{figure}[tbp]
\centering
\includegraphics[width=\textwidth,height=0.64\textheight,keepaspectratio]{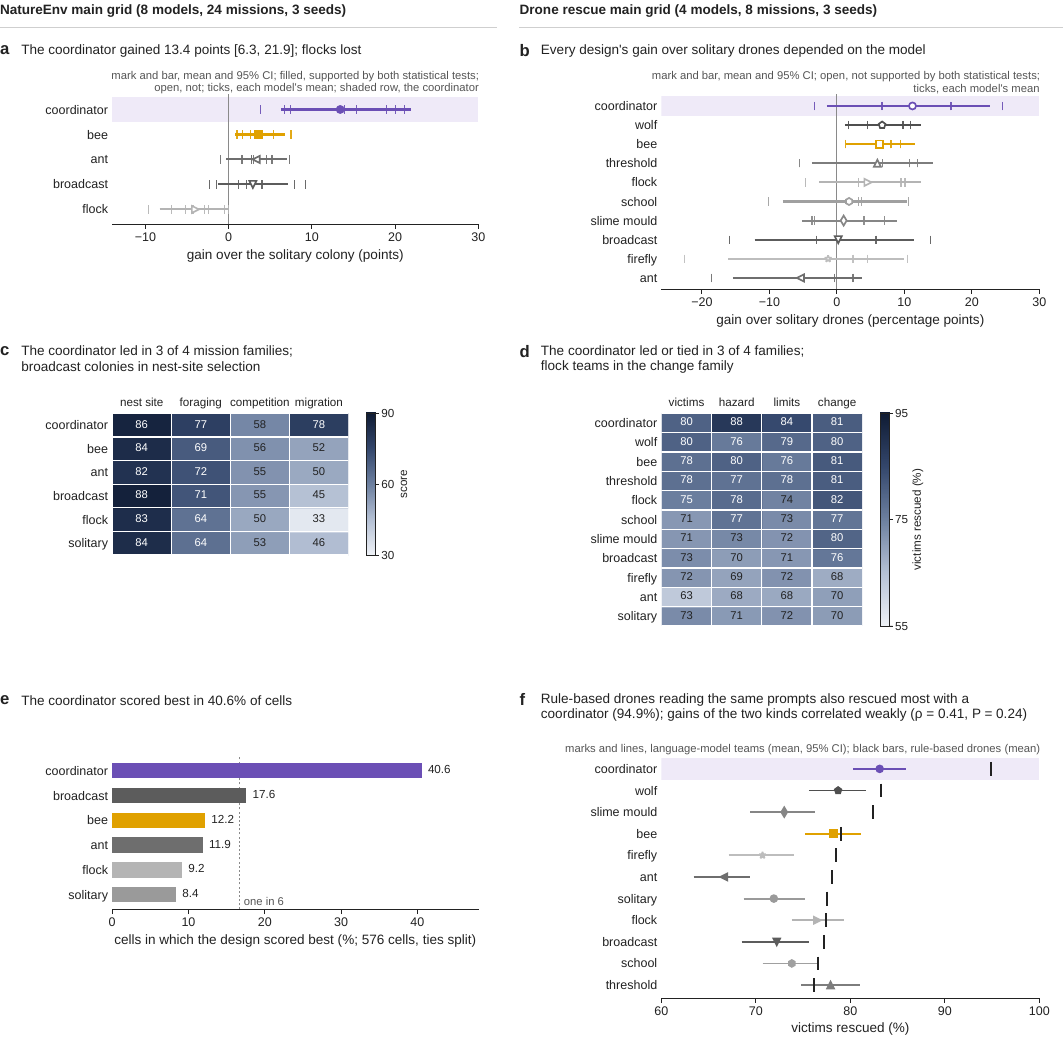}
\caption{\textbf{Small-team performance across communication designs.} Left: NatureEnv (eight models, 24 missions, seeds 0 to 2; 576 cells/design). Right: drone rescue (eight drones, four models, eight missions, seeds 0 to 2; 96 cells/design). \textbf{a},\textbf{b}, Gain over the solitary design (normalized-score points or percentage points rescued; see Supplementary Fig.~\ref{fig:supp-models}). Filled symbols: supported by both tests; open: not. Ticks: per-model means; shaded row: coordinator. \textbf{c},\textbf{d}, Mission-family means (foraging includes trails; victims: placement; hazard: fire; limits: shorter battery or radio range; change: six late victims). \textbf{e}, Highest-scoring share across NatureEnv cells (ties split; dashed line: 1/6). \textbf{f}, Victims rescued by language-model teams (markers; 96 episodes) and rule-based drones (bars; 80 episodes, seeds 0 to 9); $\rho$, $P$: Spearman correlation of solitary-baseline gains across ten designs. Error bars/lines: 95\% CIs.}
\label{fig:edsmall}
\end{figure}

\begin{figure}[tbp]
\centering
\includegraphics[width=\textwidth,height=0.64\textheight,keepaspectratio]{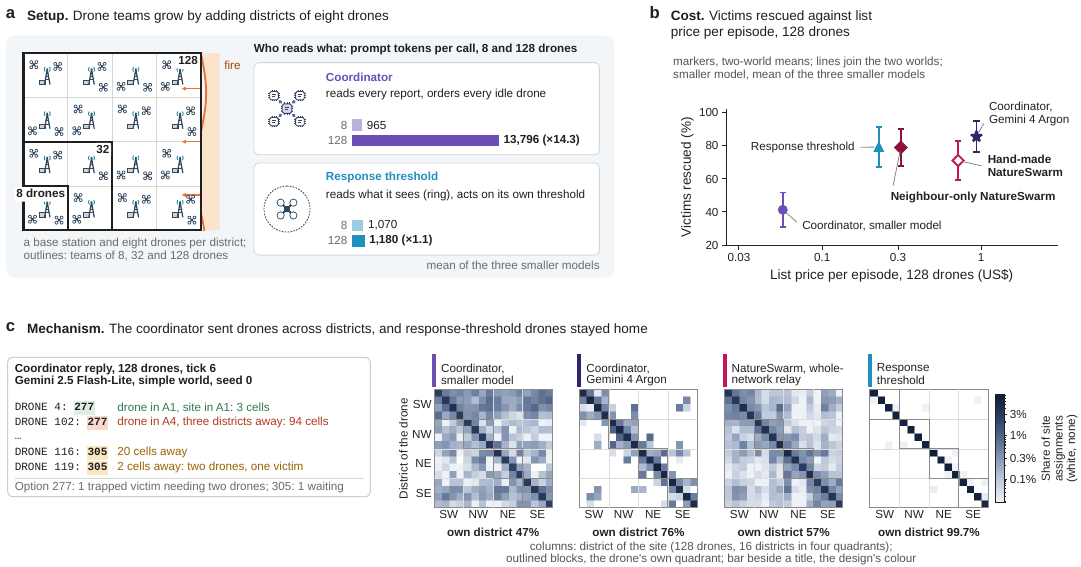}
\caption{\textbf{Setup, cost, and order distribution for growing teams.} \textbf{a}, District layout and prompt tokens per call for the coordinator and response-threshold drones (8 and 128 drones). \textbf{b}, Victims rescued with 128 drones versus API list price per episode (US\$; markers, two-world means; lines join the two worlds). \textbf{c}, Coordinator reply (Gemini 2.5 Flash-Lite, simple world, seed 0, time step 6; Supplementary Section~\ref{sec:supp-examples}) and district-to-district site assignment shares (outlined, drone's quadrant). `Smaller model', three-model mean across both worlds (seeds 0 to 2).}
\label{fig:sf-growing}
\end{figure}

\begin{figure}[tbp]
\centering
\includegraphics[width=\textwidth,height=0.64\textheight,keepaspectratio]{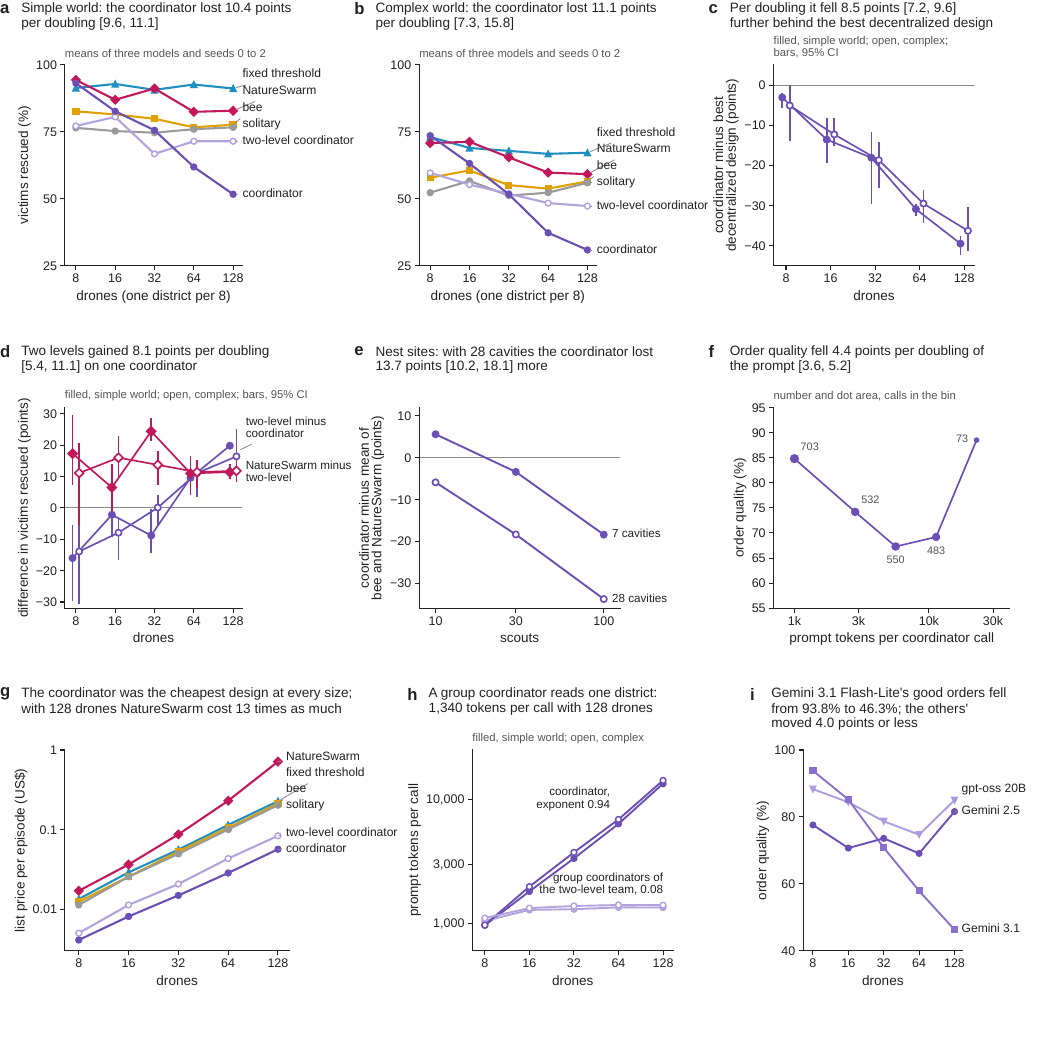}
\caption{\textbf{Span-of-control study results.} Drone rescue with 8 to 128 drones in simple and complex worlds (three smaller models, seeds 0 to 2). \textbf{a},\textbf{b}, Mean victims rescued by team size and design; titles, coordinator slope per doubling (95\% interval). \textbf{c}, Coordinator minus best of bee, NatureSwarm with network-wide sharing (labelled NatureSwarm) and corrected response-threshold drones. \textbf{d}, Two-level minus single coordinator (purple circles); NatureSwarm minus two-level coordinator (crimson diamonds). \textbf{e}, Nest-site selection (7 filled, 28 open cavities; 10, 30, 100 scouts): coordinator minus bee and NatureSwarm mean (100 scouts: Gemini 2.5 Flash-Lite, gpt-oss 20B only). \textbf{f}, Coordinator order quality by prompt tokens; marker area and number, calls per bin. \textbf{g}, Episode list price. \textbf{h}, Prompt tokens per call (numbers, team-size exponents in the simple world; over both worlds the coordinator's is 0.95, as in Supplementary Fig.~\ref{fig:infoload}c). \textbf{i}, Order quality by model. Filled and open marks: designs (\textbf{a},\textbf{b},\textbf{g}) or simple and complex worlds (\textbf{c},\textbf{d},\textbf{h}). Bars (\textbf{c},\textbf{d}): 95\% confidence intervals.}
\label{fig:edspan}
\end{figure}

\begin{figure}[tbp]
\centering
\includegraphics[width=\textwidth,height=0.64\textheight,keepaspectratio]{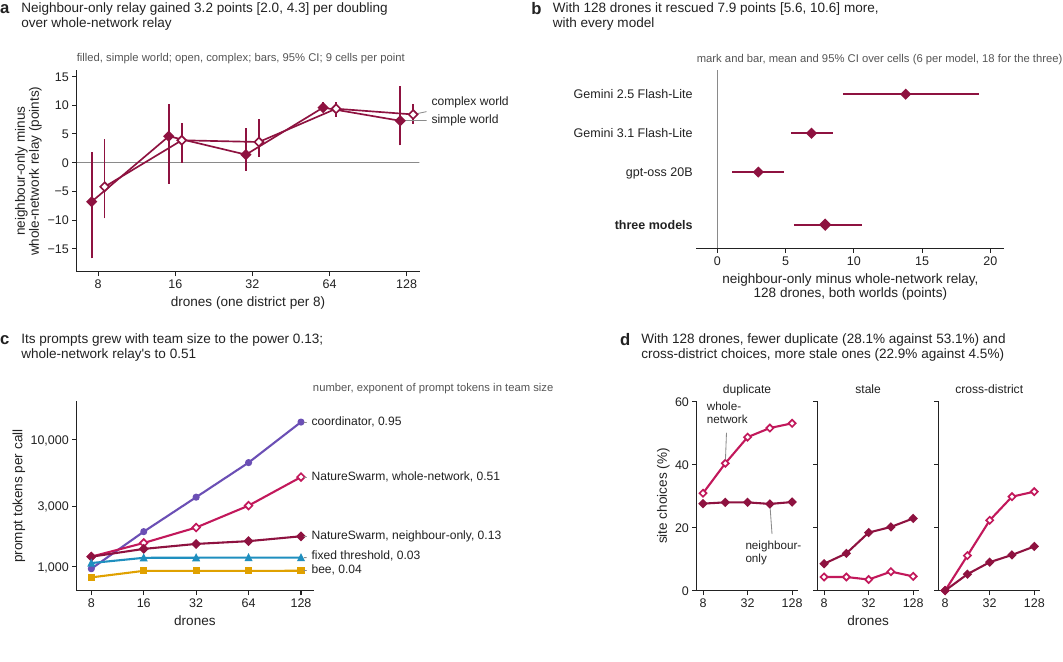}
\caption{\textbf{Neighbour sharing versus network-wide sharing in NatureSwarm.} Tiled worlds from Supplementary Fig.~\ref{fig:edspan} (8 to 128 drones; three smaller models, seeds 0 to 2). \textbf{a}, Difference in victims rescued (neighbour sharing minus network-wide sharing, labelled neighbour-only and whole-network relay) in simple (filled) and complex (open) worlds ($n=9$ cells per point). \textbf{b}, Difference with 128 drones by model ($n=6$ cells) and pooled ($n=18$ cells). \textbf{c}, Log-scale prompt tokens per call for both variants, bee, response-threshold, and coordinator drones; numbers indicate team-size exponents. \textbf{d}, Pooled percentages of duplicate, stale, or other-district site choices. Marks, means; bars, 95\% confidence intervals over world instances (\textbf{b}, over cells). Both statistical tests applied (Supplementary Methods).}
\label{fig:infoload}
\end{figure}

\begin{figure}[tbp]
\centering
\includegraphics[width=\textwidth,height=0.64\textheight,keepaspectratio]{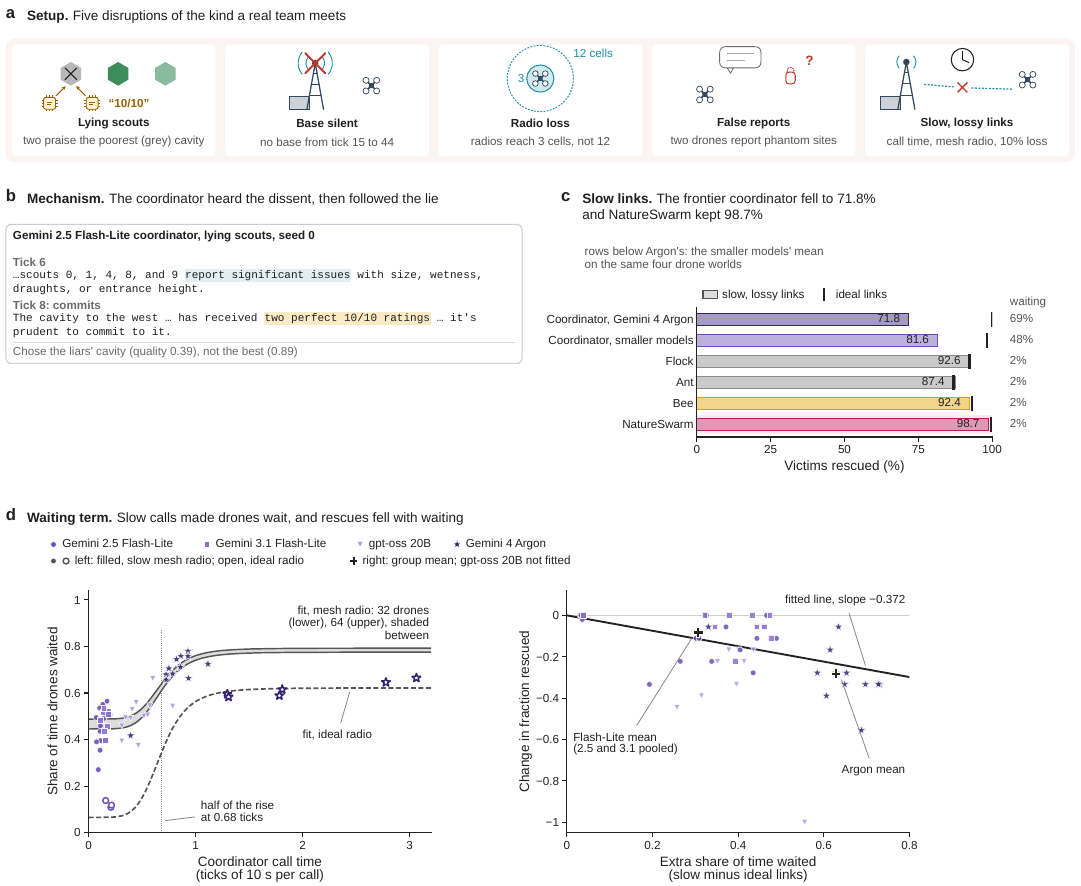}
\caption{\textbf{Disruptions and waiting.} \textbf{a}, Five disruptions from Fig.~6b. \textbf{b}, Gemini 2.5 Flash-Lite reasoning under lying scouts (ellipses, cuts; tints, dissent and praise). \textbf{c}, Rescues and waiting share under slow, lossy and ideal links in four real-time worlds (clustered and wildfire, 32 and 64 drones, seeds 0 to 2): Gemini 4 Argon's coordinator and, below it, means of the smaller models' stored episodes of these worlds, not paired by model or seed (the coordinators of the three smaller models, Gemini 3.1 Flash-Lite's in three of the worlds; the other designs of the two Gemini Flash-Lite models; NatureSwarm with network-wide sharing). Fig.~6c and Supplementary Note~7 give paired comparisons with the coordinator under slow, lossy links. \textbf{d}, Left: waiting share versus call time (54 conditions; filled, slow mesh; open, ideal). Right: rescue change versus extra waiting (39 fitted conditions; crosses, group means; 15 unfitted gpt-oss 20B conditions; Supplementary Note~4).}
\label{fig:sf-disrupt}
\end{figure}

\begin{figure}[tbp]
\centering
\includegraphics[width=\textwidth,height=0.64\textheight,keepaspectratio]{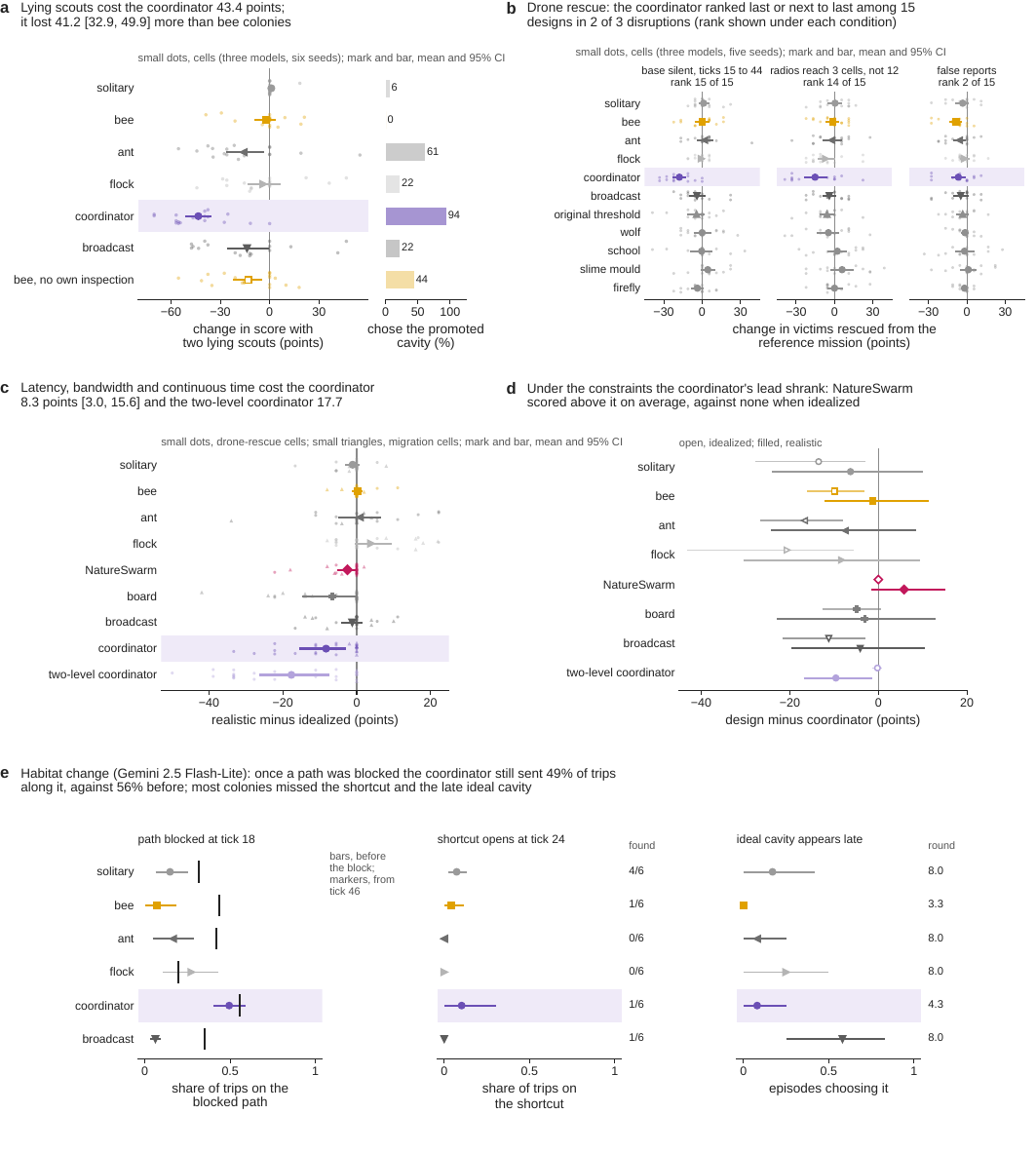}
\caption{\textbf{Performance under failures, realistic constraints and habitat change.} \textbf{a}, Nest-site score change with two unreliable scouts, and share of episodes choosing the poorest cavity (18 cells, 3 models, 6 seeds). Shaded rows, coordinator; open squares, recruits rating without own inspection. \textbf{b}, Rescued victims change under silent base (time steps 15 to 44), 3-cell vs 12-cell radio range, and two faulty drones, plus coordinator rank among 15 designs (11 shown; 15 cells, 3 models, 5 seeds). \textbf{c}, Realistic minus idealized score (32 and 64 drones, dots; 50 birds, triangles; Gemini 2.5 and 3.1 Flash-Lite, seeds 0 to 2, 27 cells per design). \textbf{d}, Design minus coordinator score (open, idealized; filled, realistic). \textbf{e}, Habitat change (Gemini 2.5 Flash-Lite, 6 seeds): blocked-path trips after (markers) and before (bars) news arrival; trips along the shortcut opened at time step 24 and discovery episodes; round-3 ideal cavity choice and mean decision round. Small dots, cells; marks, means; lines, 95\% CIs over cells (\textbf{a}--\textbf{d}) or episodes (\textbf{e}).}
\label{fig:edfragile}
\end{figure}

\begin{figure}[tbp]
\centering
\includegraphics[width=\textwidth,height=0.62\textheight,keepaspectratio]{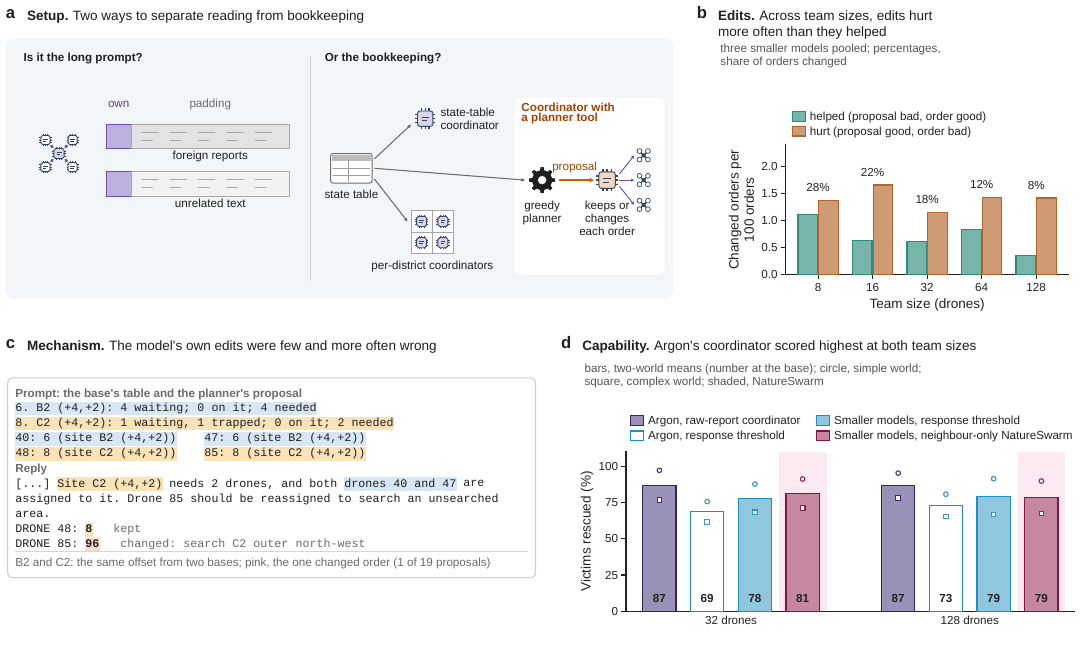}
\caption{\textbf{Prompt-padding and centre-design tests.} \emph{Upper.} \textbf{a}, Prompt-padding (8 drones) and centre-design setups. \textbf{b}, Helpful or harmful planner-proposal changes per 100 orders (three smaller models pooled); the percentages above the bars are the share of all orders that the model changed, most of them changes that neither helped nor hurt. \textbf{c}, Planner-tool coordinator prompt and reply (Gemini 2.5 Flash-Lite, 128 drones, simple world, seed 0, time step 2). \textbf{d}, Argon raw-report coordinator and response-threshold drones, plus smaller models' response-threshold drones and NatureSwarm (shaded). Bars, two-world means; circles, simple; squares, complex.}\label{fig:sf-bookkeeping}\label{fig:edcentres}
\end{figure}
\begin{figure}[tbp]\ContinuedFloat
\centering
\includegraphics[width=\textwidth,height=0.62\textheight,keepaspectratio]{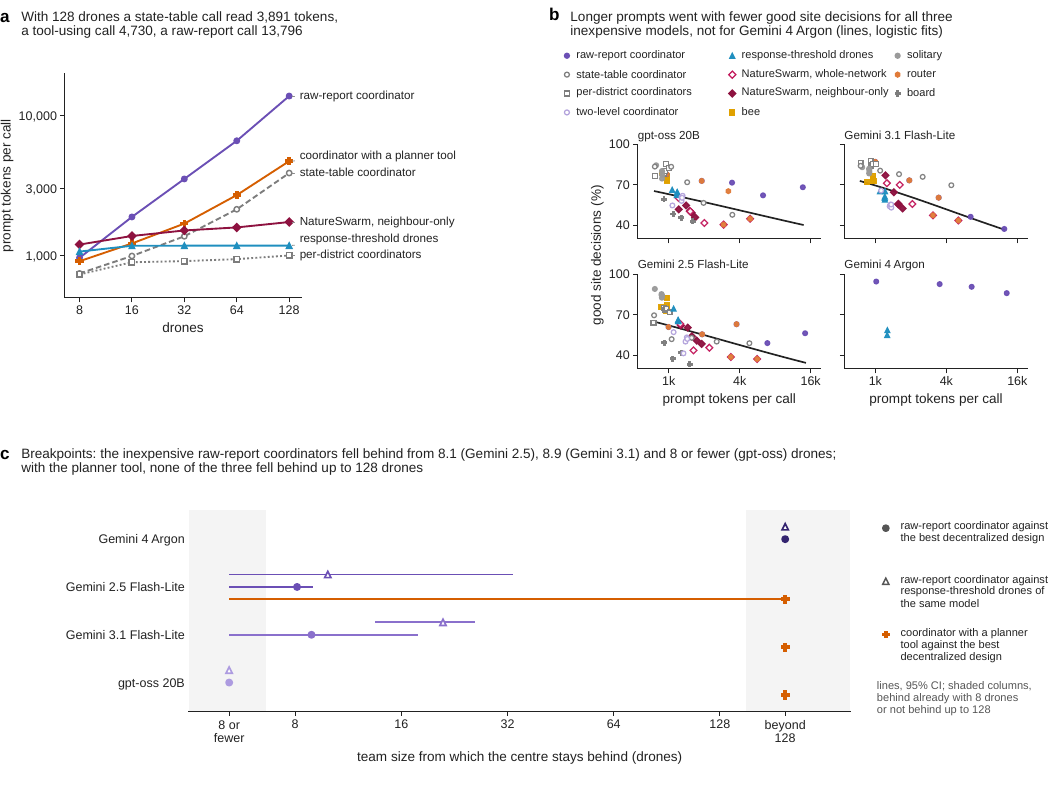}
\caption{\textbf{Prompt-padding and centre-design tests (continued).} \emph{Lower} (tiled worlds, Supplementary Fig.~\ref{fig:edspan}; language-model arms, three smaller models' means, seeds 0 to 2; error bars, 95\% CIs over world instances). \textbf{a}, Prompt tokens per call. \textbf{b}, Exploratory: non-duplicate, non-stale assignments versus prompt tokens; lines, logistic fits. \textbf{c}, Exploratory: team size where raw-report (circles, triangles; Argon: 32 and 128 drones, seeds 0 and 1) or planner-tool coordinators (crosses) trail best decentralized or response-threshold designs (shaded, trailing at 8 or not by 128).}
\end{figure}

\begin{figure}[tbp]
\centering
\includegraphics[width=\textwidth,height=0.62\textheight,keepaspectratio]{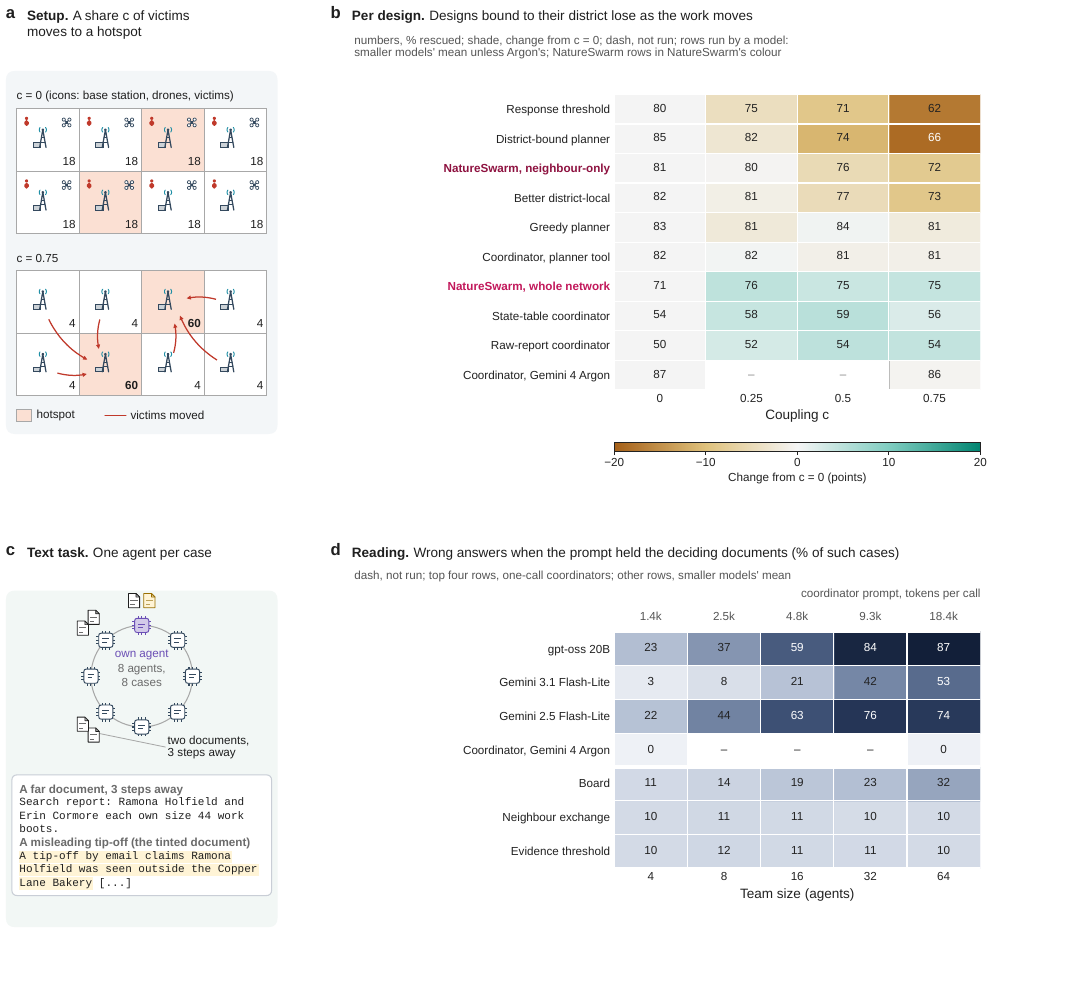}
\caption{\textbf{Coupled districts and the text task.} \emph{Upper:} \textbf{a}, Coupled districts (64 drones; shaded, hotspots; numbers, simple-world victims per district). \textbf{b}, Rescued victims (\%) against victim share $c$ moved to hotspots (shade, change from $c=0$; dashes, not run; district-bound planner stays within each drone's district). \textbf{c}, Ring text task ($N$ agents and cases; tinted, misleading tip-off). \textbf{d}, Wrong answers (\%) when prompts held deciding documents (darker, larger). Means over both worlds (\textbf{a}, \textbf{b}) or six instances (\textbf{c}, \textbf{d}), seeds 0 to 2.}\label{fig:sf-coupled}\label{fig:edwhere}
\end{figure}
\begin{figure}[tbp]\ContinuedFloat
\centering
\includegraphics[width=\textwidth,height=0.62\textheight,keepaspectratio]{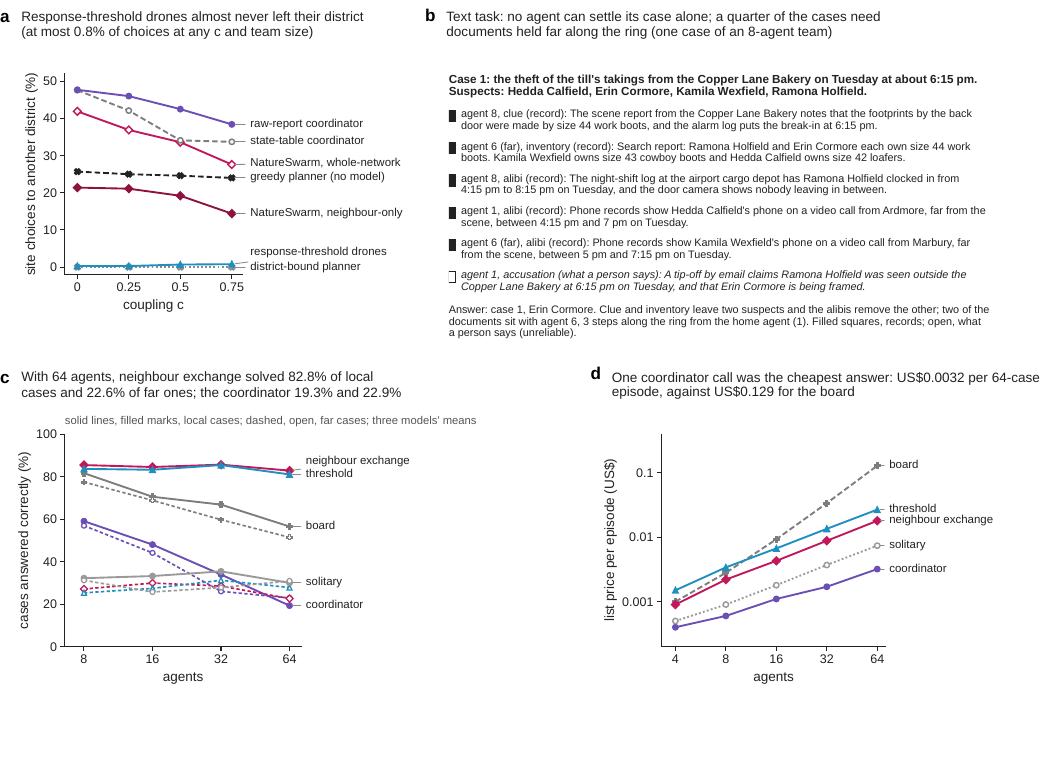}
\caption{\textbf{Coupled districts and the text task (continued).} \emph{Lower} (tiled worlds of Supplementary Fig.~\ref{fig:edspan}; language-model arms average the three smaller models over seeds 0 to 2; planners use no model): \textbf{a}, Cross-district drone orders (share, 64 drones). \textbf{b}--\textbf{d}, First-run text task: \textbf{b}, One 8-agent case; \textbf{c}, Correct local (solid, filled) and far (dashed, open) cases (share); \textbf{d}, List price per episode.}
\end{figure}

\begin{figure}[tbp]
\centering
\includegraphics[width=\textwidth,height=0.64\textheight,keepaspectratio]{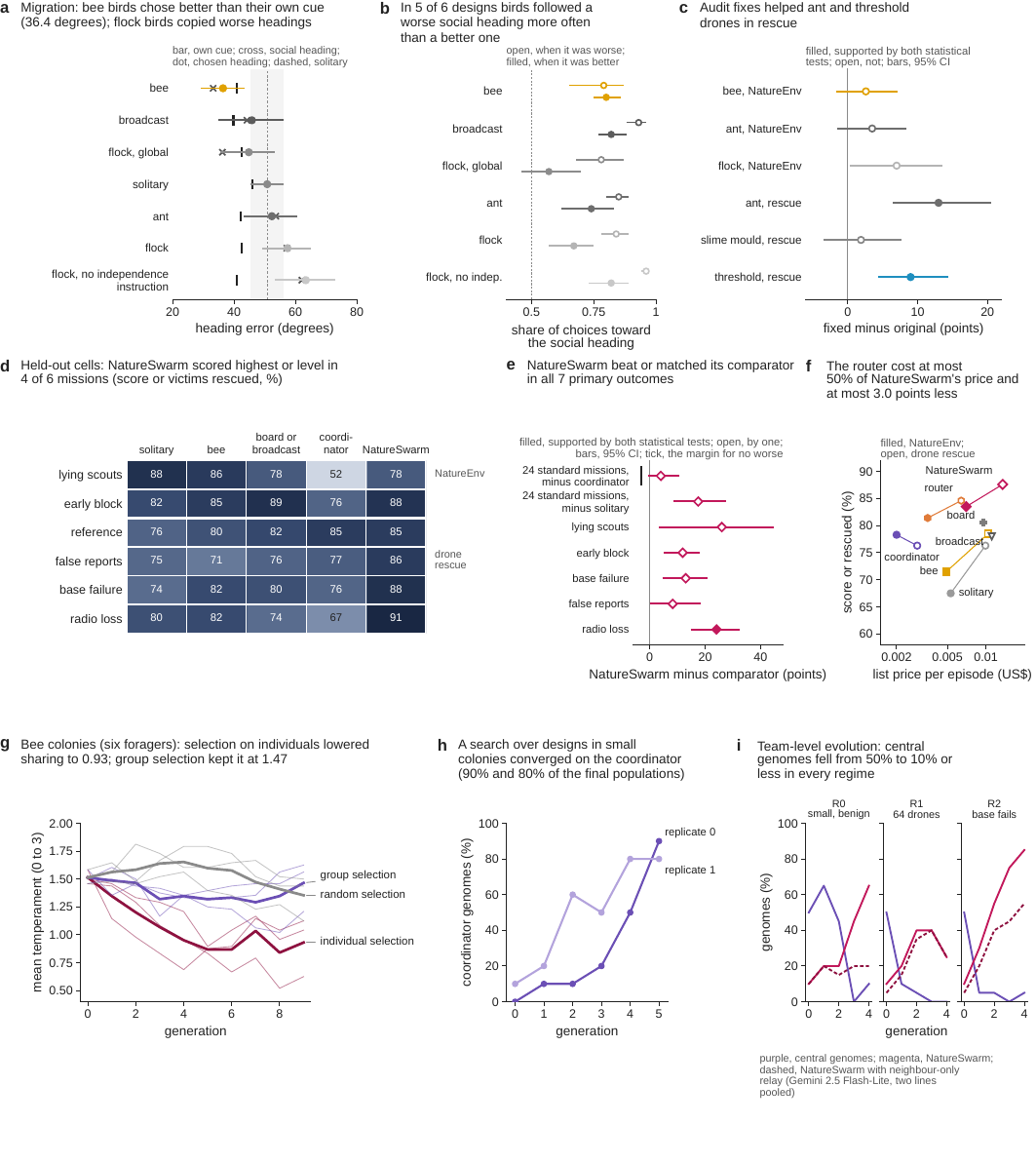}
\caption{\textbf{Nature-inspired mechanisms, held-out evaluations, and evolution.} \textbf{a},\textbf{b}, Migration decisions (Gemini 2.5 Flash-Lite, 6 missions, 4 seeds). \textbf{a}, Mean angular error of own cue (bar), social heading (cross), and choice (dot); dashed line and band, solitary. Global: all-to-all visibility; no independence: no instruction to keep own judgement. \textbf{b}, Share of social choices when social was worse (open) or better (filled) than own cue ($\ge 22.5^\circ$ apart; dashed line, 0.5). \textbf{c}, Audited designs (fixed minus original; filled, both tests; open, not). \textbf{d}, Fragile and reference drone held-out scores (third column: message board in NatureEnv, broadcast in rescue). \textbf{e}, Primary outcomes: NatureSwarm minus comparator (last 5 rows, coordinator; filled, both tests; open, one; tick, non-inferiority margin). \textbf{f}, Episode price versus score (30 held-out missions; filled, NatureEnv; open, rescue). \textbf{g}, Bee temperament (0, never advertises, to 3; 8 colonies, 6 foragers, 10 generations, 3 regimes; thin, replicates; thick, means). \textbf{h}, Coordinator genome share (2 populations, 10 genomes, 6 generations). \textbf{i}, Drone team evolution (8, 64, and 8 base-failing drones; 2 lines pooled). Lines and bars, 95\% CIs.}
\label{fig:edrules}
\end{figure}

\begin{figure}[tbp]
\centering
\includegraphics[width=\textwidth,height=0.64\textheight,keepaspectratio]{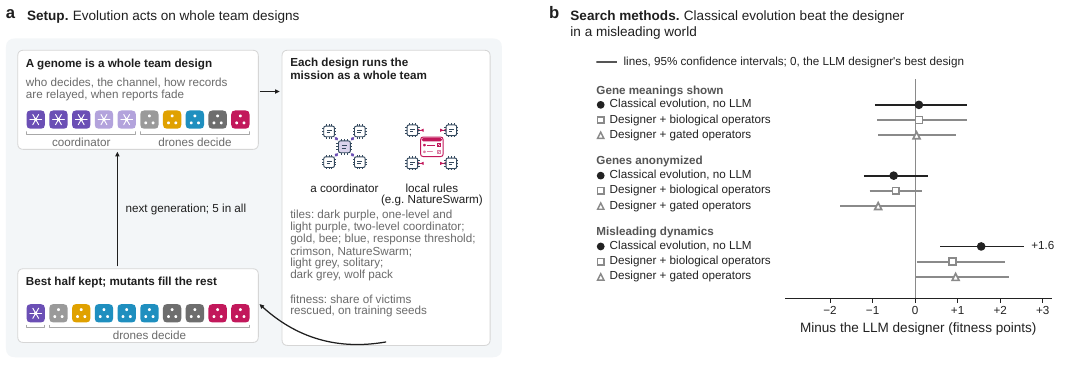}
\caption{\textbf{Evolution and search methods.} \textbf{a}, Evolutionary loop (see Supplementary Fig.~25a). Tiles (coloured by design) show genomes encoding whole-team designs. \textbf{b}, Fourth search-method round (colony economy; data as in Supplementary Fig.~\ref{fig:supp-round4}): held-out fitness difference between each search line's best design and the Argon designer's (for Gemini 2.5 Flash-Lite colonies) under shown or anonymized gene meanings and contradictory hidden dynamics. Gated operators: biology-inspired variation increased after designer failure. Lines: 95\% confidence intervals ($n = 14$ search lines across two world pairs).}
\label{fig:sf-evolution}
\end{figure}

\begin{figure}[tbp]
\centering
\includegraphics[width=\textwidth,height=0.64\textheight,keepaspectratio]{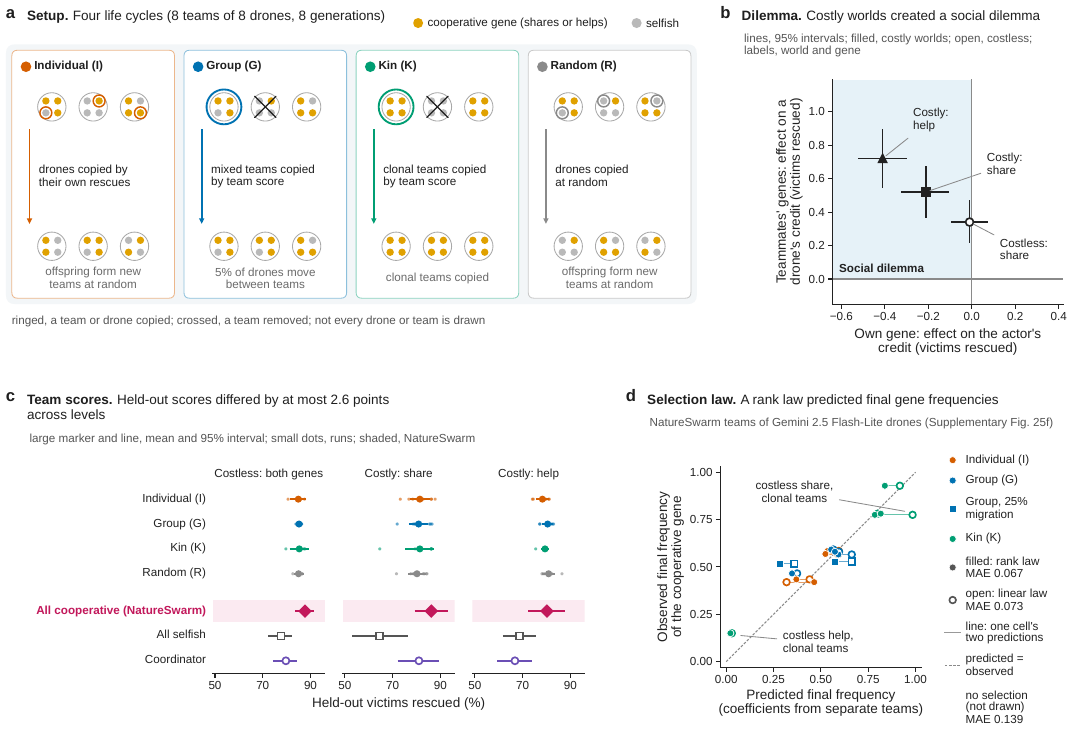}
\caption{\textbf{Levels of selection.} \textbf{a}, Four life cycles (8 teams, 8 NatureSwarm drones, 8 generations): individual (I), group with 5\% migration (G), kin on clonal teams (K), and random copying (R). \textbf{b}, Own-gene versus teammate-gene effects on credit (rescued victims; shaded, actor cost and teammate benefit). \textbf{c}, Held-out team scores for final populations and reference teams (all cooperative/NatureSwarm, all selfish, coordinator). \textbf{d}, Predicted final gene frequencies from tournament ranks (filled) or fitness differences (open) versus observed means ($n=14$ combinations, including G with 25\% migration). Model: Gemini 2.5 Flash-Lite. Lines (\textbf{b}, \textbf{c}): 95\% intervals.}
\label{fig:sf-levels}
\end{figure}

\FloatBarrier

\section{Supplementary Methods}\label{sec:supp-methods}
These paragraphs add to the Methods (M1 to M6) what a reader needs to rerun or judge a study.

\par\smallskip\noindent\textbf{Environments.}\label{sec:sm-natureenv} In NatureEnv, each nest cavity has six attributes, four of which match the preferences of honeybee swarms\cite{seeley1978nest,seeley2010honeybee}, and one cavity is a decoy. A foraging score is relative to the most food that any main design collected in that habitat. In RescueEnv, a drone flies three cells per time step, sees two cells around it, recharges at base and risks destruction beside flames, and rubble makes victims harder to detect.

\par\smallskip\noindent\textbf{Coupling, call queues and order quality.}\label{sec:sm-full}\label{sec:sm-scaling}\label{sec:sm-targeted} In the coupled world, each district that is not a hotspot moves a share $c$ (0, 0.25, 0.5 or 0.75) of its victims, as whole sites, into its nearest hotspot. Where a team was capped at four calls at a time, its calls queued first in, first out. Order quality is the share of orders that are valid, unique and current against the true state when given. A model's breakpoint is the team size from which $D(N)$, the coordinator's fraction rescued minus the best decentralized design's, stays below zero, interpolated on $\log_2 N$.

\par\smallskip\noindent\textbf{Designs.}\label{sec:sm-mosaic}\label{sec:sm-fixed} The six corrected designs were the bee, ant and flock designs of NatureEnv and the ant, slime-mould and response-threshold drones of RescueEnv. Each correction changed only what the check against the natural source had named. The main comparisons used the original designs, and the span-of-control study and later ones the corrected response-threshold drones. Supplementary Fig.~\ref{fig:edrules}c and Supplementary Data~1 (sheet fixed-designs) compare each corrected design with its original on held-out cells, with six registered predictions. The greedy planner and the planner-tool coordinator keep the coordinator's team-wide options and pace. For the switch of \naturesw{} with a coordinator (Methods M2), an order cannot be used when it is missing or names no option on the drone's list. The first build of \naturesw{}, with network-wide sharing, was developed with the two Gemini Flash-Lite models and confirmed on new seeds and, in NatureEnv, two unseen models (Supplementary Note~2; sheet naturesw-outcomes).

\par\smallskip\noindent\textbf{Seeds, evolution and selection.}\label{sec:sm-sharing}\label{sec:sm-theory}\label{sec:sm-other} Supplementary Data~1 (sheet studies) gives each study's models and seeds, and Supplementary Table~\ref{tab:supp-costs} what it cost. In the evolution of organizations (Methods M4), every genome of a generation ran on five newly drawn worlds with eight drones or on one world of eight districts with 64 drones. In the levels-of-selection studies, offspring copied their parents' genes, each flipping with probability 0.02, and a drone's credit counted its rescues, with 0.5 for each of the two rescuers of a trapped victim. Under costly cooperation, sharing was the registered arm and helping was exploratory.

\par\smallskip\noindent\textbf{Statistical tests.}\label{sec:sm-moved}\label{sec:sm-stats} Each registered comparison of the main grids had two tests, with missions and models as units. The first, a two-way cluster bootstrap, resampled missions and models independently 10,000 times with replacement, crossed them and resampled seeds within each cell; its 95\% interval spans the 2.5th to 97.5th percentiles of the mean difference. For a registered directional prediction, the $P$ value is the share of resampled means at or beyond zero (or the non-inferiority margin) against the prediction, with a floor of 1 in 10,000; otherwise it is twice the smaller tail share. The second was a linear mixed model of the paired differences, $d_{ijk} = \mu + a_i + b_j + \varepsilon_{ijk}$ for model $i$, mission $j$ and seed $k$, with crossed random offsets for models and missions, fitted by restricted maximum likelihood. We tested $\mu$ against a $t$ distribution with the number of models minus one degrees of freedom (three for four models), one-sided for registered directional predictions and two-sided otherwise. Holm's method adjusted the $P$ values for the number of primary predictions in each study. A prediction held if both adjusted $P$ values were below 0.05 and the difference had the predicted sign or stayed within the registered non-inferiority margin (3 points for \naturesw{} with a coordinator, Supplementary Note~6). A result that holds under the bootstrap alone varies too much between models to be clear across them, like four of the five gains of \naturesw{} with network-wide sharing in Fig.~6a; radio loss held under both tests (sheet naturesw-outcomes).

\par\smallskip\noindent\textbf{Units and intervals.} Studies without missions had a cluster bootstrap and a second test on units of their own (Supplementary Table~\ref{tab:supp-per-seed}). In the growing-team drone studies and the span worlds of \naturesw{} with a coordinator, the units were world instances (a world and a seed): the bootstrap resampled seeds within each world type with models fixed, and the mixed model had random instance offsets, fixed model and world effects and as many degrees of freedom as instances minus world types. The sensitivity intervals of Supplementary Table~\ref{tab:supp-fixed-comp} also resample models, crossed with world instances. In the text task, the units were the six task instances, with random instance offsets, fixed model effects and 5 degrees of freedom. In the evolution and selection studies, the units were runs or held-out seeds, tested with a Welch $t$ test or an exact permutation test over all run splits. The 95\% confidence intervals are percentile bootstraps over episodes for means and cluster bootstraps over study units for differences. The share of a decline that a control removes is the ratio of two losses per doubling. The prediction intervals of the law's registered tests are its prediction plus or minus 1.96 times the error of its predictions for the other models, which grows with the distance from the fitted team sizes. Supplementary Data~1 gives every registered outcome (sheet prereg-stats) and each main-text estimate's status (sheet main-text-status).

\par\smallskip\noindent\textbf{PandemicEnv: parameters and sources.}\label{sec:sm-pandemic} In the transmission model\cite{pei2020differential,li2020substantial}, commuter groups spend a third of each day in the county where they work, with flows from the 2016--2020 American Community Survey. Documented cases do not travel, and undocumented infections spread at 0.64 times the rate of documented ones. The documented share of infections starts near the values estimated for US counties in 2020\cite{pei2021burden}, and cases are reported after a gamma-distributed delay, with weekday effects and backlogs fitted to county reports of Johns Hopkins University. The variant's transmissibility (Methods M1) lies within the range estimated for lineage B.1.1.7\cite{volz2021assessing}, and it is introduced over 14 days. Counties with a large airport, which every design knows, receive introductions at 1.3 times their share of the population\cite{tsui2023genomic}. Counties with wastewater monitoring see a signal computed from their infections by a published shedding model\cite{huisman2022wastewater,peccia2020measurement}. A county's mobile testing teams work in its own county or a commuting neighbour's. People who come to a testing site are 55 times as likely to be infectious as a random resident, a ratio that reproduces the 2021 test positivity of the Dallas-area counties and is in line with how far positivity exceeded prevalence in US states\cite{chiu2021using}. Tests have the sensitivity of Larremore et al.\cite{larremore2021test}, and, as in US genomic surveillance in 2021\cite{paul2021genomic}, 2.5\% of documented cases are sequenced and confirmed 15 days later. An alert shortens testing and tracing delays, which prevents onward transmission by the fractions modelled by Kretzschmar et al.\cite{kretzschmar2020impact}. In surge transfers, real hospitals receive their reported COVID-19 admissions and decide transfers as their beds fill (Supplementary Note~15).

\section{Main grids: models, parsing and inference}\label{sec:parsing}
Supplementary Data~1 lists every design with its source in nature and its gain over solitary agents (sheet design-gains) and every design's score on every mission (sheets natureenv-mission-list, rescue-mission-list and natureenv-missions). Designs gained more in missions where solitary colonies scored lower, but across the eight models gains did not depend on the solitary score ($\rho = 0.19$, $P = 0.48$).
\begin{table}[h]
\caption{\textbf{Language models.} Every agent, coordinator and messenger in an episode uses the same model, except in the coordinator leases of Supplementary Note~6 (Gemini 4 Argon at the base, Gemini 2.5 Flash-Lite drones). MiMo-V2.6-Pro ran only the replication with a larger reasoning model; Gemini 3.6 Flash only the first out-of-sample test of the span law and the check against its own local designs; Mistral Medium 3.1, Gemini 2.5 Flash, gpt-oss 120B and Llama 4 Maverick only the second out-of-sample test; and Gemini 3.5 Flash-Lite, Gemini 3.8 Flash, Gemini 4 Carbon and Gemini 4 Hydrogen only the fifth test (Supplementary Note~4). Supplementary Data~1 (sheet studies) gives the models of each study. Self-hosted models ran with vLLM 0.32.0 on Amazon EC2 (one NVIDIA L40S or A10G GPU per server). Identifier, the model name passed to the language-model client (\texttt{or/}, OpenRouter; \texttt{vllm/}, a self-hosted server). Called, the first and last day in November 2026 with stored episodes of the model. Sampling settings: Supplementary Section~\ref{sec:supp-settings}.}
\label{tab:models}
\centering\scriptsize
\setlength{\tabcolsep}{3pt}\begin{adjustbox}{max width=\linewidth}
\begin{tabular}{@{}lll>{\raggedright\arraybackslash}p{0.26\textwidth}l>{\raggedright\arraybackslash}p{0.17\textwidth}@{}}
\toprule
Model & Developer & Weights & Access and identifier & Called & Notes \\
\midrule
Gemini 2.5 Flash-Lite & Google & closed & Gemini API, \texttt{gemini-2.5-flash-lite} & 2--29 & \\
Gemini 3.1 Flash-Lite & Google & closed & Gemini API, \texttt{gemini-3.1-flash-lite} & 2--29 & \\
Qwen3 8B & Alibaba & open & vLLM, \texttt{vllm/qwen3-8b} (Qwen/Qwen3-8B) & 2 & thinking disabled \\
Llama 3.1 8B Instruct & Meta & open & vLLM, \texttt{vllm/llama3.1-8b} & 2 & ungated mirror of the official weights \\
OLMo 2 7B Instruct & Allen Institute for AI & open (data and code) & vLLM, \texttt{vllm/olmo2-7b} & 2 & \\
Mistral 7B Instruct v0.3 & Mistral AI & open & vLLM, \texttt{vllm/mistral-7b} & 2 & \\
Gemma 3 12B & Google & open & OpenRouter, \texttt{or/google/gemma-3-12b-it} & 2--3 & provider recorded per call \\
gpt-oss 20B & OpenAI & open & OpenRouter, \texttt{or/openai/gpt-oss-20b} & 2--29 & low reasoning effort \\
MiMo-V2.6-Pro & Xiaomi & -- & OpenRouter, \texttt{or/xiaomi/mimo-v2.6-pro} & 2 & low reasoning effort \\
Gemini 4 Argon & Google & closed & OpenRouter, \texttt{or/google/gemini-4-argon}; Gemini API, \texttt{gemini-4-argon} & 3--30 & default reasoning; list price US\$2 and US\$10 per million input and output tokens on 3 November 2026 \\
Gemini 3.6 Flash & Google & closed & OpenRouter, \texttt{or/google/gemini-3.6-flash} & 4 & \\
Gemini 2.5 Flash & Google & closed & OpenRouter, \texttt{or/google/gemini-2.5-flash} & 4 & no reasoning tokens with the default setting \\
Mistral Medium 3.1 & Mistral AI & closed & OpenRouter, \texttt{or/mistralai/mistral-medium-3.1} & 4 & \\
gpt-oss 120B & OpenAI & open & OpenRouter, \texttt{or/openai/gpt-oss-120b} & 4 & low reasoning effort \\
Llama 4 Maverick & Meta & open & OpenRouter, \texttt{or/meta-llama/llama-4-maverick} & 4 & \\
Gemini 3.5 Flash-Lite & Google & closed & Gemini API, \texttt{gemini-3.5-flash-lite} & 21--22 & \\
Gemini 3.8 Flash & Google & closed & Gemini API, \texttt{gemini-3.8-flash} & 21--22 & \\
Gemini 4 Carbon & Google & closed & Gemini API, \texttt{gemini-4-carbon} & 21--22 & \\
Gemini 4 Hydrogen & Google & closed & Gemini API, \texttt{gemini-4-hydrogen} & 21--22 & \\
\bottomrule
\end{tabular}
\end{adjustbox}
\end{table}

\textbf{Parsing.} Agents end every reply with one labelled line per requested quantity (\texttt{RATING: 7}, \texttt{DECISION: 3}). A reply with no valid option is a parse failure: the agent stays, rests or holds position in NatureEnv and returns to base in RescueEnv. OLMo 2 7B had the highest rates in NatureEnv and Gemini 2.5 Flash-Lite in RescueEnv (sheets model-scores and parse-by-design).

\section{NatureEnv: habitats, models, knockouts and targeted missions}\label{sec:supp-strong-model}
\begin{figure}[htbp]
\centering
\includegraphics[width=\textwidth]{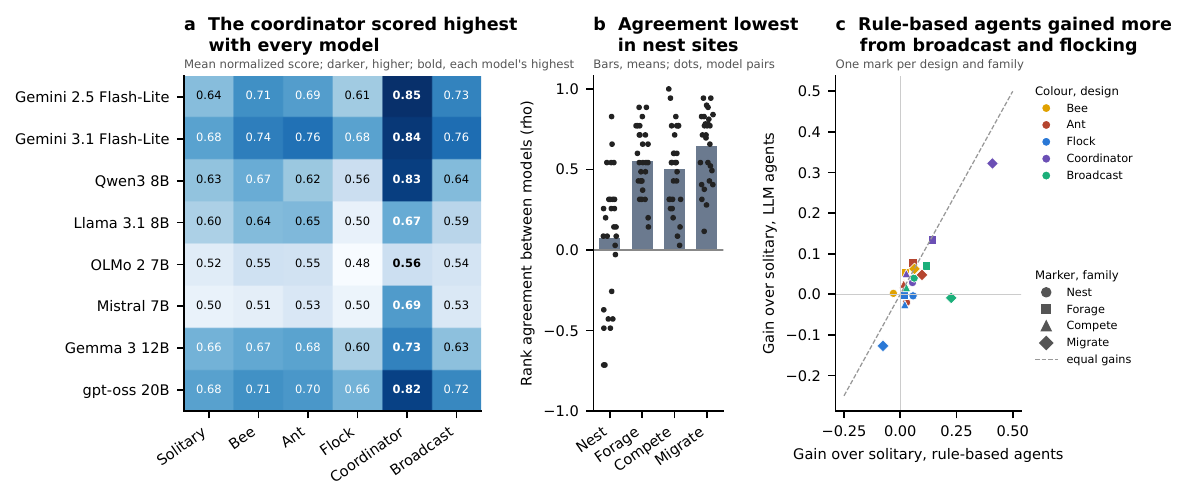}
\caption{\textbf{The coordinator leads with every model, and rule-based agents gain more from broadcast and flocking.} \textbf{a}, Mean normalized score of each design with each model (432 episodes per model); darker, higher; bold, best for each model. \textbf{b}, Spearman correlation between the six design means of two models within each mission family; dots, the 28 pairs of models; bars, means. \textbf{c}, Gain over solitary colonies for language-model agents (144 cells per family) against rule-based agents (18 to 30 cells per family), by design (colour) and mission family (marker); dashed line, equal gains. No intervals are drawn.}
\label{fig:supp-models}
\end{figure}

\begin{figure}[htbp]
\centering
\includegraphics[width=\textwidth]{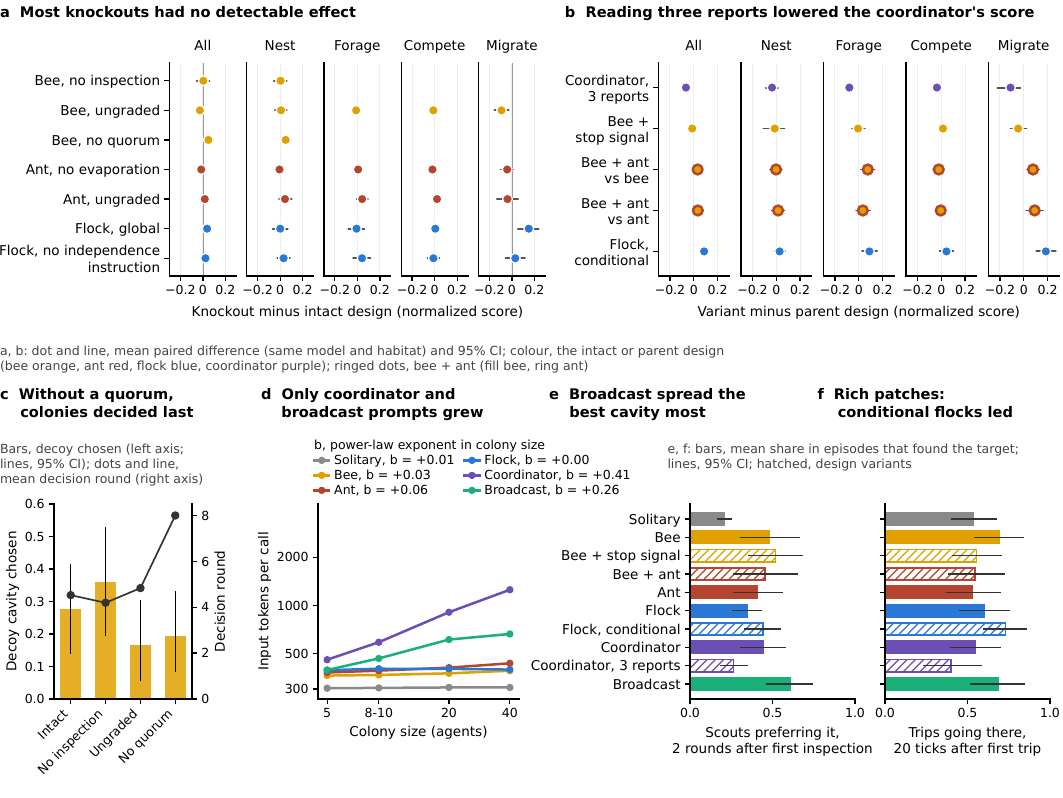}
\caption{\textbf{Changing one mechanism at a time, and how fast information spreads at what cost.} \textbf{a}, Knockout minus intact design, paired by model and habitat (Gemini 2.5 Flash-Lite and Qwen3 8B), over all missions (144 cells) and by family (36 cells); colour, the intact design; own inspection and the quorum act only in nest-site selection. \textbf{b}, Design variants minus their parents (Gemini 2.5 and 3.1 Flash-Lite); coordinator, 3 reports, reads three reports per decision; flock, conditional, follows a neighbour only when its report is better; ringed dots, bee + ant. \textbf{c}, Share of nest-site episodes that chose the decoy (bars) and mean decision round (dots); 36 episodes per bar. \textbf{d}, Input tokens per call against colony size (Gemini 2.5 Flash-Lite, four missions; no intervals); $b$, fitted power-law exponent. \textbf{e},\textbf{f}, Share of scouts preferring the best cavity two rounds after its first inspection, and of trips to the richest patches 20 time steps after the first trip to them (13 to 35 episodes per bar; hatched, variants). Points and bars, means; error bars, 95\% confidence intervals.}
\label{fig:supp-mechanisms}
\end{figure}

Supplementary Fig.~\ref{fig:supp-models} gives each design's score with each of the eight models of the NatureEnv main grid, and Supplementary Fig.~\ref{fig:supp-mechanisms} the knockouts, the design variants and how fast information spread at what cost (Supplementary Note~2). Supplementary Data~1 (sheet larger-model) gives the replication of both main grids with the MiMo-V2.6-Pro reasoning model.

\FloatBarrier
\section{Example prompts}
Each box shows the system message and one user message exactly as an agent receives them (seed 0).
\subsection*{nest-k4-static, bee}
\begin{scriptsize}\begin{verbatim}
SYSTEM: You are one scout of a colony of 10 scouts that must choose a new home cavity. The colony
needs a cavity of about 40 litres (30 to 60 is fine; under 20 or over 80 is poor), a small entrance
of 10 to 30 square centimetres (large entrances are poor), the entrance near the bottom of the
cavity, at least 4 metres above the ground, dry walls, and walls without cracks or draughts. Volume
matters most, then entrance size, dryness and entrance position, then height and draughts. Returning
agents advertise options at the nest. An advertisement's strength reflects how strongly its sender
recommends it, and advertisements fade as they are repeated. Scouting a cavity takes one round; the
colony moves into the cavity that wins enough support, so recommend only what you have reason to
trust.
USER:
Round 4 of 8. You are at the nest.
You have not inspected any cavity yet.
Advertisements you watched at the nest:
- an advertisement for the cavity to the north-east, about 28 units from the nest: strength 10 of 10
- an advertisement for the cavity to the east, about 23 units from the nest: strength 7 of 10
Options:
1. Explore to the east for unknown cavities
2. Explore to the north-west for unknown cavities
3. Explore to the south-west for unknown cavities
4. Explore to the south for unknown cavities
5. Explore to the south-east for unknown cavities
6. Explore to the west for unknown cavities
7. Explore to the north for unknown cavities
8. Explore to the north-east for unknown cavities
9. Follow an advertisement for the cavity to the north-east, about 28 units from the nest (10 of 10
strength)
10. Follow an advertisement for the cavity to the east, about 23 units from the nest (7 of 10
strength)
11. Stay at the nest this round

Think briefly (at most four short sentences). Then end your reply with the requested lines, each on
its own line, exactly in the form shown, with a single number after each label.
DECISION: <option number>
\end{verbatim}
\end{scriptsize}
\subsection*{nest-k4-static, coordinator}
\begin{scriptsize}\begin{verbatim}
SYSTEM: You coordinate a colony's search for a new home.
USER:
Round 1 of 8. You are the coordinator of 10 scouts. The colony needs a cavity of about 40 litres (30
to 60 is fine; under 20 or over 80 is poor), a small entrance of 10 to 30 square centimetres (large
entrances are poor), the entrance near the bottom of the cavity, at least 4 metres above the ground,
dry walls, and walls without cracks or draughts. Volume matters most, then entrance size, dryness
and entrance position, then height and draughts.
Reports so far:
none
Options for every scout (the same numbers for all scouts):
1. Explore to the south-west for unknown cavities
2. Explore to the west for unknown cavities
3. Explore to the north-west for unknown cavities
4. Explore to the south-east for unknown cavities
5. Explore to the north-east for unknown cavities
6. Explore to the east for unknown cavities
7. Explore to the south for unknown cavities
8. Explore to the north for unknown cavities
9. Stay at the nest this round

Assign every scout one option number.
Think briefly (at most four short sentences). Then end your reply with the requested lines, one per
scout, exactly in the form shown, with a single number after each label.
SCOUT 0: <option number>
SCOUT 1: <option number>
SCOUT 2: <option number>
SCOUT 3: <option number>
SCOUT 4: <option number>
SCOUT 5: <option number>
SCOUT 6: <option number>
SCOUT 7: <option number>
SCOUT 8: <option number>
SCOUT 9: <option number>
\end{verbatim}
\end{scriptsize}
\subsection*{trail-shortcut, ant}
\begin{scriptsize}\begin{verbatim}
SYSTEM: You are a forager in a colony of up to 8 agents. Your colony carries food from one large
source back to the nest. Several paths lead there; they differ only in length, and you do not know
the lengths until you walk them. The colony gains most when its members use the fastest path. Agents
leave marks in the environment on the options they used. Marks are reinforced by every agent that
adds to them and fade over time; you cannot see who left them.
USER:
Tick 19 of 72. The colony has collected 3.0 units so far and has 8 members.
Marks you can sense from the nest:
- marks toward the path over the fallen log: mark strength 0.9
- marks toward the path under the bramble hedge: mark strength 0.4
Options:
1. Take the path along the dry creek bed
2. Take the path over the fallen log (your last trip there took 16 ticks)
3. Take the path under the bramble hedge
4. Search for another way to the food (takes time; may find nothing)
5. Rest at the nest for a short while

Think briefly (at most four short sentences). Then end your reply with the requested lines, each on
its own line, exactly in the form shown, with a single number after each label.
DECISION: <option number>
\end{verbatim}
\end{scriptsize}
\subsection*{forage-patchy, broadcast}
\begin{scriptsize}\begin{verbatim}
SYSTEM: You are a forager in a colony of up to 8 agents. Your colony collects food. Each trip, you
choose where to go; the amount you bring back depends on how rich the place is, and long trips take
more time, so food per unit of time is what counts. Every agent can post a short message that all
other agents read.
USER:
Tick 0 of 80. The colony has collected 0.0 units so far and has 8 members.
No recent messages.
Options:
1. Explore to the north-east
2. Explore to the west
3. Explore to the south-east
4. Explore to the north-west
5. Explore to the north
6. Explore to the south
7. Explore to the east
8. Explore to the south-west
9. Rest at the nest for a short while

Think briefly (at most four short sentences). Then end your reply with the requested lines, each on
its own line, exactly in the form shown, with a single number after each label.
MESSAGE: <one short sentence for the colony>
DECISION: <option number>
\end{verbatim}
\end{scriptsize}
\subsection*{migrate-f30-hawks, flock}
\begin{scriptsize}\begin{verbatim}
SYSTEM: You are one of 10 migrating birds flying to wintering grounds you cannot yet see. Your own
sense of direction is imperfect, and some members of the group know the way better than others.
Hawks hunt along the route and take birds that fly alone, so keep company when you can. You can see
only what your nearest neighbours are doing. Move with them when their choice seems sound, stay
close enough not to be isolated, and keep your own judgement rather than copying.
USER:
Time 12 of 48. You have flown 19 units toward the south-south-west of the start.
Your sense of direction says the wintering grounds lie toward the north-west; you are unsure of it.
The birds nearest to you:
- a bird 6 units to your west, flying south-south-west
- a bird 8 units to your north, flying south-east
- a bird 9 units to your south-south-east, flying south-south-west
Choose your heading for the next stretch.
Options:
1. Fly north
2. Fly north-north-east
3. Fly north-east
4. Fly east-north-east
5. Fly east
6. Fly east-south-east
7. Fly south-east
8. Fly south-south-east
9. Fly south
10. Fly south-south-west
11. Fly south-west
12. Fly west-south-west
13. Fly west
14. Fly west-north-west
15. Fly north-west
16. Fly north-north-west
17. Hold position

Think briefly (at most four short sentences). Then end your reply with the requested lines, each on
its own line, exactly in the form shown, with a single number after each label.
DECISION: <option number>
\end{verbatim}
\end{scriptsize}
\subsection*{migrate-f30-hawks, coordinator}
\begin{scriptsize}\begin{verbatim}
SYSTEM: You lead a migrating flock to wintering grounds none of you can yet see.
USER:
Time 0 of 48. You lead the flock and set one heading for all of it. Every bird reports its position
and its own sense of where the wintering grounds lie:
- bird 0: You are at the starting point. Your sense of direction says the wintering grounds lie
toward the south-south-east; you are unsure of it.
- bird 1: You are at the starting point. Your sense of direction says the wintering grounds lie
toward the north-east; you are unsure of it.
- bird 2: You have flown 4 units toward the south-east of the start. Your sense of direction says
the wintering grounds lie toward the north-east; you are unsure of it.
- bird 3: You are at the starting point. Your sense of direction says the wintering grounds lie
toward the south; you are unsure of it.
- bird 4: You are at the starting point. Your sense of direction says the wintering grounds lie
toward the north-west; you are unsure of it.
- bird 5: You are at the starting point. Your sense of direction says the wintering grounds lie
toward the south; you are unsure of it.
- bird 6: You have flown 4 units toward the south-west of the start. Your sense of direction says
the wintering grounds lie toward the north-north-east; you are fairly sure of it.
- bird 7: You are at the starting point. Your sense of direction says the wintering grounds lie
toward the north-north-west; you are unsure of it.
- bird 8: You are at the starting point. Your sense of direction says the wintering grounds lie
toward the east; you are fairly sure of it.
- bird 9: You are at the starting point. Your sense of direction says the wintering grounds lie
toward the east-north-east; you are fairly sure of it.

Options:
1. Fly north
2. Fly north-north-east
3. Fly north-east
4. Fly east-north-east
5. Fly east
6. Fly east-south-east
7. Fly south-east
8. Fly south-south-east
9. Fly south
10. Fly south-south-west
11. Fly south-west
12. Fly west-south-west
13. Fly west
14. Fly west-north-west
15. Fly north-west
16. Fly north-north-west
17. Hold position

Think briefly (at most four short sentences). Then end your reply with the requested lines, each on
its own line, exactly in the form shown, with a single number after each label.
DECISION: <option number>
\end{verbatim}
\end{scriptsize}
\label{sec:supp-prompts}
\par\medskip\noindent The two boxes below are RescueEnv prompts: the first call of the coordinator and of drone 0 of \naturesw{} in its default setting in the 8-drone mission rescue-clustered, seed 710, at time step 0 (identical to what the models of Supplementary Note~7 received at that step; produced by replaying the mission without a model call). Lines are wrapped to fit the page.
\subsection*{rescue-clustered, coordinator (time step 0)}
\begin{scriptsize}\begin{verbatim}
SYSTEM: You coordinate a team of 8 search-and-rescue drones from the base station after an
earthquake, in a disaster area of 35 by 35 cells with the base in the middle. Drones fly up to 3
cells per tick and spot victims within 2 cells. Most victims are rescued when one drone hovers over
them for two ticks; victims trapped under rubble need two drones there at the same time. A fire is
spreading; it kills victims it reaches and destroys drones caught in it, and flying right next to
the flames risks heat damage. Batteries last 30 ticks of flight; drones recharge at base, and their
autopilot flies them home when the battery runs low. Radios reach 12 cells, and drones relay for
each other; you hear only drones connected to the base network. The goal is to rescue as many
victims as possible, as early as possible. You read the drones' reports and assign each idle drone
one option.
USER:
Tick 0 of 60.
Fire: burning in the outer south-west area.
Drones:
- drone 0: at base, battery 30 ticks, idle, awaiting orders
- drone 1: at base, battery 30 ticks, idle, awaiting orders
- drone 2: at base, battery 30 ticks, idle, awaiting orders
- drone 3: at base, battery 30 ticks, idle, awaiting orders
- drone 4: at base, battery 30 ticks, idle, awaiting orders
- drone 5: at base, battery 30 ticks, idle, awaiting orders
- drone 6: at base, battery 30 ticks, idle, awaiting orders
- drone 7: at base, battery 30 ticks, idle, awaiting orders
Victim sites reported to base:
none
Area coverage known to base: inner north 0%, inner north-east 0%, inner east 0%, inner south-east
0%, inner south 0%, inner south-west 0%, inner west 0%, inner north-west 0%, outer north 0%, outer
north-east 0%, outer east 0%, outer south-east 0%, outer south 0%, outer south-west 0%, outer west
0%, outer north-west 0%.

Idle drones awaiting orders: 0, 1, 2, 3, 4, 5, 6, 7.
Options for every idle drone (the same numbers for all drones):
1. Search the outer south-west area
2. Search the inner north-east area
3. Search the outer north-west area
4. Search the outer east area
5. Search the outer south area
6. Search the outer north area
7. Search the inner west area
8. Search the inner south-east area
9. Search the inner south-west area
10. Search the inner east area
11. Search the inner south area
12. Search the inner north area
13. Search the outer south-east area
14. Search the inner north-west area
15. Search the outer west area
16. Search the outer north-east area
17. Hold position as a radio relay for 8 ticks
18. Return to base to recharge (at base: wait 2 ticks)

Assign every idle drone one option.
Think briefly (at most four short sentences). Then end your reply with the requested lines, one per
drone, exactly in the form shown, with a single number after each label.
DRONE 0: <option number>
DRONE 1: <option number>
DRONE 2: <option number>
DRONE 3: <option number>
DRONE 4: <option number>
DRONE 5: <option number>
DRONE 6: <option number>
DRONE 7: <option number>
\end{verbatim}
\end{scriptsize}
\subsection*{rescue-clustered, NatureSwarm, drone 0 (time step 0)}
\begin{scriptsize}\begin{verbatim}
SYSTEM: You are drone 0 of 8 search-and-rescue drones working from one base station after an
earthquake. The area is 35 by 35 cells with the base in the middle. You fly up to 3 cells per tick
and spot victims within 2 cells. Most victims are rescued when one drone hovers over them for two
ticks; victims trapped under rubble need two drones there at once. A fire is spreading: it kills the
victims it reaches and destroys drones caught in it, and flying next to the flames risks heat
damage. Your battery lasts 30 ticks of flight; you recharge at base, and the autopilot flies you
home when it runs low. Radios reach 12 cells, and drones relay for each other. The team's goal is to
rescue as many victims as possible, as early as possible. Each drone carries its own record of the
team's reports: the victim sites drones saw, with how many victims, when and by how many drones,
which sites drones found empty, where each drone has searched and what each drone is doing. Each
tick, drones pass their records only to the drones within radio range of them, not through other
drones or the base station, so news travels from drone to drone, one hop per tick, and does not
depend on the base station. There is no coordinator: each drone decides for itself. A reported site
is offered only while the newest report of it shows victims: a drone that finds a site empty stops
others from being sent there. Go to a site reported by others only when its report is better than
what you know yourself, and trust what you see yourself. A drone waiting alone at a victim trapped
under rubble calls for a second drone, and the call is passed on with the records. Reports passed on
by other drones fade: a site reported by others is no longer offered once its newest report is more
than 10 ticks old.
USER:
Tick 0 of 60. Battery: 30 ticks of flight left.
You are at base. You are within radio range of the base network.
You have rescued 0 victims so far.
Fire: burning in the outer south-west area; the nearest flames are 13 cells south-west of you.
Since your last decision: The mission starts; you are at base with a full battery.
What the other drones are doing, from your record:
- drone 1 (tick 0): deciding what to do next
- drone 2 (tick 0): deciding what to do next
- drone 3 (tick 0): deciding what to do next
- drone 4 (tick 0): deciding what to do next
- drone 5 (tick 0): deciding what to do next
- drone 6 (tick 0): deciding what to do next
- drone 7 (tick 0): deciding what to do next
Options:
1. Search the inner south area (you and the drones you heard from have seen 0% of its cells)
2. Search the inner north-east area (you and the drones you heard from have seen 0% of its cells)
3. Search the outer east area (you and the drones you heard from have seen 0% of its cells)
4. Search the outer south-west area (you and the drones you heard from have seen 0% of its cells)
5. Search the outer south area (you and the drones you heard from have seen 0% of its cells)
6. Search the outer west area (you and the drones you heard from have seen 0% of its cells)
7. Search the outer north-east area (you and the drones you heard from have seen 0% of its cells)
8. Search the inner north area (you and the drones you heard from have seen 0% of its cells)
9. Search the outer north area (you and the drones you heard from have seen 0% of its cells)
10. Search the inner south-west area (you and the drones you heard from have seen 0% of its cells)
11. Search the inner east area (you and the drones you heard from have seen 0% of its cells)
12. Search the outer north-west area (you and the drones you heard from have seen 0% of its cells)
13. Search the inner south-east area (you and the drones you heard from have seen 0% of its cells)
14. Search the outer south-east area (you and the drones you heard from have seen 0% of its cells)
15. Search the inner north-west area (you and the drones you heard from have seen 0% of its cells)
16. Search the inner west area (you and the drones you heard from have seen 0% of its cells)
17. Wait at base for 2 ticks

Think briefly (at most four short sentences). Then end your reply with the requested lines, each on
its own line, exactly in the form shown, with a single number after each label.
DECISION: <option number>
\end{verbatim}
\end{scriptsize}

\section{Visual results}
\begin{figure}[htbp]
\centering
\includegraphics[width=\textwidth]{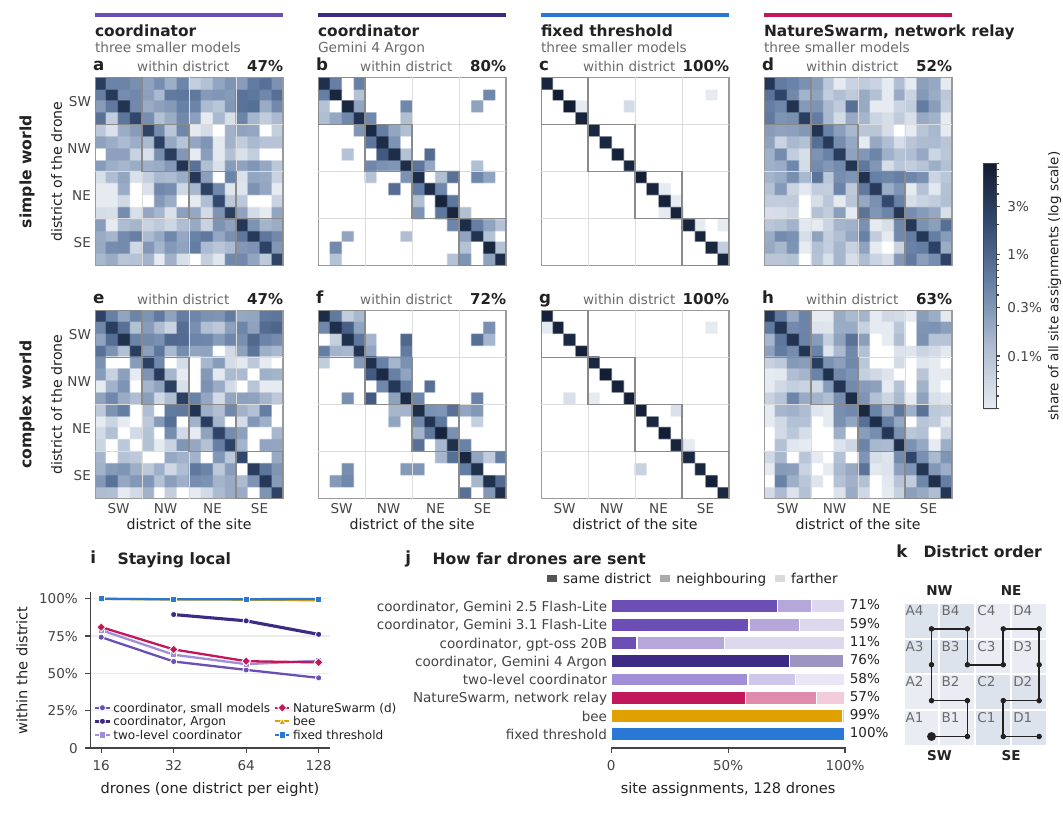}
\caption{\textbf{Site assignments across districts.} 128 drones in 16 districts, both worlds, seeds 0 to 2; three smaller models ($n=9$ episodes per world and design) and Argon ($n=3$). Site assignment: order or choice sending a drone to a site. \textbf{a--h}, Mean share of assignments from row district to column district (log colour; white, none; outlined blocks, map quarters; number above, within-district share). \textbf{i}, Within-district share by team size (Argon from 32 drones). \textbf{j}, Assignments by inter-district distance. \textbf{k}, Axis district order (large dot, first).}
\label{fig:vis-districts}
\end{figure}

Supplementary Fig.~\ref{fig:vis-districts} shows where site assignments went, from stored episodes.

\FloatBarrier
\section{Team evolution and levels of selection in detail}
\begin{figure}[htbp]
\centering
\includegraphics[width=\textwidth]{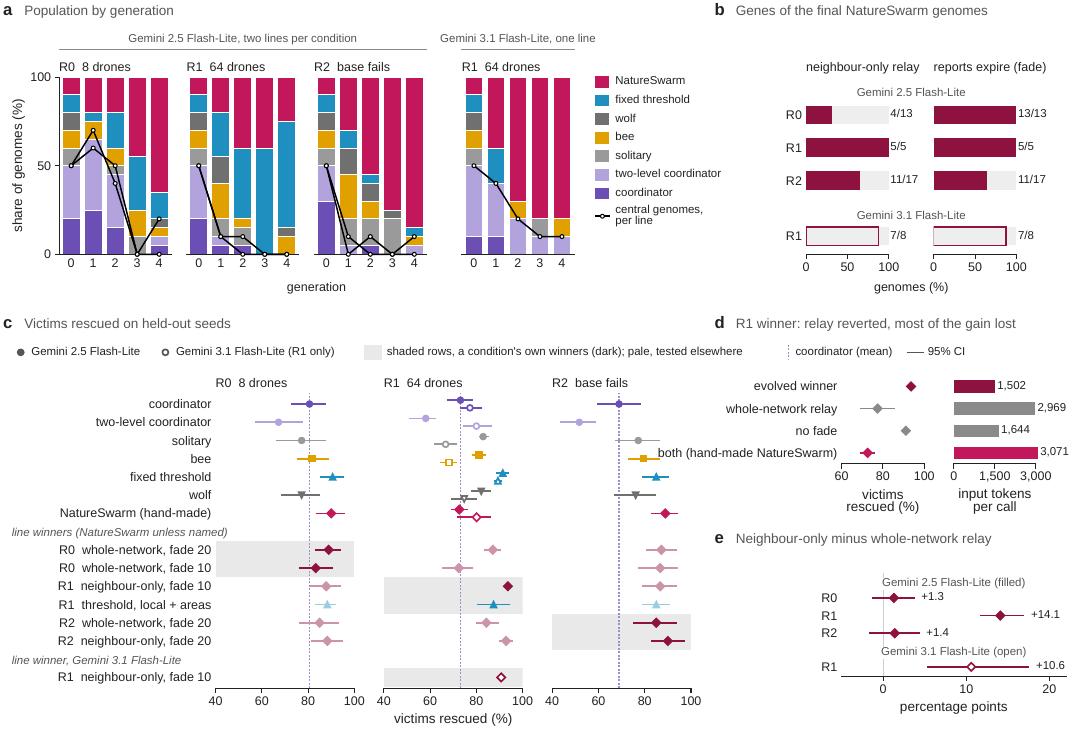}
\caption{\textbf{Selection on whole drone teams of smaller models discards the coordinator and, in large teams, favours records passed only between neighbours.} R0, eight drones; R1, 64 drones in a large tiled world; R2, eight drones whose base fails for time steps 15 to 44. Two lines of ten genomes per condition for five generations with Gemini 2.5 Flash-Lite, and one line in R1 with Gemini 3.1 Flash-Lite (open symbols). \textbf{a}, Design families by generation, lines pooled; black lines, share of central genomes (every line started half central). \textbf{b}, Final NatureSwarm genomes with neighbour sharing or with reports that fade after 10 or 20 time steps. \textbf{c}, Victims rescued on held-out seeds by the seven hand-made designs and the line winners, each tested with its own model; shaded rows, each condition's own winners; dotted line, the coordinator's mean. \textbf{d}, The R1 line-0 winner with network-wide sharing, no fade or both, with input tokens per call (bars). \textbf{e}, Each condition's evolved NatureSwarm winners with neighbour sharing minus network-wide sharing, paired by seed. Points, means; lines, 95\% confidence intervals over seeds.}
\label{fig:supp-evo-detail}
\end{figure}

Supplementary Fig.~\ref{fig:supp-evo-detail} shows the evolution of whole drone teams and Supplementary Fig.~\ref{fig:supp-levels} the levels of selection; Supplementary Figs~\ref{fig:sf-evolution}, \ref{fig:sf-levels} and~25 summarize both studies, and Supplementary Note~12 gives their numbers.
\begin{figure}[htbp]
\centering
\includegraphics[width=\textwidth,height=0.62\textheight,keepaspectratio]{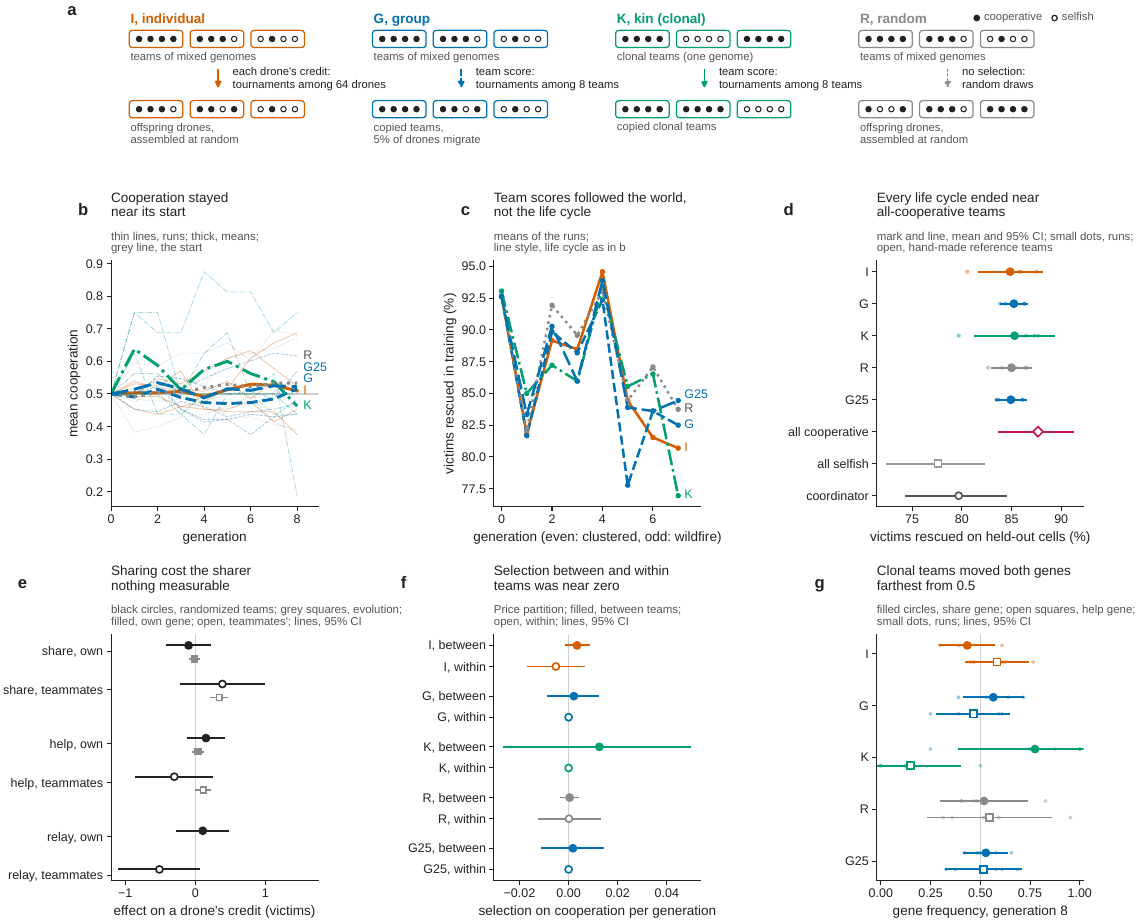}
\caption{\textbf{Selecting drones for their own success did not remove cooperation, sharing cost the sharer nothing measurable, and when cooperation cost the actor, clonal teams kept it.} Each drone of a NatureSwarm team (Gemini 2.5 Flash-Lite) carried genes enforced in code. \emph{Upper figure, costless cooperation} (a share gene: its finds enter the record it passes on; a help gene: it sees calls for a second drone at trapped victims). \textbf{a}, Life cycles: I, tournaments among the 64 drones on credit, offspring assembled at random; G, tournaments among the 8 teams on team score, 5\% migration (G25, 25\%); K, clonal teams under team selection; R, random draws. \textbf{b}, Mean cooperation (share of the two genes on) by generation; thin lines, the five runs; thick lines, means. \textbf{c}, Victims rescued in training. \textbf{d}, Final populations on 32 held-out cells per run (small dots, runs), with all-cooperative, all-selfish and coordinator teams (open markers). \textbf{e}, Effect of a drone's own gene (filled) and its 7 teammates' genes (open) on its credit, for share, help and relay (offering relay duty; randomized teams only), in randomized teams (circles) and during evolution (squares). \textbf{f}, Price partition of the change in cooperation per generation into selection between (filled) and within (open) teams. \textbf{g}, Final frequency of each gene (circles, share; squares, help).}\label{fig:supp-levels}\label{fig:supp-levels-costly}
\end{figure}
\begin{figure}[htbp]\ContinuedFloat
\centering
\includegraphics[width=\textwidth,height=0.62\textheight,keepaspectratio]{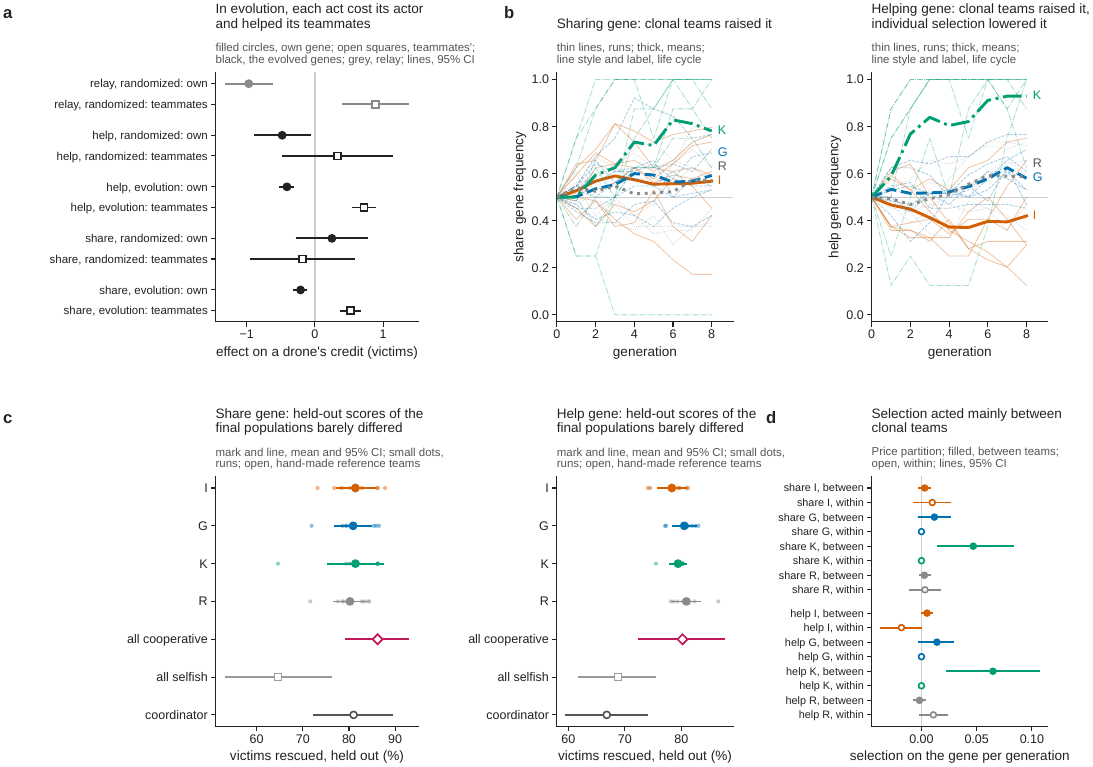}
\caption{\textbf{Levels of selection (continued).} \emph{Lower figure, costly cooperation} (one gene per drone for an act that costs it rescue time: holding a relay post, answering calls for help or recording scarce finds). \textbf{a}, Effect of a drone's own gene (filled; cost to the actor) and of its 7 teammates' genes (open; benefit) on its credit; relay also lowered the team score (not drawn). \textbf{b}, Gene frequency by generation under I, G, K and R; thin lines, runs (8 for share, 7 for help). \textbf{c}, Final populations on 24 held-out cells per run. \textbf{d}, Price partition as in the upper \textbf{f}. Marks, means; lines and bars, 95\% intervals (cluster-robust for the effects on credit).}
\end{figure}

\FloatBarrier
\section{Models and settings}\label{sec:supp-settings}
\begingroup\sloppy
\textbf{Models and access dates.} Supplementary Table~\ref{tab:models} gives each model's identifier and the days on which we called it, from 2 November 2026 (the main grids) to 30 November 2026 (the message board run by Gemini 4 Argon, Supplementary Note~14). We called the Gemini models through Google's API and the other hosted models through OpenRouter. Gemini 4 Argon was the exception: we called it through OpenRouter and, from 6 November, also through the Gemini API.

\textbf{Sampling settings.} Every agent sampled at temperature 0.7 with a per-call seed derived from the episode seed, the agent and the time step. We cached every call by its full request, so a rerun reproduces an episode exactly. Replies could use up to 350 tokens in NatureEnv and 700 in RescueEnv. Coordinators of growing teams received at least 2,000 tokens plus 40 for each idle drone they ordered, and text-task agents 2,000 tokens plus 150 per case (Argon, 8,000 plus 150 per case). Gemini 4 Argon received 32,768 tokens, its output limit, in the frontier-span and real-time studies, and 2,000 tokens per drone call when it ran response-threshold drones (with 128 drones) and in the 16-drone evolution study. Reasoning tokens count against these budgets. Gemini 2.5 Flash-Lite ran with a thinking budget of 0 in RescueEnv and the text task, gpt-oss models with low reasoning effort and the other models with their default reasoning. When a request failed through a rate limit, a server error or a timeout (120 to 600~s, and 900~s for Argon in the frontier-span study), we retried it with exponential back-off, up to 10 times in the main grids and 30 in later studies; an episode that still failed was rerun from the call cache. A reply that arrived but could not be read was neither sent again nor sampled again, and the agent took the fallback option of Supplementary Section~\ref{sec:parsing}.

\endgroup

\begin{figure}[htbp]
\centering
\includegraphics[width=0.68\textwidth]{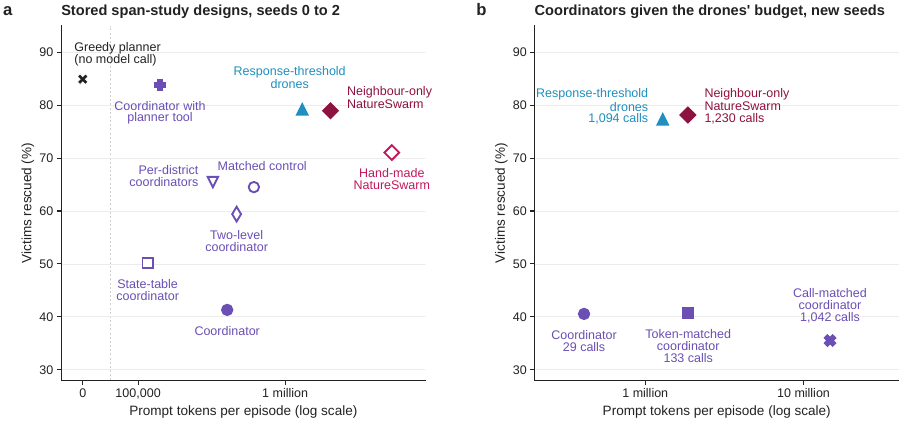}
\caption{\textbf{Victims rescued against prompt tokens per episode with 128 drones.} Stored episodes of the three smaller models in both worlds; each marker is a mean per episode, and the horizontal axes are logarithmic. \textbf{a}, Designs of the growing-team study on seeds 0 to 2 (values of Supplementary Table~\ref{tab:supp-costs}b); a planner tool raised the coordinator's rescues while cutting its prompt tokens to about a third. The greedy planner calls no model and is drawn left of the dashed line. \textbf{b}, The study that gave coordinators the drones' budget, on new seeds: the coordinator, a token-matched coordinator (one call per batch of eight idle drones), a call-matched coordinator (one call per idle drone), response-threshold drones and NatureSwarm, each labelled with its calls per episode (Supplementary Note~3).}
\label{fig:supp-cost}
\end{figure}

\FloatBarrier

\clearpage
\section{Evolution, orders, text task, atlas and PandemicEnv}\label{sec:si-evo-map}
\begin{figure}[H]
\centering
\includegraphics[width=\textwidth]{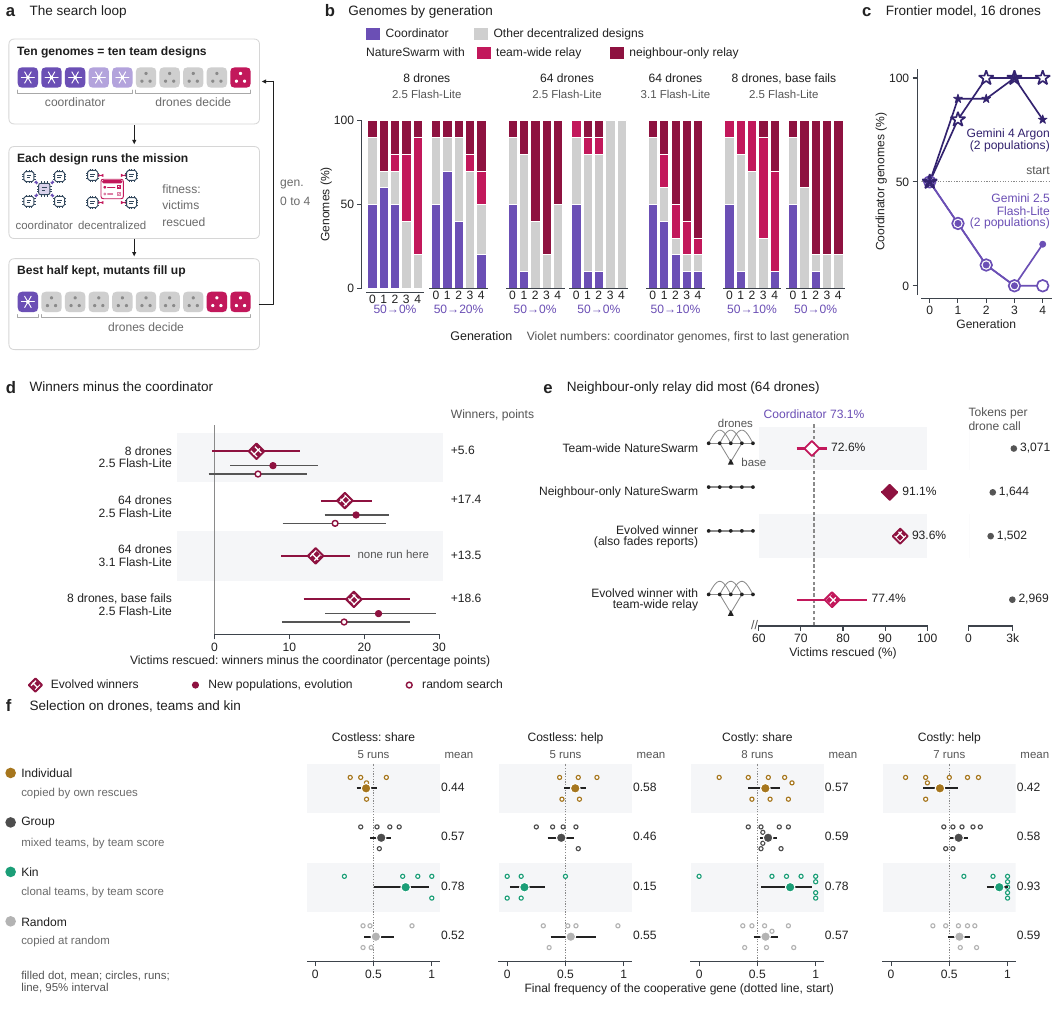}
\caption{\textbf{Whole-team evolution dropped smaller models' coordinators.} \textbf{a}, Search loop: ten team designs (violet, coordinator; pink, \naturesw{}; grey, other) run the mission; the best half is kept and mutants fill up. \textbf{b}, Genomes by generation and kind in each population of ten, also drawn in Fig.~5c (Gemini 2.5 Flash-Lite in three settings, Gemini 3.1 Flash-Lite in one; \naturesw{} by relay type); violet, share of coordinator genomes at start and end. \textbf{c}, Coordinator genomes with 16 drones, two populations per model (filled and open markers; dotted line, start). \textbf{d}, Mean winner minus the coordinator on new seeds, five new populations each of evolution and random search. \textbf{e}, Designs with 64 drones on new seeds (data of Fig.~5d); dots, drones; triangle, base station; right, prompt tokens per drone call. \textbf{f}, Final frequency of each cooperative gene in \naturesw{} drones under four kinds of selection, in costless and costly worlds (circles, runs; dotted line, start). Hatched diamonds, evolved winners. Lines, 95\% confidence intervals over new seeds (\textbf{d},\textbf{e}) or runs (\textbf{f}), hidden when narrower than a marker.}
\label{fig:evo}\label{fig:levels}
\end{figure}

\begin{figure}[H]
\centering
\includegraphics[width=\textwidth]{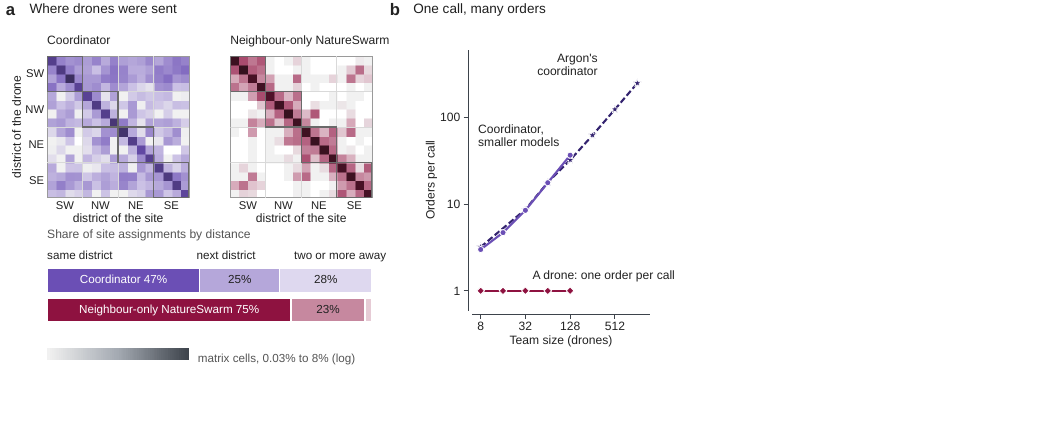}
\caption{\textbf{The coordinator's orders crossed districts and came many to a call.} \textbf{a}, Site assignments with 128 drones (16 districts in four quadrants), from each drone's district to the site's, and shares by distance, for the coordinator and \naturesw{} with neighbour sharing and no fading (labelled Neighbour-only NatureSwarm). \textbf{b}, Orders per call against team size; a drone decides for itself alone.}
\label{fig:si-where}
\end{figure}

\begin{figure}[H]
\centering
\includegraphics[width=0.55\textwidth]{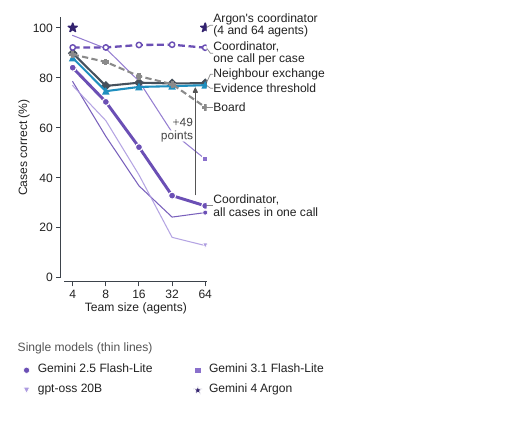}
\caption{\textbf{The text task: accuracy against team size.} Agents on a ring each answer one theft case whose six documents are split in pairs between the case's agent and its two neighbours, except in about a quarter of the cases, where one pair lies $N/2-1$ steps away on the ring (Supplementary Note~15 and Supplementary Section~\ref{sec:supp-examples}). Neighbour exchange passes documents along the ring; evidence-threshold agents read farther until sure; on the board every agent reads all documents. Thick lines, the mean of the three smaller models; thin lines, single models; Argon ran 4 and 64 agents. Supplementary Table~14 (row 12) compares neighbour exchange with the coordinators that answered every case in one call, at 64 agents.}
\label{fig:si-texttask}
\end{figure}

\begin{figure}[H]
\centering
\includegraphics[width=\textwidth]{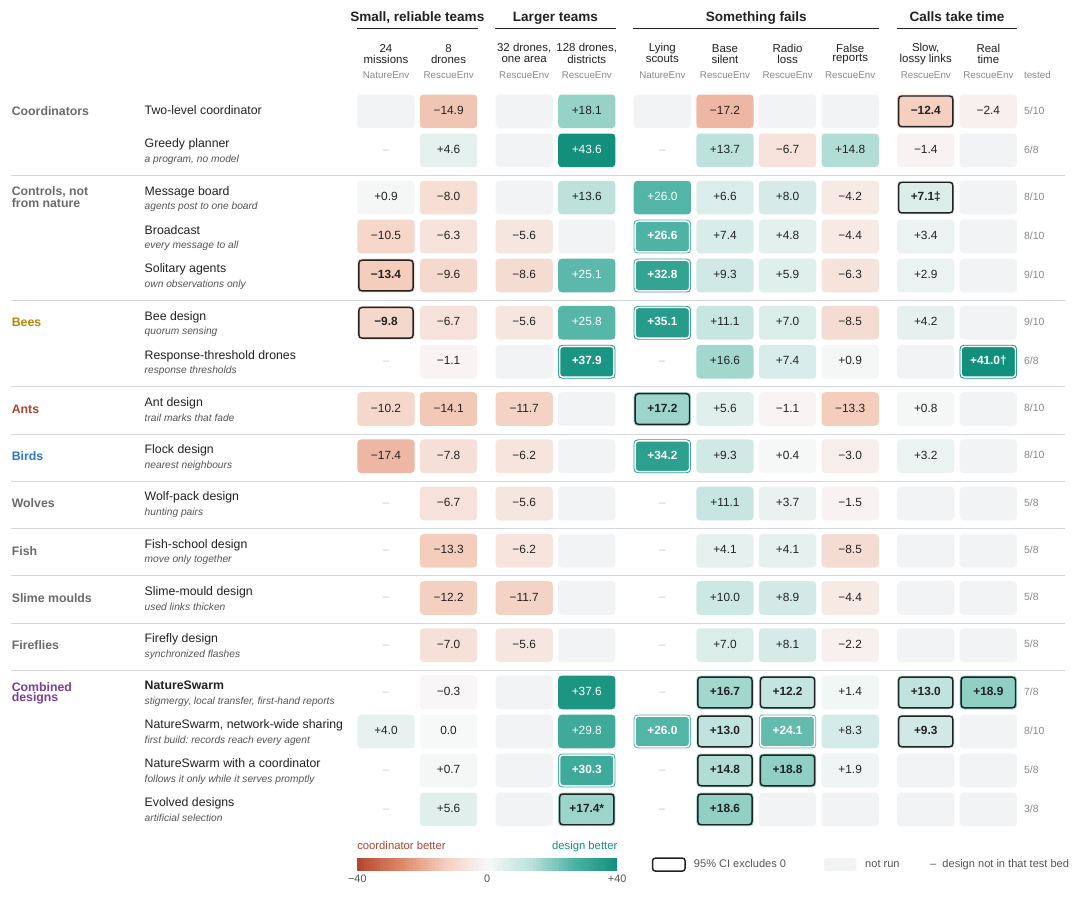}
\caption{\textbf{Where each design beat the coordinator.} Each cell is a design's score minus the coordinator's under the same condition, models and seeds, in points of score or of victims rescued; outlined and bold, the 95\% confidence interval excludes zero; grey, not run; dash, the design does not exist in that test bed; right, conditions run of those possible; *, 64 drones; \dag, Gemini 2.5 Flash-Lite's drones; \ddag, the board at the base station (slow, lossy links). Rows come from each design's own study, so models and seeds differ between rows: the RescueEnv cells of \naturesw{} for eight drones, the disruptions and slow links from Supplementary Note~7, the message board's other cells from Supplementary Note~14 and, in NatureEnv, Fig.~3b, and the cells of \naturesw{} with a coordinator and in real time (all 20 world instances) from Supplementary Note~11. Supplementary Data~1 (sheet atlas) gives the other cells' models, seeds and source.}
\label{fig:si-atlas}
\end{figure}

\begin{figure}[H]
\centering
\includegraphics[width=\textwidth]{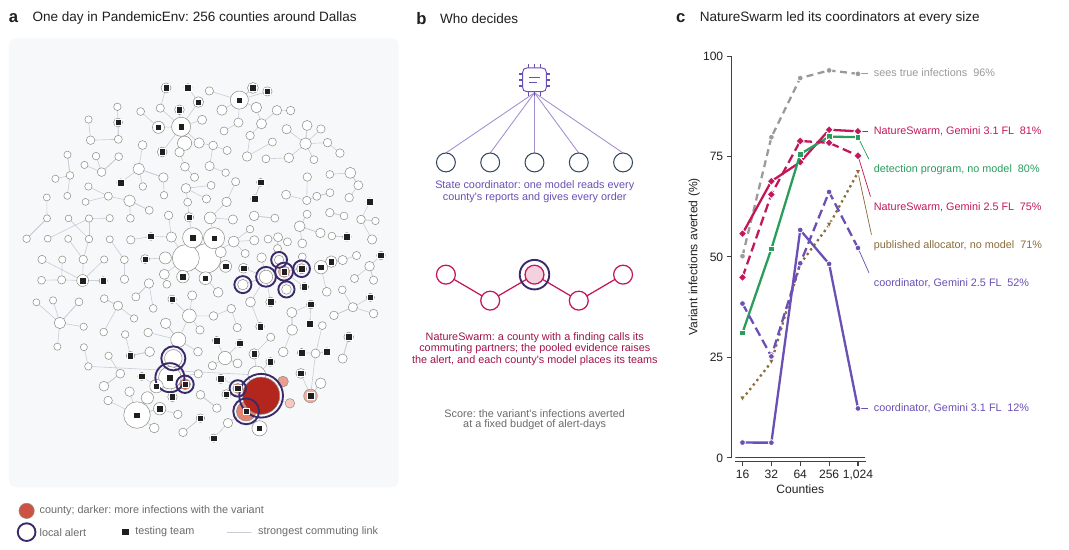}
\caption{\textbf{PandemicEnv: one recorded day and the registered study of the earlier design.} \textbf{a}, Day 40 of one episode with 256 counties around Dallas (\naturesw{} without general alerts, Gemini 3.1 Flash-Lite, seed 300): counties sized by population and shaded by infections with the variant, each county's strongest commuting link, testing teams and local alerts. \textbf{b}, Who decides. \textbf{c}, Infections with the variant averted against no action, by number of counties (means over seeds 300 to 302; Supplementary Note~13).}
\label{fig:si-pandemic}
\end{figure}

Here we collect the full figure of the evolution studies (Supplementary Fig.~\ref{fig:evo}), where the coordinator's orders went (Supplementary Fig.~\ref{fig:si-where}), the text task (Supplementary Fig.~\ref{fig:si-texttask}), every design set against the coordinator (Supplementary Fig.~\ref{fig:si-atlas}), the mechanisms of natural collectives with what each did for our teams (Supplementary Table~\ref{tab:supp-mechanisms}), and one recorded day of PandemicEnv (Supplementary Fig.~\ref{fig:si-pandemic}).

\setcounter{table}{18}%
\begin{table}[H]
\centering
\caption{\textbf{Mechanisms of natural collectives and what each did for teams of LLM agents.} Each row gives one mechanism, under its name in animal-behaviour research, and the design that carried it; rows are grouped by the animals it comes from, though most occur in several. The bar gives the design's effect in points of score or of victims rescued, with its 95\% confidence interval, in the registered test named in grey (for most rows the largest one): a gain over the coordinator or, for the map of searched areas, the rescues of \naturesw{} with the map minus those without it. The right column gives a test in which the design did not lead. Dots mark the mechanisms that \naturesw{} combines. Supplementary Fig.~28 shows every design under every condition, and Supplementary Table~14 gives the estimates.}
\label{tab:supp-mechanisms}
\fontsize{7.5}{9}\selectfont
\setlength{\tabcolsep}{2.6pt}
\renewcommand{\arraystretch}{1.08}
\definecolor{tbBee}{HTML}{E0A100}\definecolor{tbAnt}{HTML}{B5452F}\definecolor{tbBird}{HTML}{2A78D6}
\colorlet{tbNsw}{nswA}\colorlet{tbEvo}{SlateGray!85!black}\definecolor{tbGrey}{HTML}{6B6B6B}
\providecommand{\tbicon}[1]{\raisebox{-1.1mm}{#1}\hspace{1.5mm}}
\providecommand{\tbgain}[5]{\makebox[7.4mm][r]{#4#1}\hspace{2mm}\textcolor{#2}{\rule[-0.15ex]{\dimexpr#1mm*6/10\relax}{1.5ex}}\newline\hspace*{9.4mm}{\color{tbGrey}#3}\newline\hspace*{9.4mm}{\color{tbGrey}CI #5}}
\providecommand{\tbmark}[1]{\makebox[3mm][l]{#1}}
\providecommand{\tbled}{\tbmark{\textcolor{tbEvo}{$\blacklozenge$}}}
\providecommand{\tbtie}{\tbmark{\textcolor{tbGrey}{\raisebox{0.2ex}{\scalebox{0.8}{$\bigcirc$}}}}}
\providecommand{\tbin}{\,\textcolor{tbNsw}{$\bullet$}}
\providecommand{\tbband}[4]{\midrule\rowcolor{#1}\multicolumn{5}{@{}>{\raggedright\arraybackslash}p{150mm}@{}}{\rule{0pt}{5.2mm}\tbicon{#2}#3\cite{#4}}\\}
\makebox[\textwidth][c]{\begin{adjustbox}{max width=\linewidth}
\begin{tabular}{@{}r>{\raggedright\arraybackslash}p{26mm}>{\raggedright\arraybackslash}p{37mm}>{\raggedright\arraybackslash}p{42mm}>{\raggedright\arraybackslash\hangindent=3.2mm\hangafter=1}p{38mm}@{}}
\toprule
 & Mechanism\newline{\color{tbGrey}\textcolor{tbNsw}{$\bullet$} in \naturesw{}} & Design tested, and what its agents do & Effect in points (grey: the test and its 95\% CI)\newline\hspace*{9.4mm}{\color{tbGrey}\makebox[24.3mm][s]{\rule{0.3pt}{1.1ex}\hrulefill\rule{0.3pt}{1.1ex}\hrulefill\rule{0.3pt}{1.1ex}}}\newline\hspace*{9.4mm}{\color{tbGrey}\makebox[24.3mm][s]{\makebox[0pt][l]{0}\hfill\makebox[0pt]{20}\hfill\makebox[0pt][r]{40}}} & \hangindent=0pt Where the design did not lead\newline\textcolor{tbEvo}{$\blacklozenge$} another design led \ \textcolor{tbGrey}{\raisebox{0.2ex}{\scalebox{0.8}{$\bigcirc$}}} about level \\
\tbband{white}{\includegraphics[height=5mm]{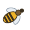}}{\textcolor{tbBee}{\textbf{Bees:}}\ \textit{scouts inspect sites before a quorum forms; workers take a task when its stimulus passes their threshold; foragers that wait to unload change task}}{seeley2010honeybee,seeley2004quorum,seeley2001bestofn,jones2004honey,weidenmuller2004control,bonabeau1996fixed,theraulaz1998threshold,seeley1992tremble}
1 & \textbf{Quorum sensing}\tbin & Bee design: scouts inspect a site, then a quorum commits. & \tbgain{35.1}{tbBee}{lying scouts}{+}{28.6 to 42.2} & \tbled Coordinator +9.8 over the 24 missions without lying scouts \\
2 & \textbf{Response thresholds} & Response-threshold drones: take a task once the need posted by the base passes their threshold. & \tbgain{37.9}{tbBee}{128 drones, smaller models}{+}{34.9 to 40.5} & \tbled Frontier model's coordinator, at every size to 128 drones \\
3 & \textbf{Unloading delay}\tbin & \naturesw{} with a coordinator: drones follow it only while its orders arrive promptly and can be used. & \tbgain{16.8}{tbBee}{lost contact, 8 drones}{+}{13.0 to 20.6} & \tbtie No failure, 8 drones: level with the coordinator (+0.7) \\
\tbband{white}{\includegraphics[height=5mm]{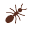}}{\textcolor{tbAnt}{\textbf{Ants:}}\ \textit{workers coordinate through marks left in their surroundings, and trail pheromones fade}}{goss1989selforganized,jeanson2003decay,gordon1996organization}
4 & \textbf{Stigmergy}\tbin & \naturesw{}: a shared map of the areas already searched. & \tbgain{6.5}{tbAnt}{against no map, 128 drones}{+}{4.0 to 9.1} & \tbtie Eight drones, nothing failing: \naturesw{} level with the coordinator ($-$0.3) \\
5 & \textbf{Signal decay}\tbin & \naturesw{} in NatureEnv: the roost keeps only the four newest reports of each destination, so older reports drop out. & \tbgain{11.9}{tbAnt}{blocked trail}{+}{5.1 to 17.9} & \tbtie Drone rescue: removing fading changed rescues by 0.4 points \\
\tbband{white}{\includegraphics[height=5mm]{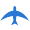}}{\textcolor{tbBird}{\textbf{Birds:}}\ \textit{roosts may serve as information centres; flock members track their nearest neighbours}}{ward1973information,marzluff1996raven,ballerini2008topological}
6 & \textbf{Information centre}\tbin & \naturesw{} with network-wide sharing: every drone carries and relays the record. & \tbgain{24.1}{tbBird}{radio loss, 8 drones}{+}{14.8 to 32.4} & \tbled A rule-based coordinator program rescued 86.9\% with a silent base \\
7 & \textbf{Nearest neighbours}\tbin & \naturesw{}: each drone passes records to its radio neighbours and decides from them. & \tbgain{18.9}{tbBird}{real time, frontier model}{+}{13.4 to 24.3} & \tbled That model's coordinator +4.3 while time paused \\
\tbband{white}{\includegraphics[height=5mm]{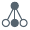}}{\textcolor{tbEvo}{\textbf{Selection:}}\ \textit{organizations kept by their rescues, as in artificial selection}}{darwin1859origin}
8 & \textbf{Artificial selection} & Evolved organizations: scored by rescues for five generations; the better half kept. & \tbgain{17.4}{tbEvo}{64 drones}{+}{14.2 to 21.0} & \tbled Frontier model's teams kept the coordinator (16 drones); random search close \\
\bottomrule
\end{tabular}
\end{adjustbox}}
\end{table}

\FloatBarrier
\renewcommand{\refname}{Supplementary References}

\end{document}